\documentclass{article}

\PassOptionsToPackage{pagebackref}{hyperref}
\usepackage{iclr2027_conference}

\iclrfinalcopy
\newif\ifpreprintbanner\preprintbannertrue

\usepackage{amsmath}
\usepackage[T1]{fontenc}
\usepackage[utf8]{inputenc}
\usepackage{newtxtext}            %
\usepackage{newtxmath}            %
\usepackage[final]{microtype}     %
\usepackage{amsmath,amsfonts,bm}

\def\eqref#1{equation~\ref{#1}}

\def\1{\bm{1}}

\DeclareMathAlphabet{\mathsfit}{\encodingdefault}{\sfdefault}{m}{sl}
\SetMathAlphabet{\mathsfit}{bold}{\encodingdefault}{\sfdefault}{bx}{n}

\usepackage{graphicx}
\usepackage{booktabs}
\usepackage{array}                %
\usepackage{multirow}
\usepackage{makecell}             %
\usepackage{xcolor}
\usepackage{colortbl}             %
\usepackage{etoolbox}             %
\usepackage{pgf}                  %
\usepackage{tikz}                 %
\usepackage[most]{tcolorbox}      %
\usepackage{enumitem}
\usepackage{placeins}          %
\usepackage{xspace}
\usepackage{hyperref}
\usepackage{fontawesome5}          %

\definecolor{DeepForest}{HTML}{227805}   %
\definecolor{DeepBlood}{HTML}{780505}    %
\definecolor{HeatHi}{HTML}{2C59A5}       %
\definecolor{translateBlue}{HTML}{4C8BF5}%
\definecolor{highlightblue}{HTML}{2C6FB5}%

\AtBeginDocument{}

\newcommand{\diffup}[1]{{\small\textbf{\textcolor{DeepForest}{\texttt{#1}}}}}
\newcommand{\diffdo}[1]{{\small\textbf{\textcolor{DeepBlood}{\texttt{#1}}}}}
\newcommand{\gradientcell}[6]{%
    \ifdimcomp{#1pt}{>}{#3pt}{\cellcolor{#5!100.0!#4!#6}\texttt{#1}}{%
        \ifdimcomp{#1pt}{<}{#2pt}{\cellcolor{#5!0.0!#4!#6}\texttt{#1}}{%
            \pgfmathparse{int(round(100*(#1-#2)/(#3-#2)))}%
            \xdef\gradpct{\pgfmathresult}%
            \cellcolor{#5!\gradpct!#4!#6}\texttt{#1}%
        }}%
}
\newcommand{\gradientcellbf}[6]{%
    \ifdimcomp{#1pt}{>}{#3pt}{\cellcolor{#5!100.0!#4!#6}\textbf{\texttt{#1}}}{%
        \ifdimcomp{#1pt}{<}{#2pt}{\cellcolor{#5!0.0!#4!#6}\textbf{\texttt{#1}}}{%
            \pgfmathparse{int(round(100*(#1-#2)/(#3-#2)))}%
            \xdef\gradpct{\pgfmathresult}%
            \cellcolor{#5!\gradpct!#4!#6}\textbf{\texttt{#1}}%
        }}%
}
\newcommand{\ccell}[3]{\gradientcell{#3}{#1}{#2}{white}{translateBlue}{70}}
\newcommand{\bcell}[3]{\gradientcellbf{#3}{#1}{#2}{white}{translateBlue}{70}}
\newcommand{\cMusa}[1]{\ccell{45}{82}{#1}}\newcommand{\bMusa}[1]{\bcell{45}{82}{#1}}
\newcommand{\cMusb}[1]{\ccell{56}{89}{#1}}\newcommand{\bMusb}[1]{\bcell{56}{89}{#1}}
\newcommand{\cBca}[1]{\ccell{8}{26}{#1}}\newcommand{\bBca}[1]{\bcell{8}{26}{#1}}
\newcommand{\cBcb}[1]{\ccell{11}{35}{#1}}\newcommand{\bBcb}[1]{\bcell{11}{35}{#1}}
\newcommand{\cFana}[1]{\ccell{20}{50}{#1}}\newcommand{\bFana}[1]{\bcell{20}{50}{#1}}
\newcommand{\cFanb}[1]{\ccell{29}{64}{#1}}\newcommand{\bFanb}[1]{\bcell{29}{64}{#1}}
\newcommand{\cFra}[1]{\ccell{54}{80}{#1}}\newcommand{\bFra}[1]{\bcell{54}{80}{#1}}
\newcommand{\cFrb}[1]{\ccell{64}{88}{#1}}\newcommand{\bFrb}[1]{\bcell{64}{88}{#1}}
\newcommand{\cBri}[1]{\ccell{10}{37}{#1}}\newcommand{\bBri}[1]{\bcell{10}{37}{#1}}
\newcommand{\cNano}[1]{\ccell{56}{72}{#1}}\newcommand{\bNano}[1]{\bcell{56}{72}{#1}}
\newcommand{\cTool}[1]{\ccell{34}{49}{#1}}\newcommand{\bTool}[1]{\bcell{34}{49}{#1}}
\newcommand{\cCoir}[1]{\ccell{49}{80}{#1}}\newcommand{\bCoir}[1]{\bcell{49}{80}{#1}}
\newcommand{\cTopi}[1]{\ccell{41}{71}{#1}}\newcommand{\bTopi}[1]{\bcell{41}{71}{#1}}
\newcommand{\cAvg}[1]{\ccell{43}{60}{#1}}\newcommand{\bAvg}[1]{\bcell{43}{60}{#1}}
\newcommand{\cBpro}[1]{\ccell{8}{62}{#1}}\newcommand{\bBpro}[1]{\bcell{8}{62}{#1}}
\newcommand{\cMh}[1]{\ccell{30}{56}{#1}}\newcommand{\bMh}[1]{\bcell{30}{56}{#1}}  %

\tcbuselibrary{breakable,skins}
\newtcolorbox{promptbox}[1][]{%
  colback=teal!4!white, colframe=teal!55!black, coltitle=white,
  colbacktitle=teal!55!black, fonttitle=\ttfamily\bfseries,
  boxrule=0.7pt, arc=3pt, left=5pt, right=5pt, top=4pt, bottom=4pt,
  enhanced, breakable, #1}

\newtcolorbox{takeaway}[1][]{%
  colback=highlightblue!4!white, colframe=highlightblue!60!black,
  coltitle=white, colbacktitle=highlightblue!60!black,
  fonttitle=\scshape\bfseries\small,
  enhanced, boxrule=0.5pt, arc=2pt, left=1.5mm, right=1.5mm, top=1mm, bottom=1mm,
  #1}

\setlist[itemize]{leftmargin=1.4em, topsep=2pt, itemsep=1pt, parsep=0pt}
\setlist[enumerate]{leftmargin=1.6em, topsep=2pt, itemsep=1pt, parsep=0pt}

\makeatletter
\def\section{\@startsection{section}{1}{\z@}{-1.5ex plus -0.5ex minus -.2ex}%
  {1.0ex plus 0.3ex minus 0.2ex}{\large\sc\raggedright}}
\def\subsection{\@startsection{subsection}{2}{\z@}{-1.3ex plus -0.5ex minus -.2ex}%
  {0.6ex plus .2ex}{\normalsize\sc\raggedright}}
\def\subsubsection{\@startsection{subsubsection}{3}{\z@}{-1.2ex plus -0.4ex minus -.2ex}%
  {0.5ex plus .2ex}{\normalsize\sc\raggedright}}
\def\paragraph{\@startsection{paragraph}{4}{\z@}{1.0ex plus 0.4ex minus .2ex}%
  {-1em}{\normalfont\normalsize\bfseries}}
\makeatother

\newcommand{\rdrconfig}[2]{\mbox{RDR($#1,#2$)}}
\newcommand{\acronym}{RDR\xspace}
\newcommand{\circn}[1]{\textbf{\textcircled{\scriptsize{#1}}}}

\newcommand{\rparagraph}[1]{\vspace{1mm}\noindent\textbf{#1}}

\newcommand{\sparagraph}[1]{\vspace{0.0mm}\noindent\textbf{#1}}

\newcommand{\websiteurl}{https://ukplab.github.io/RecursiveDenseRetrieval/}
  \newcommand{\codeurl}{https://github.com/UKPLab/RecursiveDenseRetrieval}
  \newcommand{\sitename}{project website}
  \newcommand{\sitelabel}{Website}\newcommand{\codelabel}{Code}
  \newcommand{\modelurl}{https://huggingface.co/UKPLab/RDR-8B}
  \newcommand{\titlemodellink}{\qquad\raisebox{-0.2ex}{\includegraphics[height=1em]{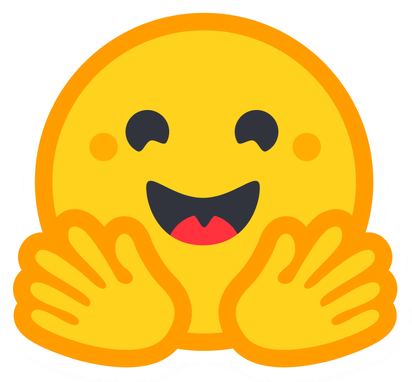}}~\href{\modelurl}{Model}}
\DeclareRobustCommand{\siteicon}[1]{\raisebox{0.06ex}{\scalebox{0.8}{#1}}\,}
\DeclareRobustCommand{\sitepage}[2]{{\hypersetup{hidelinks}\href{\websiteurl#1}{\textcolor{HeatHi}{\siteicon{\faGlobe}#2}}}}
\DeclareRobustCommand{\sitelink}[2]{{\hypersetup{hidelinks}\href{\websiteurl#1}{\textcolor{HeatHi}{#2}}}}
\DeclareRobustCommand{\sitecode}[1]{{\hypersetup{hidelinks}\href{\codeurl}{\textcolor{HeatHi}{\siteicon{\faGithub}#1}}}}
\title{\begin{tabular}{@{}c@{\hspace{0.45em}}l@{}}
\multirow{2}{*}[0.25ex]{\includegraphics[height=2.35em]{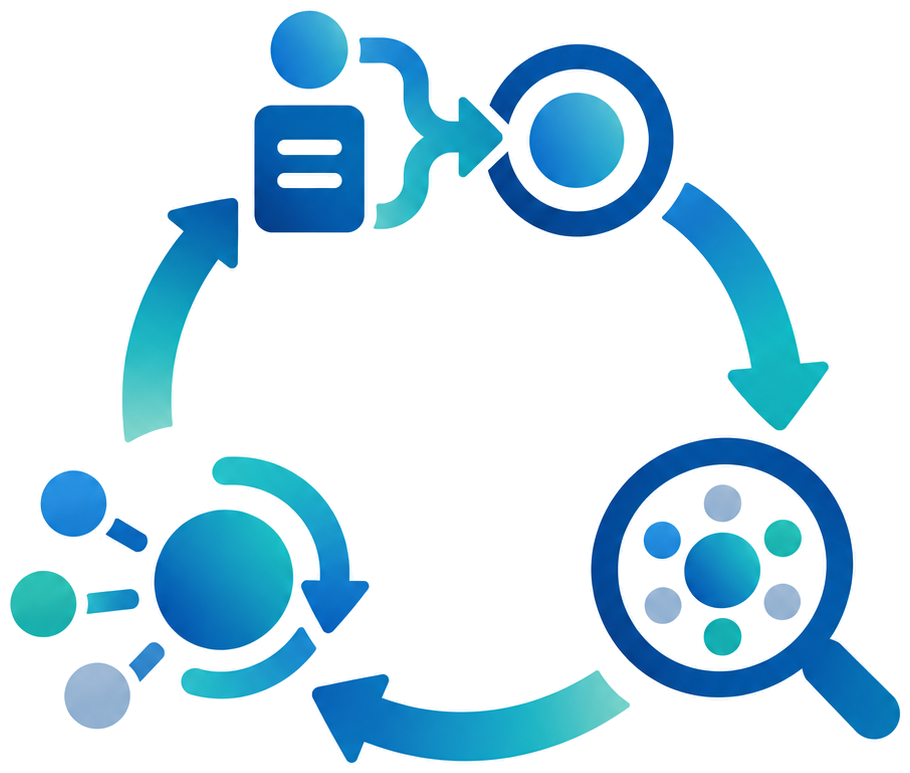}} & Recursive Dense Retrieval\\
& {\normalfont\normalsize\hypersetup{hidelinks}\color{HeatHi}\faGlobe~\href{\websiteurl}{\sitelabel}\qquad\faGithub~\href{\codeurl}{\codelabel}\titlemodellink}
\end{tabular}}
\newcommand{\afficon}[1]{\hspace{0.1em}\raisebox{-0.15ex}{#1}}
\newcommand{\affUKP}{\afficon{\includegraphics[height=0.9em]{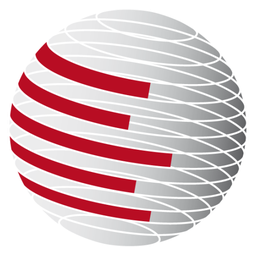}}}
\newcommand{\affHAI}{\afficon{\includegraphics[height=0.9em]{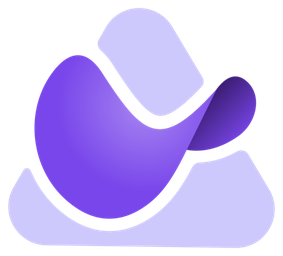}}}
\newcommand{\affIIITD}{\afficon{\includegraphics[height=0.9em]{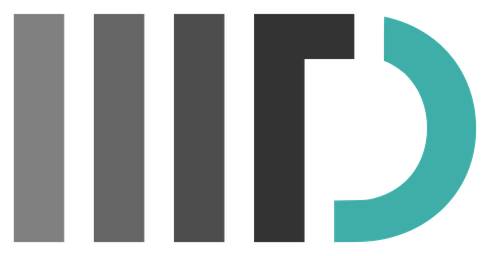}}}
\newcommand{\affCOH}{\afficon{\includegraphics[height=0.9em]{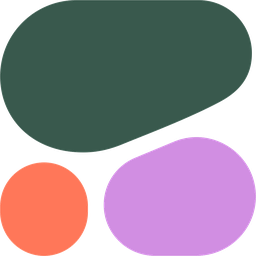}}}
\newcommand{\affCAIDAS}{\afficon{\includegraphics[height=0.9em]{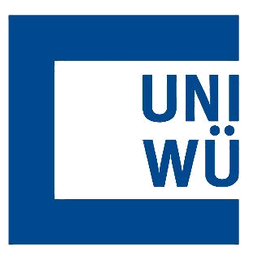}}}
\newcommand{\authsep}{\quad}
\newcommand{\affsep}{\hspace{0.7em}}
\author{%
\hspace*{-\tabcolsep}Justus-Jonas Erker\affUKP\affHAI\authsep Indraneil Paul\affUKP\affHAI\authsep Nishchay Yadav\affIIITD\\[1pt]
\hspace*{-\tabcolsep}\bfseries Nils Reimers\affCOH\authsep Goran Glava\v{s}\affCAIDAS\authsep Iryna Gurevych\affUKP\affHAI\\[3pt]
\hspace*{-\tabcolsep}\normalfont\small \affUKP\,\textbf{UKP Lab}, TU Darmstadt\affsep \affHAI\,\textbf{hessian.AI}\affsep \affIIITD\,\textbf{IIIT Delhi}\affsep \affCOH\,\textbf{Cohere}\affsep \affCAIDAS\,\textbf{CAIDAS}, JMU W\"urzburg\hspace*{-\tabcolsep}%
}
\hypersetup{pdftitle={Recursive Dense Retrieval}}
\hypersetup{pdfauthor={Justus-Jonas Erker, Indraneil Paul, Nishchay Yadav, Nils Reimers, Goran Glavas, Iryna Gurevych}}

\begin{document}

\maketitle
\ifpreprintbanner\lhead{}\fi

\begin{abstract}
\textit{Recursive retrieval} comes in a few flavors: \textit{single-hop} retrieval iteratively expands context around a single concept, whereas \textit{multi-hop} retrieval focuses on \textit{depth}, where it iteratively continues an evidence chain, and/or \textit{width}, searching for complementary pieces of evidence. Although all scenarios require, at each retrieval step, decisions on (i) what to search for next and (ii) how to organize the evidence gathered along the way, both encoder training and inference strategies largely remain scenario-specific. In this work, we introduce \acronym, a recursive dense retrieval framework that unifies single- and multi-hop retrieval. At the core of \acronym is an instruction-conditioned encoder trained to map a retrieval goal and observed artifacts into a dense next-step query. Repeated encoding and index lookups build a retrieval tree, and we produce readouts (i.e., evidence rankings) by aggregating evidence scores across the tree's nodes. Because the instruction is part of the embedded state, the same encoder can both refine single-hop queries and follow multi-hop evidence chains. We train an \acronym-8B  encoder on \emph{Recursive Retrieval Worlds} (RRW), a 4.75 million-sample dataset compiled from existing retrieval data, contextual transformations, constructed worlds, and recovery supervision. \acronym performs strongly on a wide range of single- and multi-hop evaluations. In multi-hop retrieval, with a four-level retrieval tree with a branching factor of three, \acronym reaches 80.14 and 25.28 \texttt{Recall@5} on MuSiQue and BrowseComp+, respectively, outperforming state-of-the-art encoders and multi-hop retrievers on all four multi-hop benchmarks. In single-hop retrieval, \acronym's tree-based readout improves the encoder's five-benchmark mean by 2.5 points, most on conversational retrieval (70.79 \texttt{nDCG@10}) and on multi-aspect reasoning queries, where it nearly closes the gap to the strongest reasoning retriever. On average, \acronym outperforms the strongest evaluated baselines in both task families, substantially on multi-hop retrieval (by 5.8 \texttt{Recall@5}) and by 3.6 \texttt{nDCG@10} on single-hop retrieval. We will publicly release \acronym-8B, RRW data, and the evaluation code.
\end{abstract}

\section{Introduction}
\label{sec:introduction}
Modern instruction-tuned embedding models support a wide variety of information retrieval tasks and use cases, from finding relevant passages to retrieving code and matching natural-language requests for tools \citep{su2023instructor,zhang2025qwen3embedding}. Finding an initial match, however, is often only the beginning: an observed document may reveal a missing fact, a conversation may change the information need, and a potentially relevant artifact may reveal nuances that the next search should distinguish. Often, a retriever performs individual lookups within an agentic loop, where a language model interprets retrieved artifacts and decides what to seek next \citep{asai2024selfrag,wang2025chain,liu-etal-2026-agentic}. We argue that this is suboptimal in both efficiency (an additional generative LLM is required to formulate queries at each step) and effectiveness, because it fundamentally separates evidence retrieval from the decision of how to update the search.

In this work, we instead ask the following question: \textit{Can a retriever itself learn to update its search based on what it observes?} Such an update ability offers a unifying framework across different retrieval objectives: (i) a single-hop search \citep{yu2021anceprf,li2023prf,albishre2026dcprf} can use feedback to improve relevance, (ii) a multi-hop question requires continuing an evidence chain \citep{xiong2021mdr,zhao2021beamdr,erker2026grithopper}, and (iii) a broad query requires collecting complementary evidence \citep{carbonell1998mmr,min2021jpr,ju2026cover}. Each of these lines of work develops a scenario-specific a) encoder training, b) search/query update strategy, and c) readout (i.e., artifact ranking) approach, tailored and evaluated for one task family (Appendix~\ref{app:related}). Conversely, none has demonstrated the ability to generalize across heterogeneous retrieval scenarios or across artifact types, from web pages and dialogues to code, tool descriptions, and tables.

\begin{figure}[t]
\centering
\includegraphics[width=\linewidth]{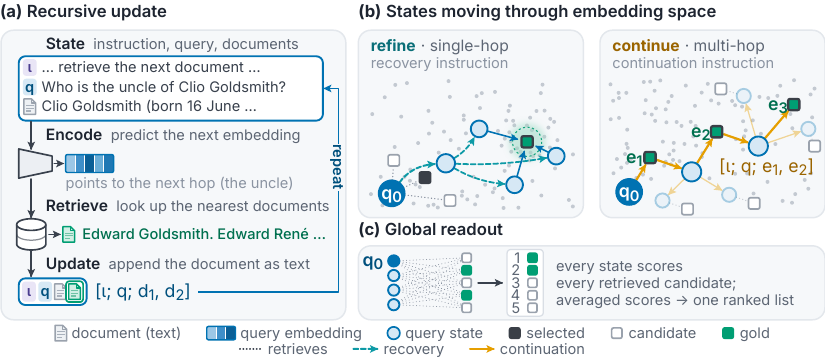}
\caption{\textbf{\acronym: unifying dense retrieval with a single learned operator that recursively composes contextual states.}
\textbf{(a)} A state consists of an instruction, a query, and observed artifacts as text (two-hop illustration): the encoder predicts the next query embedding,
which retrieves the second evidence document, which gets
appended to the state. \textbf{(b)} Repeating the update moves the state through
the embedding space (schematic): the \textit{recovery} instruction refines a
single-hop query, whereas the \textit{continuation} instruction follows an evidence
chain in multi-hop scenarios. (c) We score every retrieved candidate across all states and produce the global readout (i.e., ranking) by averaging the state-level scores
(Equation~\ref{eq:readout}); documents scored highly by several states rank higher.}
\label{fig:unification}
\vspace{-1.5em}
\end{figure}

In contrast, as illustrated in \autoref{fig:unification}, we formulate the contextual update as a learned operator that, coupled with a search history and readout strategy, aims to generalize across retrieval scenarios, and that does so with a fixed document index (i.e., no document re-embedding) and without any text generation (e.g., for intermediate queries). Our RDR framework thus unifies recursive dense retrieval scenarios. At its core is a single instruction-conditioned encoder (i.e., operator) that learns to transform a retrieval goal and observed artifacts into a dense query embedding for the next search step. Repeated encoding and index lookup build a retrieval tree; a level-balanced global readout combines evidence scored across the tree's states (Figure~\ref{fig:unification}). Our key finding concerns how search and readout combine: aggregating scores for each candidate across all composed states outperforms scoring it only by the path that selected it; this holds for both single-hop queries, which the operator iteratively refines, and multi-hop evidence chains. To our knowledge, \acronym is the first retriever to read out a tree of learned, sequentially composed query states \textit{globally}. Prior score aggregation efforts fuse parallel views that no learned update connects, and score each document only by its own path.

To generalize this capability across heterogeneous tasks, we build \emph{Recursive Retrieval Worlds} (RRW): 4.75 million training samples in one instruction--query--observation--target format. Beyond bundling existing single-hop retrieval, multi-hop QA, and fact-checking data, we construct 1.7 million samples: we create Doc-ReasonIR, Chat-ReasonIR, and Doc-Promptriever by turning isolated retrieval tasks into document- and dialog-conditioned transitions; synthetic company worlds and persona-seeded web worlds provide complementary evidence and constrained-chain tasks; and recovery supervision augments existing retrieval data, including code, SQL, tool-call, and chat retrieval, with misleading or out-of-context observations. As a result, 43\% of the samples include the observed documents in the context, the kind of state recursive search produces at test time (Figure~\ref{fig:crosstask}).

Our RDR-8B model (trained on RRW), coupled with global readout, (1) exceeds the \texttt{Recall@5} of the multi-hop specialist model GRITHopper \cite{erker2026grithopper} on all four multi-hop suites, and (2) improves its own single-step retrieval score on all six single-hop tasks. Further, it achieves the highest five-suite mean among the evaluated models (59.34 versus 55.79 for the backbone embedder), outperforms the conversational specialist ChatRetriever \cite{mao2024chatretriever} on the conversational retrieval benchmark, and nearly matches the performance of the reasoning specialist BGE-Reasoner \cite{chen2026reasonembed} on aspect-aware BRIGHT-Pro \cite{zhao2026brightpro}. Comparison against the backbone (Qwen3-Embedding-8B) run on the same search trees shows that this cross-task generalization stems from the learned contextual update (not from more inference computation).

\vspace{1.2mm}
\noindent Our work addresses the following research questions: \textbf{RQ1 (multi-hop):} Can the same shared contextual operator support both evidence-chain retrieval and broader evidence coverage in multi-hop tasks? \textbf{RQ2 (single-hop):} Can the same framework---model and recursive search---also improve single-hop retrieval across general, conversational, reasoning-intensive, code-, and tool-based tasks? \textbf{RQ3 (test-time scaling):} How do individually supervised contextual updates compose as depth $H$ and branching $b$ increase, and what accuracy--computation--latency trade-offs do they offer? \textbf{RQ4 (search and readout):} Which combinations of search and readout strategies let one contextual operator serve both single-hop and multi-hop retrieval?

\vspace{2pt}\noindent We introduce a unifying framework for recursive dense retrieval, with the following contributions:

\noindent\circn{1}~\textbf{One contextual operator across retrieval scenarios and artifacts.} RDR-8B learns instruction-conditioned updates (from 4.75 million RRW samples) and uses them to refine single-hop queries over documents, dialogues, code, and tools, as well as to follow evidence chains and collect complementary evidence for multi-hop queries. 

\noindent\circn{2}~\textbf{A global readout over sequentially composed states.} RDR ranks every retained candidate by aggregating the scores it receives across all learned states of its retrieval tree. Coupling different search strategies with our global readout shows that our readout drives performance gains: we benefit from more states producing relevance predictions. 

\noindent\circn{3}~\textbf{Cross-task evaluation.} Across a broad range of multi-hop and single-hop experiments, we connect (i) our learned contextual updates (i.e., the operator) with (ii) our global readout strategy, profiling depth--breadth trade-offs in recursive retrieval.

\section{Related Work}
\label{sec:related}
Three key aspects span the landscape of work on recursive retrieval:

\rparagraph{Test-time refinement.} Pseudo-relevance feedback updates a single-hop query from retrieved passages, re-encoding them jointly into one query vector (ANCE-PRF; \citealp{yu2021anceprf}), combining embeddings \citep{li2023prf}, or refining a frozen encoder's query vector sequentially and interpolating it with the original query (DC-PRF; \citealp{albishre2026dcprf}). RDR instead trains the contextual update model itself and aggregates relevance scores across all search states.

\rparagraph{Decomposition-free multi-hop retrieval.} MDR and BeamDR condition subsequent retrieval on observed passages, as do earlier multi-step retrievers \citep{das2019multistep,asai2020pathretriever,khattab2021baleen}, and GRITHopper extends this with decoder-based instruction tuning \citep{xiong2021mdr,zhao2021beamdr,erker2026grithopper}. They learn chained updates, but return realized paths: documents that are scored but not selected are discarded, and each returned document is scored only by its own chain.

\rparagraph{Search and aggregation.} Fusing ranked lists over one index is classical \citep{fox1994combination,cormack2009rrf}, and fusing query variations improves effectiveness \citep{benham2017risk}. Chain of Retrieval (COR) decomposes a query paper into LLM-generated aspect queries, grows a tree by promoting retrieved papers to new queries, and fuses the lists post-order by reciprocal rank \citep{park2025cor}; MMR, JPR, and CoveR select complementary or covering evidence \citep{carbonell1998mmr,min2021jpr,ju2026cover}. None of these fuses produces states learned via an update conditioned on the observed artifacts.

RDR learns the contextual update of the first two lines of work, composes it recursively, and reads out the resulting sequence of states globally by their scores, so a candidate that several states score highly ranks high even if no path selected it. 
RDR's learned updates connect the aggregated states; the agreement among them thus reflects evidence gathered along the search, not just agreement between parallel views.

\section{Recursive Dense Retrieval}
\label{sec:method}
\sparagraph{Instruction-conditioned next-state prediction.}
Let $\mathcal D$ be a corpus with cached document vectors $e_d$. For an instruction $\iota$, query $q$, and ordered observations $O_s$, we define the search state $s$, next-step query vector $z_s$, and document scores $\ell_s(d)$ as
$s=[\iota;q;\texttt{ctx}(O_s)]$,
$z_s=f_\theta(s)$, and $\ell_s(d)=\cos(z_s,e_d)$, respectively, where $\texttt{ctx}$ produces a text representation of observations $O_s$ and $f_\theta$ denotes the encoder model (i.e., the contextual operator).
A retrieved document grounds the query prediction and can become an observation for the next step, that is, the next call to the same encoder. 
We serialize documents, tables, code, and conversations as text (the \texttt{ctx} function). As is common in instruction-tuned retrievers, root instructions are dataset-specific (Appendix~\ref{app:new-instructions}). Document embeddings $e_d$ remain fixed during the whole query-side search.

\begin{figure}[t]
\centering
\includegraphics[width=\linewidth]{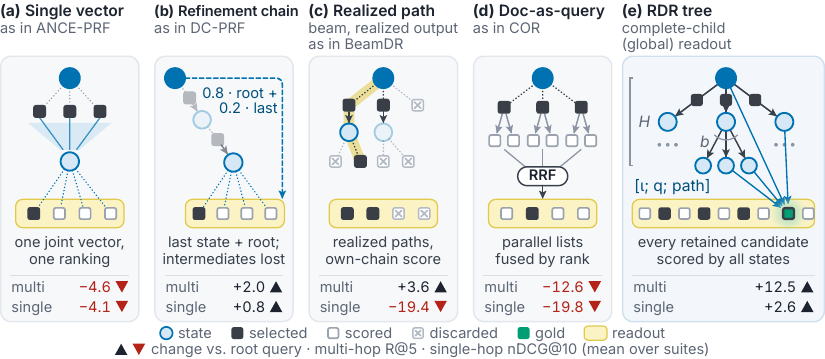}
\caption{\textbf{Search and readout strategies (under the same encoder).}
(a) Pseudo-relevance feedback encodes observations jointly into one query
vector. (b) As in DC-PRF, a refinement chain reads out its last state,
interpolated with the root. (c) Beam retrievers return realized paths, each
document scored by its own chain. (d) Promoting retrieved documents to queries
fuses parallel lists by rank. (e) RDR scores every retained candidate with all
learned states. Numbers: change w.r.t.\ the initial query in multi-hop \texttt{Recall@5} and
single-hop \texttt{nDCG@10} (Tables~\ref{tab:search-readout}
and~\ref{tab:new-singlehop-prior}); (c) is BeamDR on a 5-wide beam.}
\label{fig:new-families}
\vspace{-1em}
\end{figure}

The two instruction types induce complementary contextual views. \emph{Continuation} asks for still-missing evidence given the observations; \emph{recovery} pushes to revise the query to match the initial goal better. 
Recovery supplies the primary update for relevance refinement; continuation supplies the update for evidence completion, including aspect coverage. 
Because the instruction is part of the state $s$, re-encoding the same observed artifacts $O_s$ under continuation vs. recovery instruction types yields complementary retrieval views: a simple, parameter-free fusion of both can thus improve retrieval without changing the observed evidence or the traversal (Section~\ref{sec:rq1}; Appendix~\ref{app:auxiliary-current}). Both roles apply in both task families: on single-hop suites, trees driven by either instruction type improve over the root (Appendix~\ref{app:new-singlehop}); on multi-hop suites, re-encoding a continuation tree's observations with the recovery instruction yields a complementary view that alone ranks candidates about as well as the tree's own states and, fused with them, ranks best (Table~\ref{tab:recovery-only}).

\rparagraph{A retrieval tree with level-balanced aggregation}
\rdrconfig{H}{b} starts with the empty-context root and evaluates up to $H$ levels, counting the root as level 1, i.e., the deepest states have observed $H-1$ documents. Each expandable state selects up to $b$ documents, and each child appends one of those selected documents to its parent's observation path. We use \rdrconfig{H=4}{b=3} as a default configuration: $H=4$ matches the (up to) four hops of MuSiQue and GRITHopper's evaluation \citep{erker2026grithopper}, with at most $1+3+9+27=40$ primary query states and up to three ancestor documents at the last level. 
Our readout approach is agnostic to the search strategy: for each document $d$, we aggregate its relevances $p_s(d)$ across all states $s$. I.e., our readout $r$ equally applies to chains (i.e., greedy search), beams, and full search trees. Let $\mathcal C_s$ be the $K$ top-ranked documents for state $s$,  
let $F_h$ denote all states at a level $h$, and let $L$ be the number of levels for which $F_h \neq \emptyset$. We then compute the state-specific relevances $p_s(d)$ and the global readout $r(d)$ as follows:   
\begin{equation}
p_s(d)=
\frac{\mathbf 1[d\in\mathcal C_s]\exp(\ell_s(d)/\tau)}
{\sum_{u\in\mathcal C_s}\exp(\ell_s(u)/\tau)},\qquad
r(d)=\frac1L\sum_h\frac1{|F_h|}\sum_{s\in F_h}p_s(d).
\label{eq:readout}
\end{equation}
Unless specified otherwise, we set $\tau=0.05$, and retrieve top $K=|\mathcal C_s|=200$ documents per state.

Our readout is an instance of a CombSUM aggregation \citep{fox1994combination}: within each search level (i.e., depth of the search tree), we average the softmax-normalized top-$K$ scores with equal weight.      
Each state contributes its sparse score distribution $p_s$ over its top-$K$ candidates, covering many documents beyond those selected to extend the tree (i.e., $K=200 \gg b=3$). As a result, a document ranks high when it appears in $\mathcal C_s$ across many states at different levels, with later-level states re-scoring documents that earlier-level states retrieved. Branching induces alternate observation paths. Level-balancing lets these paths contribute without overweighting larger frontiers and keeps the root's goal anchored. Appendix~\ref{app:operator-contract} specifies output processing; Figure~\ref{fig:new-families} contrasts our readout against prior approaches. The \sitename{} walks through Equation~\ref{eq:readout} on a \sitepage{docs/readout/global/}{toy tree} and animates each \sitelink{combinations/}{search--readout combination}.

\section{Recursive Retrieval Worlds}
\label{sec:data}
\subsection{Training corpus}
\label{sec:data-corpus}
RRW contains 4.75 million training samples. Each sample pairs an instruction and query with a target artifact and, where available, observed context (Section~\ref{sec:method}). Contextual samples include evidence-chain prefixes, document- and dialogue-conditioned queries, constructed information worlds, and recovery examples. Standard query--target samples complement this supervision to retain single-hop retrieval performance.
The dataset contains 2.03 million multi-hop samples (42.72\%) and the remaining 57.28\% are single-hop samples, including contextual tasks. Across both groups, 1.04 million samples (21.97\%) provide recovery supervision.

\subsection{Contextualization and information-world construction}
\label{sec:data-construction}
\begin{figure}[t]
\centering
\includegraphics[width=\linewidth]{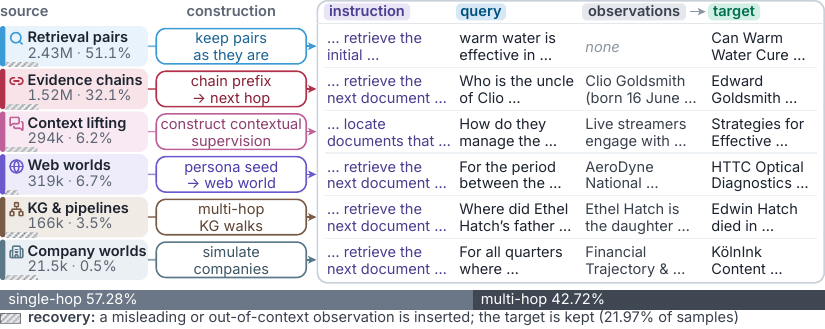}
\caption{\textbf{Recursive Retrieval Worlds: many sources, one training tuple.}
Retrieval pairs, evidence chains, contextualized tasks, and constructed web,
knowledge-graph, and company worlds all become the
instruction--query--observation--target tuple used by RDR's update; recovery
samples (21.97\%) insert a misleading observation and keep the target.}
\label{fig:crosstask}
\vspace{-1em}
\end{figure}

We combine existing retrieval datasets with contextual transformations and synthetic information worlds. \textbf{Existing evidence chains} come from multi-hop QA---MuSiQue \citep{trivedi2022musique}, HotpotQA \citep{yang2018hotpotqa}, and 2WikiMultiHopQA \citep{ho2020twowiki}---and fact-checking, including HoVer \citep{jiang2020hover} and EX-FEVER \cite{ma2023exfever}: these are the five training datasets of GRITHopper \citep{erker2026grithopper}, with chains of up to four documents (MDR and BeamDR train on two-hop chains). BrowseComp+ \cite{chen2025browsecompplus} and FanOutQA \cite{zhu2024fanoutqa}, in contrast, need evidence from a median of six different source documents per question (Table~\ref{tab:gold-structure}). Each successful prefix provides observations to predict the next artifact. \textbf{Context lifting} turns reasoning and instruction supervision into document- and dialogue-conditioned transitions (Doc-ReasonIR, Chat-ReasonIR, and Doc-Promptriever; \citealp{shao2025reasonir,weller2025promptriever}), whereas \textbf{constructed} company and web \textbf{worlds} utilize personas as seeds \cite{chan2024scalingsyntheticdatacreation} to supply complementary-evidence and constrained-chain supervision beyond four documents: 96k of their 341k samples target the fifth to eighteenth document of a chain or an evidence set (see Figure~\ref{fig:crosstask} and Appendix~\ref{app:training-data} for more details). Our \sitepage{data-viewer/}{data viewer} shows 50 samples of each of our splits (e.g., \sitelink{data-viewer/\#doc-promptriever}{Doc-Promptriever}, \sitelink{data-viewer/\#chat-reasonir}{Chat-ReasonIR}) and the prompts and intermediate outputs of our \sitelink{data-viewer/construction/}{data construction}.

\textbf{Recovery supervision} contextualizes any sample, including plain single-hop query--target pairs: it inserts a misleading observation, a hard negative, or an out-of-context document while keeping the target, so the encoder learns to return to the original need from a misleading context. Samples that already carry context, such as dialogues and evidence-chain prefixes, also receive the observation. Recovery covers 1.04 million samples (21.97\%), including recovery versions of 63 existing single-hop datasets for code, SQL, tool-call, and chat retrieval (hatched in Figure~\ref{fig:crosstask}).  At test time, the tree's retrieved documents replace these observations.

\subsection{Training}
\label{sec:training}
For state $s$, target $d^+$, and hard/in-batch alternatives $\mathcal N_s$, we compute the following loss:

\vspace{-0.5em}

\begin{equation}
\mathcal L(s,d^+)=-\log
\frac{\exp(\cos(f_\theta(s),e_{d^+})/\tau_{\rm train})}
{\sum_{d\in\{d^+\}\cup\mathcal N_s}
 \exp(\cos(f_\theta(s),e_d)/\tau_{\rm train})}.
\label{eq:index-conditional}
\end{equation}

\vspace{-0.5em}

\noindent Targets $d^+$ are (pre-)indexed, with embeddings $e_{d^+}$. We tokenize training queries and passages to at most 4,096 and 2,048 tokens, respectively, truncating when needed. We fully fine-tune Qwen3-Embedding-8B \citep{zhang2025qwen3embedding} with $\tau_{\rm train}=0.02$ over one hard negative per sample and in-batch negatives shared across devices, a learning rate of $10^{-5}$ with a warmup--stable--decay schedule, and an effective batch size of 2,048 on 32 A100 GPUs, using gradient caching \citep{gao2021gradcache}. We shuffle the mixture without any task-based loss weighting. We train RDR-8B for one epoch on 4.75 million samples (further training details are in Appendix~\ref{app:training-data}).
For constructed samples, we apply source-specific quality checks, de-duplication, and negative validation (details in Appendix~\ref{app:training-data}); these recipes will accompany the data release.

\subsection{Evaluation Setup}
\label{sec:setup}
\rparagraph{Benchmarks.} BRIGHT \citep{su2024bright} tests reasoning-intensive retrieval; NanoBEIR \citep{zetaalpha2024nanobeir,thakur2021beir} general retrieval, CoIR \citep{li2024coir} code retrieval, ToolRet \citep{shi2025toolret} tool selection, and TopiOCQA \citep{adlakha2022topiocqa} conversational retrieval. These use \texttt{nDCG@10}; BRIGHT-Pro \citep{zhao2026brightpro} uses $\alpha$-\texttt{nDCG@10}.
MuSiQue \citep{trivedi2022musique} and BrowseComp+ \citep{wei2025browsecomp,chen2025browsecompplus} assess chained-evidence retrieval; FanOutQA \citep{zhu2024fanoutqa} and FRAMES \citep{krishna2024frames} assess evidence-group coverage. We report \texttt{Recall@5/@10} (labels in Appendix~\ref{app:operator-contract}). 

\rparagraph{Baselines.} We test how close RDR comes to specialist approaches in respective tasks, while generalizing across all retrieval task families. Baselines thus comprise general-purpose embedders: Qwen3-Embedding-8B as RDR's initialization, and Octen \citep{octen2025}, as well as specialist models for one task family: ReasonIR \citep{shao2025reasonir} and BGE-Reasoner \citep{chen2026reasonembed} for reasoning-intensive retrieval, ChatRetriever \citep{mao2024chatretriever} for conversational retrieval, CoveR \citep{ju2026cover} for coverage, and GRITHopper-7B, a recursively applied bidirectional encoder, for multi-hop retrieval; for each we adopt their respective recommended inference procedure. We provide the results of our tree-based readout on top of GRITHopper's encoder in Appendix~\ref{app:grithopper-tree}. The initialization runs under the same search as RDR over its own document index. For the five \texttt{nDCG@10} suites, the primary tree uses the recovery instruction at every context-bearing level; evidence completion and BRIGHT-Pro use continuation, with one wording for all suites (Appendix~\ref{app:new-instructions}). Recovery fusion (explained in Appendix~\ref{app:auxiliary-current}) and Assembly (explained in Appendix~\ref{app:new-assembly}) are optional extensions and are reported separately from the primary tree.

\section{Experiments}
\label{sec:experiments}
\setlength{\belowcaptionskip}{6pt}

\subsection{RQ1: Multi-hop retrieval from depth to width}
\label{sec:rq1}
Table \ref{tab:main-multihop} shows effectiveness in retrieving chained evidence (depth-based multi-hop) and covering complementary source groups (width-based multi-hop); the latter requires selecting evidence across paths rather than extending a single evidence chain.
\begin{table}[t]
\centering
\renewcommand{\arraystretch}{0.9}
\small\setlength{\tabcolsep}{5pt}
\caption{Multi-hop retrieval, \texttt{Recall@5/@10}.
Assembly selects ten documents from the tree's own pool. Recovery: an
optional z-agreement aggregation (not a change to the default aggregator from Eq.~\ref{eq:readout})
\mbox{(see Appendix~\ref{app:z-agreement})}. Bold: best without the
optional extensions.}\label{tab:main-multihop}
\scalebox{0.85}{%
\begin{tabular}{@{}lrrrrrrrr@{}}
\toprule
& \multicolumn{4}{c}{\textbf{\texttt{Chained evidence}}} & \multicolumn{4}{c}{\textbf{\texttt{Coverage}}}\\
\cmidrule(lr){2-5}\cmidrule(lr){6-9}
& \multicolumn{2}{c}{\textbf{\texttt{MuSiQue}}} & \multicolumn{2}{c}{\textbf{\texttt{BrowseComp+}}}
& \multicolumn{2}{c}{\textbf{\texttt{FanOutQA}}} & \multicolumn{2}{c}{\textbf{\texttt{FRAMES}}}\\
\cmidrule(lr){2-3}\cmidrule(lr){4-5}\cmidrule(lr){6-7}\cmidrule(lr){8-9}
\textbf{\texttt{Model / configuration}} & \textbf{\texttt{R@5}} & \textbf{\texttt{R@10}} & \textbf{\texttt{R@5}} & \textbf{\texttt{R@10}} & \textbf{\texttt{R@5}} & \textbf{\texttt{R@10}} & \textbf{\texttt{R@5}} & \textbf{\texttt{R@10}}\\
\midrule
\texttt{Qwen3-Embedding-8B}, single-step  & \cMusa{63.16} & \cMusb{72.08} & \cBca{14.70} & \cBcb{19.98} & \cFana{26.79} & \cFanb{40.43} & \cFra{67.80} & \cFrb{77.99}\\
\quad same raw tree, \rdrconfig{4}{3}  & \cMusa{62.68} & \cMusb{75.51} & \cBca{16.91} & \cBcb{25.40} & \cFana{27.65} & \cFanb{40.04} & \cFra{68.25} & \cFrb{76.62}\\
\texttt{ReasonIR-8B}, single-step  & \cMusa{53.43} & \cMusb{63.77} & \cBca{9.86} & \cBcb{14.20} & \cFana{28.40} & \cFanb{42.70} & \cFra{63.05} & \cFrb{74.30}\\
\texttt{Octen-Embedding-8B}, single-step  & \cMusa{62.20} & \cMusb{71.20} & \cBca{14.66} & \cBcb{20.77} & \cFana{26.28} & \cFanb{37.59} & \cFra{64.75} & \cFrb{76.28}\\
\texttt{BGE-Reasoner-8B}, single-step  & \cMusa{44.95} & \cMusb{56.61} & \cBca{12.12} & \cBcb{17.05} & \cFana{28.65} & \cFanb{42.44} & \cFra{58.55} & \cFrb{69.53}\\
\texttt{CoveR} (0.1B), single-step  & \cMusa{50.32} & \cMusb{58.15} & \cBca{7.87} & \cBcb{10.98} & \cFana{20.59} & \cFanb{29.26} & \cFra{54.64} & \cFrb{64.87}\\
\texttt{GRITHopper-7B}, recursive  & \cMusa{78.55} & \cMusb{86.87} & \cBca{12.98} & \cBcb{18.04} & \cFana{31.96} & \cFanb{43.83} & \cFra{74.08} & \cFrb{83.51}\\
\midrule
\rdrconfig{1}{0} (single-step)  & \cMusa{58.51} & \cMusb{65.99} & \cBca{16.87} & \cBcb{23.10} & \cFana{28.63} & \cFanb{42.72} & \cFra{66.77} & \cFrb{76.83}\\
\rdrconfig{4}{3}  & \bMusa{80.14} & \bMusb{87.41} & \bBca{25.28} & \bBcb{33.38} & \bFana{37.78} & \bFanb{57.07} & \bFra{77.41} & \bFrb{86.28}\\
\quad $+$ recovery (z-agreement)  & \cMusa{81.45} & \cMusb{87.56} & \cBca{25.28} & \cBcb{35.02} & \cFana{40.66} & \cFanb{60.26} & \cFra{77.89} & \cFrb{87.21}\\
\quad $+$ Assembly  & \cMusa{79.62} & \cMusb{82.86} & \cBca{23.63} & \cBcb{30.23} & \cFana{49.29} & \cFanb{63.52} & \cFra{79.20} & \cFrb{83.43}\\
\bottomrule
\end{tabular}%
}
\end{table}

RDR-8B with \rdrconfig{4}{3} improves over single-step retrieval (i.e., root query) by $21.63$, $8.41$, $9.15$, and $10.63$ \texttt{Recall@5} points on MuSiQue, BrowseComp+, FanOutQA, and FRAMES, respectively. It significantly exceeds GRITHopper on all four suites (by 1.6--12.3 \texttt{Recall@5} points; with all 95\% confidence intervals above zero). 
Under the same search tree, the initialization (Qwen3-Embedding-8B) moves marginally ($-0.48$, $+2.21$, $+0.86$, and $+0.45$). This proves that the RDR's gains stem from its contextual update operator (RDR-8B) and the readout strategy, and not merely from more search (i.e., test-time) compute.
The \sitepage{retrieval-comparison/}{\sitename} compares models' rankings for example queries.

Re-encoding the same non-root contexts in a recovery view (i.e., with a recovery instead of continuation instruction), which marks the last observation as incorrect, leaves the primary traversal unchanged. Optional z-agreement aggregation of the two views improves performance by an average of $1.17$ \texttt{Recall@5} points, suggesting that multi-hop retrieval may benefit from complementary instruction-conditioned views (i.e., encodings) of the same observations. GRITHopper, trained only to continue evidence chains, cannot recover in this way. 
Appendix~\ref{app:auxiliary-current} specifies actual recovery eligibility and the alternative level-only readout.

An optional Assembly, a set-conditioned selection of ten documents from the tree's candidate pool (Appendix~\ref{app:new-assembly}), targets redundant evidence across branches: it adds 11.51 \texttt{Recall@5} on FanOutQA and 1.79 on FRAMES but costs 0.52 on MuSiQue and 1.65 on BrowseComp+ (more in Appendix~\ref{app:assembly}).

\begin{takeaway}[title={Takeaway --- RQ1}]
Our RDR decomposition-free encoder (with the global readout strategy) outperforms a multi-hop specialist GRITHopper on all multi-hop suites. Under the same search tree, RDR's backbone (Qwen3-Embedding-8B) yields marginal gains, rendering RDR-8B highly effective. 
\end{takeaway}

\subsection{RQ2: Does recursion also improve single-hop retrieval?}
\label{sec:rq2}
\begin{table}[t]
\renewcommand{\arraystretch}{0.9}
\centering\small\setlength{\tabcolsep}{2.5pt}
\caption{Single-hop retrieval, \texttt{nDCG@10} (BRIGHT-Pro: $\alpha$-\texttt{nDCG@10}).
\rdrconfig{4}{3} uses continuation for BRIGHT-Pro and recovery for the
other suites. BRIGHT includes all twelve domains. Avg. weights the other
five suites equally, excluding BRIGHT-Pro's different metric.
Shallow-breadth controls retain their single-observation configuration
and paired root baseline (Appendix~\ref{app:depth}).}
\label{tab:main-singlehop}
\vspace{2pt}
\scalebox{0.85}{%
\begin{tabular}{@{}lr|rrrrrr@{}}
\toprule
\textbf{\texttt{Model/configuration}} & \textbf{\texttt{BRIGHT-Pro}} & \textbf{\texttt{BRIGHT}} & \textbf{\texttt{NanoBEIR}} & \textbf{\texttt{ToolRet}} & \textbf{\texttt{CoIR}} & \textbf{\texttt{TopiOCQA}} & \textbf{\texttt{Avg.}}\\
\midrule
\texttt{Qwen3-Embedding-8B} & \cBpro{43.76} & \cBri{23.17} & \bNano{71.74} & \cTool{44.72} & \bCoir{79.93} & \cTopi{59.40} & \cAvg{55.79}\\
\texttt{ReasonIR-8B} & \cBpro{34.98} & \cBri{24.18} & \cNano{59.81} & \cTool{40.59} & \cCoir{56.81} & \cTopi{42.61} & \cAvg{44.80}\\
\texttt{Octen-Embedding-8B} & \cBpro{35.10} & \cBri{20.45} & \cNano{69.35} & \cTool{43.96} & \cCoir{78.88} & \cTopi{55.02} & \cAvg{53.53}\\
\texttt{BGE-Reasoner-8B} & \bBpro{61.82} & \bBri{36.97} & \cNano{60.90} & \cTool{42.26} & \cCoir{65.32} & \cTopi{41.85} & \cAvg{49.46}\\
\texttt{ChatRetriever-7B} & \cBpro{8.72} & \cBri{10.73} & \cNano{56.12} & \cTool{34.06} & \cCoir{49.90} & \cTopi{69.02} & \cAvg{43.97}\\
\midrule
\rdrconfig{1}{0} (single-step, no context) & \cBpro{55.92} & \cBri{29.02} & \cNano{66.55} & \cTool{46.45} & \cCoir{78.77} & \cTopi{63.37} & \cAvg{56.83}\\
\rdrconfig{4}{3} (shared tree) & \bBpro{61.13} & \bBri{30.84} & \bNano{68.13} & \cTool{48.04} & \bCoir{78.88} & \bTopi{70.79} & \bAvg{59.34}\\
\midrule
\multicolumn{8}{@{}l}{\emph{Ablation: shallow breadth, same operator, $H=2$}}\\
\rdrconfig{2}{2} & \cBpro{58.85} & \cBri{29.90} & \cNano{67.49} & \cTool{47.62} & \cCoir{78.79} & \cTopi{64.00} & \cAvg{57.56}\\
\rdrconfig{2}{8} & \cBpro{59.23} & \cBri{30.16} & \cNano{67.96} & \bTool{48.08} & \cCoir{78.84} & \cTopi{66.49} & \cAvg{58.31}\\
\rdrconfig{2}{16} & \cBpro{58.86} & \cBri{30.35} & \cNano{68.01} & \cTool{47.99} & \cCoir{78.84} & \cTopi{66.73} & \cAvg{58.38}\\
\bottomrule
\end{tabular}%
}
\vspace{-1em}
\end{table}

Table \ref{tab:main-singlehop} summarizes the single-hop retrieval results. RDR improves over its own root (i.e., single-step retrieval with RDR-8B) on all five primary suites and has the highest mean among the evaluated models. %
Some specialist models have an advantage on their specialized tasks (e.g., RDR trails BGE-Reasoner by 6.1 on BRIGHT), but fall far below RDR elsewhere (five-suite means 49.5 for BGE-Reasoner and 44.0 for ChatRetriever vs. RDR's 59.3). In contrast, RDR exceeds the conversational specialist and nearly matches BGE-Reasoner on the multi-aspect BRIGHT-Pro benchmark. 
Contextual states help the most when the information need unfolds over a dialogue or exhibits several aspects: our global-tree readout brings 7.4 points over single-step RDR retrieval on the conversational benchmark (TopiOCQA), slightly outperforming the specialist 
ChatRetriever's 69.02 (Appendix~\ref{app:paired-recursion}); the tree-readout also brings 5.21 performance points on BRIGHT-Pro. On BRIGHT, NanoBEIR, and ToolRet, the gains over the root are smaller but consistent (1.6--1.8 points); they are only marginal on CoIR ($+0.11$). The cross-task utility stems from recursive inference: on NanoBEIR, RDR's single-step retrieval trails the backbone Qwen by 5.1 points, but the tree recovers 1.6 points.

\rparagraph{Multi-aspect reasoning retrieval.} BRIGHT-Pro's weighted-aspect evaluation \citep{zhao2026brightpro} credits covering several aspects of a reasoning-intensive query. Here, the continuation tree gains 5.2 points over its root, the largest test-time gain among the reasoning suites, and reaches 61.1, nearly closing its root's 5.9-point gap to BGE-Reasoner (61.8) (see the Appendix~\ref{app:bright-domains}).

\begin{takeaway}[title={Takeaway --- RQ2}]
Recursion also helps single-hop retrieval, but only with a trained contextual update: the same tree adds 2.50 points to RDR's five-suite mean and costs the initialization 1.35. The gains are largest on conversational and multi-aspect reasoning retrieval and smaller but positive on the other suites.
\end{takeaway}

\subsection{RQ3: Generalization over test-time depth and breadth}
\label{sec:rq3}
Our training supervision consists only of individual state updates; we compose them by width and depth at inference to construct the search tree. We next analyze the depth-breadth tradeoffs under a fixed number of states (i.e., tree nodes).

\rparagraph{Depth and breadth.} \rdrconfig{2}{m} denotes a root followed by $m$ independently observed candidates, read out the same way; it requires $1+m$ encodings in two dependent rounds (compared to four rounds in \rdrconfig{4}{3}). At a maximum of 40 states, \rdrconfig{4}{3} exceeds \rdrconfig{2}{39} on all multi-hop suites, by 5.9--13.2 \texttt{Recall@5} points (Table~\ref{tab:multihop-ladder}). On single-hop tasks, searching over shallow trees improves the respective root performance by 0.77, 1.51, and 1.59 mean points for $m=2, 8, 16$, respectively (Figure~\ref{fig:breadth-scaling}). On TopiOCQA, the recovery tree gains 7.4 points at its first contextual level and retains this gain through to $H=4$ (Table~\ref{tab:chat-prefix}).

\rparagraph{Quality--cost trade-off.} On MuSiQue, \rdrconfig{3}{3} reaches 79.9 \texttt{Recall@5} at 0.36 s/query, versus 80.1 at 1.02 s/query for \rdrconfig{4}{3} (Table~\ref{tab:wallclock}). Shallow trees batch independent updates in two rounds, which offers a lower-cost operation in single-hop retrieval. With the global readout, a single \textit{chain} of four encodings reaches 80.7 \texttt{Recall@5} on MuSiQue at 0.15\,s/query and 53.9 mean \texttt{Recall@5} over the four suites, which is 1.2 points below the full-tree performance (Table~\ref{tab:search-readout}b); while the chain is more efficient, the tree is a more robust all-rounder.

\begin{takeaway}[title={Takeaway --- RQ3}]
At a fixed budget of 40 states, depth beats breadth on multi-hop retrieval by 5.9--13.2 \texttt{Recall@5}. But breadth helps even with shallow trees (depth 2) in single-hop retrieval; \rdrconfig{3}{3} retains 99.7\% of \rdrconfig{4}{3} \texttt{Recall@5} performance (on MuSiQue), at about a third of the latency.
\end{takeaway}

\subsection{RQ4: Search and readout across retrieval tasks}
\label{sec:rq4}
Search determines which states form, whereas readout determines how states' scores turn into a document ranking. We now cross the design choices for both.
\begin{table}[t]
\renewcommand{\arraystretch}{0.9}
\centering\small\setlength{\tabcolsep}{4pt}
\caption{Search and readout under one encoder (RDR-8B, same index).
Multi-hop: mean \texttt{Recall@5} over four suites; single-hop: mean \texttt{nDCG@10} over
the five suites of Table~\ref{tab:main-singlehop} (recovery instruction;
CoIR on a 17,901-query sample). (a) Inference forms of prior work with RDR's
encoder, evaluated as ranked lists; DC-PRF at its root weight $\lambda=0.8$.
(b) RDR's states on each search under three readouts; single-hop path
products are completed with the root ranking. $^\ast$Built to return chains
or paper sets; values in Table~\ref{tab:new-singlehop-prior}. Bold: best in
(a). Per-suite results: Appendices~\ref{app:new-readout},
\ref{app:new-singlehop}, and~\ref{app:inference-factorization}.}
\label{tab:search-readout}
\vspace{2pt}
\scalebox{0.85}{%
\begin{tabular}{@{}llrr@{}}
\toprule
 & \textbf{\texttt{Search / readout}} & \textbf{\texttt{Multi-hop}} & \textbf{\texttt{Single-hop}}\\
\midrule
\multicolumn{4}{@{}l}{\textit{(a) Configurations}}\\
Root query & --- & \cMh{42.70} & \cAvg{56.78}\\
as in ANCE-PRF & joint feedback / single vector & \cMh{38.15} & \cAvg{52.71}\\
as in DC-PRF & chain / last state, root-interpolated & \cMh{44.68} & \cAvg{57.57}\\
as in BeamDR & beam ($W{=}5$ / $13$) / probability chain & \texttt{46.30} / \texttt{40.63} & n/a$^\ast$\\
as in MDR & beam ($W{=}5$ / $13$) / sequence sum & \texttt{44.72} / \texttt{38.98} & n/a$^\ast$\\
as in COR & document-as-query tree / rank fusion & \cMh{30.08} & n/a$^\ast$\\
RDR & learned tree / global readout & \bMh{55.15} & \bAvg{59.34}\\
\midrule
\multicolumn{4}{@{}l}{\textit{(b) Readout versus search}}\\
 & chain / terminal state & \cMh{32.19} & \cAvg{54.31}\\
 & chain / global readout & \cMh{53.91} & \cAvg{57.95}\\
 & beam ($W{=}13$) / path product & \cMh{42.77} & \cAvg{56.68}\\
 & beam ($W{=}13$) / global readout & \cMh{53.88} & \cAvg{59.60}\\
 & learned tree / path product & \cMh{52.69} & \cAvg{57.65}\\
 & document-as-query tree / global readout & \cMh{40.41} & \cAvg{55.03}\\
\bottomrule
\end{tabular}%
}
\vspace{-1em}
\end{table}

Table~\ref{tab:search-readout}a shows the inference forms of prior retrievers with our RDR-8B encoder (i.e., without their training). RDR stays above all of them. On multi-hop retrieval, DC-PRF's root interpolation and a 5-wide beam (as in BeamDR) gain 2.0–3.6 points over the root alone, while chain-ordered outputs help most on FanOutQA, where whole chains cover more distinct evidence. On single-hop retrieval, DC-PRF's interpolation gains 0.8 points over the root but stays 1.8 points below RDR; the joint feedback inference loses 4.1 points. The beam and document-expansion outputs are built to return chains or paper sets, not to rank one information need; they thus fall 19--23 points below the root (Appendix~\ref{app:new-singlehop}). RDR improves over the root in both task families ($+12.5$ \texttt{Recall@5}, $+2.6$ \texttt{nDCG@10}), and 
\looseness=-1 Table~\ref{tab:search-readout}b reveals why: the readout is critical. With the global readout, chain, beam, and tree reach 53.9--55.2 mean \texttt{Recall@5} and 58.0--59.6 \texttt{nDCG@10}: the search matters far less than the readout; branching adds significant \texttt{Recall@5} gains over a single chain on BrowseComp+ ($+2.14$) and FRAMES ($+3.32$) but not on MuSiQue or FanOutQA (Appendix~\ref{app:inference-factorization}). With RDR's encoder, every learned search with the global readout stays above the strongest baseline means in Tables~\ref{tab:main-multihop} and~\ref{tab:main-singlehop} (49.4 \texttt{Recall@5} and 55.8 \texttt{nDCG@10}). The path product, in contrast, gains 10 points over the root and almost nothing over the beam, whose top ranks are all root document picks. 
On the same tree, and at no extra cost, the global readout exceeds the path product by a mean of 2.5 \texttt{Recall@5} points on multi-hop and 1.7 \texttt{nDCG@10} points on single-hop retrieval. These gains stem from re-scoring selected documents with all states (Appendices~\ref{app:new-readout} and~\ref{app:new-singlehop}); documents supported by more states are more often relevant at every root-score level (Figure~\ref{fig:new-visits}).

States must be learned: using document-as-query expansion instead, with the same readout, results in a massive 14.7 pp drop (App~\ref{app:new-docquery}); the same tree also costs the backbone 1.3 \texttt{nDCG@10} points (Sec~\ref{sec:rq2}).

\begin{takeaway}[title={Takeaway --- RQ4}]
RDR outperforms inference forms of prior retrievers: the readout is key, not the search strategy. Scoring every candidate with all learned states outperforms path-based scoring.
\end{takeaway}

\section{Ablations and further analysis}
\label{sec:ablations}
Two controls isolate RDR's components: backbone under the same tree (learned update versus inference computation; Sections~\ref{sec:rq1}--\ref{sec:rq2}) and a fixed encoder (readout versus search; Section~\ref{sec:rq4}). At matched shallow budgets, RDR improves over its own root in all eight single-hop suite/budget cells and the backbone in none (Appendix~\ref{app:training-data}, Table~\ref{tab:context-response}). RDR's candidate pools also carry over to LLM re-ranking: a 27B listwise judge re-ranking of RDR's top-50 exceeds the same judge on the single-query pool by 2.3--10.2 \texttt{Recall@5} on all four multi-hop suites (Appendix~\ref{app:rq5}).

\section{Conclusion}
\label{sec:conclusion}
RDR composes learned, instruction-conditioned state updates without decomposition or a generator and reads out the resulting tree globally. One operator refines single-hop queries over documents, dialogues, code, and tools, follows evidence chains, and collects complementary evidence; its global readout outperforms path scoring and inference of prior retrievers. Under the same search, the backbone model gains little. In sum, RDR offers a unified framework for recursive dense retrieval. 

\subsubsection*{Reproducibility statement}
Appendix~\ref{app:operator-contract} specifies evaluation, scoring, and input-processing settings; Appendix~\ref{app:training-data} describes the training corpus and optimization. The \sitecode{code repository} contains the \texttt{rdr} package, including evaluation code, input templates, and \sitelink{docs/reproduce/}{one configuration per group of tables}, documented on the \sitepage{docs/}{\sitename}. Upon publication, we will release the model weights, construction recipes, and source-level data documentation. We will distribute RRW components in the forms permitted by their upstream terms.

\subsubsection*{AI use statement}
LLMs generated and transformed synthetic training examples. LLM assistants also supported implementation, debugging, log analysis, result aggregation, and manuscript editing. The authors are responsible for the research questions, method, experimental design, and claims, and verify reported results against their evaluation outputs.

\section{Limitations}
\label{sec:limitations}
RDR trades additional query-side encoding for contextual retrieval. Instructions specify the retrieval objective, and performance varies across benchmarks. We set the readout temperature and candidate depth for RDR and did not retune them for other encoders. Multi-hop evaluation uses the benchmark-provided corpora (11.7k--100k documents) and TopiOCQA, a shared 1M-passage corpus, all with exact search; full-Wikipedia indices, approximate search, and a comparison with LLM-driven query decomposition remain open. Differences from GRITHopper include the backbone, training data, and objective. Training at this scale comprises one RRW run; multi-seed estimates remain future work.

\subsubsection*{Acknowledgments}
We gratefully acknowledge support from the hessian.AI Service Center (funded by the German Federal Ministry of Research, Technology, and Space, BMFTR, grant no.~16IS22091) and the hessian.AI Innovation Lab (funded by the Hessian Ministry for Digital Strategy and Innovation, grant no.~S-DIW04/0013/003). Additionally, our work is supported by the German Federal Ministry of Education and Research and the Hessian Ministry of Higher Education, Research, Science and the Arts within their joint support of the National Research Center for Applied Cybersecurity ATHENE. We also thank the Gauss Center for Supercomputing e.\,V.\ (GCS) for providing computing time on the Supercomputer JUWELS at the J\"ulich Supercomputing Center supported by GCS through funding by the German Federal Ministry of Research, Technology and Space and the Ministry of Culture and Science of the State of North Rhine-Westphalia.

\bibliography{references}

@inproceedings{wang2026srrag,
  author = {Zehua Wang and Zhaojin Zhang and Boyu Qiu and Xiaolong Weng and Ying Xiong and Buzhou Tang and Min Zhang},
  title = {{SR-RAG}: Verifiable Multi-Hop Reasoning via On-the-fly Symbolic Graph Construction},
  booktitle = {Findings of the Association for Computational Linguistics: ACL 2026},
  year = {2026},
  pages = {38588--38606},
  doi = {10.18653/v1/2026.findings-acl.1922},
  url = {https://aclanthology.org/2026.findings-acl.1922/},
}

@inproceedings{liu-etal-2026-agentic,
    title = "Agentic-{R}: Learning to Retrieve for Agentic Search",
    author = "Liu, Wenhan  and
      Ma, Xinyu  and
      Zhu, Yutao  and
      Li, Yuchen  and
      Shi, Daiting  and
      Yin, Dawei  and
      Dou, Zhicheng",
    editor = "Liakata, Maria  and
      Moreira, Viviane P.  and
      Zhang, Jiajun  and
      Jurgens, David",
    booktitle = "Findings of the {A}ssociation for {C}omputational {L}inguistics: {ACL} 2026",
    month = jul,
    year = "2026",
    address = "San Diego, California, United States",
    publisher = "Association for Computational Linguistics",
    url = "https://aclanthology.org/2026.findings-acl.785/",
    doi = "10.18653/v1/2026.findings-acl.785",
    pages = "15987--16005",
    ISBN = "979-8-89176-395-1"
}

@article{wang2025chain,
  title={Chain-of-retrieval augmented generation},
  author={Wang, Liang and Chen, Haonan and Yang, Nan and Huang, Xiaolong and Dou, Zhicheng and Wei, Furu},
  journal={Advances in Neural Information Processing Systems},
  volume={38},
  pages={59888--59915},
  year={2025}
}

@misc{chan2024scalingsyntheticdatacreation,
      title={Scaling Synthetic Data Creation with 1,000,000,000 Personas}, 
      author={Tao Ge and Xin Chan and Xiaoyang Wang and Dian Yu and Haitao Mi and Dong Yu},
      year={2025},
      eprint={2406.20094},
      archivePrefix={arXiv},
      primaryClass={cs.CL},
      url={https://arxiv.org/abs/2406.20094}, 
}

@inproceedings{asai2022tart,
    title = "Task-aware Retrieval with Instructions",
    author = "Asai, Akari  and
      Schick, Timo  and
      Lewis, Patrick  and
      Chen, Xilun  and
      Izacard, Gautier  and
      Riedel, Sebastian  and
      Hajishirzi, Hannaneh  and
      Yih, {Wen-tau}",
    booktitle = "Findings of the Association for Computational Linguistics: ACL 2023",
    month = jul,
    year = "2023",
    address = "Toronto, Canada",
    publisher = "Association for Computational Linguistics",
    url = "https://aclanthology.org/2023.findings-acl.225/",
    doi = "10.18653/v1/2023.findings-acl.225",
    pages = "3650--3675"
}

@inproceedings{asai2024selfrag,
  author = {Akari Asai and Zeqiu Wu and Yizhong Wang and Avirup Sil and Hannaneh Hajishirzi},
  title = {{Self-RAG}: Learning to Retrieve, Generate, and Critique through Self-Reflection},
  booktitle = {The Twelfth International Conference on Learning Representations},
  year = {2024},
  url = {https://arxiv.org/abs/2310.11511},
}

@article{wei2025browsecomp,
  author = {Jason Wei and Zhiqing Sun and Spencer Papay and Scott McKinney and Jeffrey Han and Isa Fulford and Hyung Won Chung and Alex Tachard Passos and William Fedus and Amelia Glaese},
  title = {{BrowseComp}: A Simple Yet Challenging Benchmark for Browsing Agents},
  journal = {arXiv preprint arXiv:2504.12516},
  year = {2025},
  url = {https://arxiv.org/abs/2504.12516},
}

@inproceedings{chen2025browsecompplus,
    title = "{BrowseComp-Plus}: A Fair and Disentangled Evaluation Benchmark for Deep Search Agents",
    author = "Chen, Zijian  and
      Ma, Xueguang  and
      Zhuang, Shengyao  and
      Nie, Ping  and
      Zou, Kai  and
      Sharifymoghaddam, Sahel  and
      Liu, Andrew  and
      Green, Joshua  and
      Patel, Kshama  and
      Meng, Ruoxi  and
      Su, Mingyi  and
      Li, Yanxi  and
      Hong, Haoran  and
      Shi, Xinyu  and
      Liu, Xuye  and
      Oyarhoseini, Hosna  and
      Thakur, Nandan  and
      Zhang, Crystina  and
      Gao, Luyu  and
      Chen, Wenhu  and
      Lin, Jimmy",
    booktitle = "Proceedings of the 64th Annual Meeting of the {A}ssociation for {C}omputational {L}inguistics (Volume 1: Long Papers)",
    month = jul,
    year = "2026",
    address = "San Diego, California, United States",
    publisher = "Association for Computational Linguistics",
    url = "https://aclanthology.org/2026.acl-long.1023/",
    doi = "10.18653/v1/2026.acl-long.1023",
    pages = "22349--22370",
    ISBN = "979-8-89176-390-6"
}

@inproceedings{erker2026grithopper,
  author = {Justus-Jonas Erker and Nils Reimers and Iryna Gurevych},
  title = {{GRITH}opper: Decomposition-Free Multi-Hop Dense Retrieval},
  booktitle = {Proceedings of the 19th Conference of the European Chapter of the Association for Computational Linguistics},
  year = {2026},
  pages = {77--94},
  doi = {10.18653/v1/2026.eacl-long.5},
  url = {https://aclanthology.org/2026.eacl-long.5/},
}

@inproceedings{erker2024triple,
  author = {Justus-Jonas Erker and Florian Mai and Nils Reimers and Gerasimos Spanakis and Iryna Gurevych},
  title = {Triple-Encoders: Representations That Fire Together, Wire Together},
  booktitle = {Proceedings of the 62nd Annual Meeting of the Association for Computational Linguistics (Volume 1: Long Papers)},
  year = {2024},
  pages = {5317--5332},
  doi = {10.18653/v1/2024.acl-long.290},
  url = {https://aclanthology.org/2024.acl-long.290/},
}

@inproceedings{gutierrez2025hipporag2,
  title     = {From {RAG} to Memory: Non-Parametric Continual Learning for Large Language Models},
  author    = {Guti\'{e}rrez, Bernal Jim\'{e}nez and Shu, Yiheng and Qi, Weijian and Zhou, Sizhe and Su, Yu},
  booktitle = {Proceedings of the 42nd International Conference on Machine Learning},
  series    = {Proceedings of Machine Learning Research},
  volume    = {267},
  pages     = {21497--21515},
  year      = {2025}
}

@article{li2025treehop,
  title   = {{TreeHop}: Generate and Filter Next Query Embeddings Efficiently for Multi-hop Question Answering},
  author  = {Li, Zhonghao and Zhang, Kunpeng and Ou, Jinghuai and Liu, Shuliang and Hu, Xuming},
  journal = {arXiv preprint arXiv:2504.20114},
  year    = {2025}
}

@inproceedings{wang2025proprag,
  title     = {{PropRAG}: Guiding Retrieval with Beam Search over Proposition Paths},
  author    = {Wang, Jingjin and Han, Jiawei},
  booktitle = {Proceedings of the 2025 Conference on Empirical Methods in Natural Language Processing},
  pages     = {6223--6238},
  year      = {2025},
  doi       = {10.18653/v1/2025.emnlp-main.317},
  url       = {https://aclanthology.org/2025.emnlp-main.317/}
}

@inproceedings{jin2025searchr1,
  author = {Bowen Jin and Hansi Zeng and Zhenrui Yue and Jinsung Yoon and Sercan O. Arik and Dong Wang and Hamed Zamani and Jiawei Han},
  title = {{Search-R1}: Training {LLMs} to Reason and Leverage Search Engines with Reinforcement Learning},
  booktitle = {Second Conference on Language Modeling},
  year = {2025},
  url = {https://arxiv.org/abs/2503.09516},
}

@inproceedings{morris2025contextual,
  author = {John X. Morris and Alexander M. Rush},
  title = {Contextual Document Embeddings},
  booktitle = {The Thirteenth International Conference on Learning Representations},
  year = {2025},
  url = {https://arxiv.org/abs/2410.02525},
}

@inproceedings{gao2021gradcache,
  author = {Luyu Gao and Yunyi Zhang and Jiawei Han and Jamie Callan},
  title = {Scaling Deep Contrastive Learning Batch Size under Memory Limited Setup},
  booktitle = {Proceedings of the 6th Workshop on Representation Learning for NLP},
  year = {2021},
  pages = {316--321},
  doi = {10.18653/v1/2021.repl4nlp-1.31},
  url = {https://aclanthology.org/2021.repl4nlp-1.31/},
}

@article{trivedi2022musique,
    title = "{M}u{S}i{Q}ue: Multihop Questions via Single-hop Question Composition",
    author = "Trivedi, Harsh  and
      Balasubramanian, Niranjan  and
      Khot, Tushar  and
      Sabharwal, Ashish",
    journal = "Transactions of the Association for Computational Linguistics",
    volume = "10",
    year = "2022",
    address = "Cambridge, MA",
    publisher = "MIT Press",
    url = "https://aclanthology.org/2022.tacl-1.31/",
    doi = "10.1162/tacl_a_00475",
    pages = "539--554"
}

@inproceedings{yang2018hotpotqa,
    title = "{H}otpot{QA}: A Dataset for Diverse, Explainable Multi-hop Question Answering",
    author = "Yang, Zhilin  and
      Qi, Peng  and
      Zhang, Saizheng  and
      Bengio, Yoshua  and
      Cohen, William  and
      Salakhutdinov, Ruslan  and
      Manning, Christopher D.",
    booktitle = "Proceedings of the 2018 Conference on Empirical Methods in Natural Language Processing",
    month = oct # "-" # nov,
    year = "2018",
    address = "Brussels, Belgium",
    publisher = "Association for Computational Linguistics",
    url = "https://aclanthology.org/D18-1259/",
    doi = "10.18653/v1/D18-1259",
    pages = "2369--2380"
}

@inproceedings{ho2020twowiki,
    title = "Constructing A Multi-hop {QA} Dataset for Comprehensive Evaluation of Reasoning Steps",
    author = "Ho, Xanh  and
      Duong Nguyen, Anh-Khoa  and
      Sugawara, Saku  and
      Aizawa, Akiko",
    booktitle = "Proceedings of the 28th International Conference on Computational Linguistics",
    month = dec,
    year = "2020",
    address = "Barcelona, Spain (Online)",
    publisher = "International Committee on Computational Linguistics",
    url = "https://aclanthology.org/2020.coling-main.580/",
    doi = "10.18653/v1/2020.coling-main.580",
    pages = "6609--6625"
}

@inproceedings{jiang2020hover,
    title = "{H}o{V}er: A Dataset for Many-Hop Fact Extraction And Claim Verification",
    author = "Jiang, Yichen  and
      Bordia, Shikha  and
      Zhong, Zheng  and
      Dognin, Charles  and
      Singh, Maneesh  and
      Bansal, Mohit",
    booktitle = "Findings of the Association for Computational Linguistics: EMNLP 2020",
    month = nov,
    year = "2020",
    address = "Online",
    publisher = "Association for Computational Linguistics",
    url = "https://aclanthology.org/2020.findings-emnlp.309/",
    doi = "10.18653/v1/2020.findings-emnlp.309",
    pages = "3441--3460"
}

@inproceedings{ma2023exfever,
    title = "{EX}-{FEVER}: A Dataset for Multi-hop Explainable Fact Verification",
    author = "Ma, Huanhuan  and
      Xu, Weizhi  and
      Wei, Yifan  and
      Chen, Liuji  and
      Wang, Liang  and
      Liu, Qiang  and
      Wu, Shu  and
      Wang, Liang",
    booktitle = "Findings of the Association for Computational Linguistics: ACL 2024",
    month = aug,
    year = "2024",
    address = "Bangkok, Thailand",
    publisher = "Association for Computational Linguistics",
    url = "https://aclanthology.org/2024.findings-acl.556/",
    doi = "10.18653/v1/2024.findings-acl.556",
    pages = "9340--9353"
}

@inproceedings{shao2025reasonir,
  author = {Rulin Shao and Rui Qiao and Varsha Kishore and Niklas Muennighoff and Xi Victoria Lin and Daniela Rus and Bryan Kian Hsiang Low and Sewon Min and {Wen-tau} Yih and Pang Wei Koh and Luke Zettlemoyer},
  title = {{ReasonIR}: Training Retrievers for Reasoning Tasks},
  booktitle = {Second Conference on Language Modeling},
  year = {2025},
  url = {https://arxiv.org/abs/2504.20595},
}

@article{zhang2025qwen3embedding,
  author = {Yanzhao Zhang and Mingxin Li and Dingkun Long and Xin Zhang and Huan Lin and Baosong Yang and Pengjun Xie and An Yang and Dayiheng Liu and Junyang Lin and Fei Huang and Jingren Zhou},
  title = {{Qwen3 Embedding}: Advancing Text Embedding and Reranking Through Foundation Models},
  journal = {arXiv preprint arXiv:2506.05176}, year = {2025},
  url = {https://arxiv.org/abs/2506.05176}
}

@inproceedings{su2024bright,
  author = {Hongjin Su and Howard Yen and Mengzhou Xia and Weijia Shi and Niklas Muennighoff and {Han-yu} Wang and Haisu Liu and Quan Shi and Zachary S. Siegel and Michael Tang and Ruoxi Sun and Jinsung Yoon and Sercan O. Arik and Danqi Chen and Tao Yu},
  title = {{BRIGHT}: A Realistic and Challenging Benchmark for Reasoning-Intensive Retrieval},
  booktitle = {The Thirteenth International Conference on Learning Representations},
  year = {2025},
  url = {https://arxiv.org/abs/2407.12883},
}

@inproceedings{li2024coir,
    title = "{C}o{IR}: A Comprehensive Benchmark for Code Information Retrieval Models",
    author = "Li, Xiangyang  and
      Dong, Kuicai  and
      Lee, Yi Quan  and
      Xia, Wei  and
      Zhang, Hao  and
      Dai, Xinyi  and
      Wang, Yasheng  and
      Tang, Ruiming",
    booktitle = "Proceedings of the 63rd Annual Meeting of the Association for Computational Linguistics (Volume 1: Long Papers)",
    month = jul,
    year = "2025",
    address = "Vienna, Austria",
    publisher = "Association for Computational Linguistics",
    url = "https://aclanthology.org/2025.acl-long.1072/",
    doi = "10.18653/v1/2025.acl-long.1072",
    pages = "22074--22091",
    ISBN = "979-8-89176-251-0"
}

@inproceedings{su2023instructor,
    title = "One Embedder, Any Task: Instruction-Finetuned Text Embeddings",
    author = "Su, Hongjin  and
      Shi, Weijia  and
      Kasai, Jungo  and
      Wang, Yizhong  and
      Hu, Yushi  and
      Ostendorf, Mari  and
      Yih, {Wen-tau}  and
      Smith, Noah A.  and
      Zettlemoyer, Luke  and
      Yu, Tao",
    booktitle = "Findings of the Association for Computational Linguistics: ACL 2023",
    month = jul,
    year = "2023",
    address = "Toronto, Canada",
    publisher = "Association for Computational Linguistics",
    url = "https://aclanthology.org/2023.findings-acl.71/",
    doi = "10.18653/v1/2023.findings-acl.71",
    pages = "1102--1121"
}

@inproceedings{trivedi2023ircot,
    title = "Interleaving Retrieval with Chain-of-Thought Reasoning for Knowledge-Intensive Multi-Step Questions",
    author = "Trivedi, Harsh  and
      Balasubramanian, Niranjan  and
      Khot, Tushar  and
      Sabharwal, Ashish",
    booktitle = "Proceedings of the 61st Annual Meeting of the Association for Computational Linguistics (Volume 1: Long Papers)",
    month = jul,
    year = "2023",
    address = "Toronto, Canada",
    publisher = "Association for Computational Linguistics",
    url = "https://aclanthology.org/2023.acl-long.557/",
    doi = "10.18653/v1/2023.acl-long.557",
    pages = "10014--10037"
}

@inproceedings{weller2025promptriever,
  author = {Orion Weller and Benjamin Van Durme and Dawn Lawrie and Ashwin Paranjape and Yuhao Zhang and Jack Hessel},
  title = {Promptriever: Instruction-Trained Retrievers Can Be Prompted Like Language Models},
  booktitle = {The Thirteenth International Conference on Learning Representations},
  year = {2025},
  url = {https://arxiv.org/abs/2409.11136},
}

@inproceedings{xiong2021mdr,
  author = {Wenhan Xiong and Xiang Lorraine Li and Srini Iyer and Jingfei Du and Patrick Lewis and William Yang Wang and Yashar Mehdad and {Wen-tau} Yih and Sebastian Riedel and Douwe Kiela and Barlas O{\u{g}}uz},
  title = {Answering Complex Open-Domain Questions with Multi-Hop Dense Retrieval},
  booktitle = {The Ninth International Conference on Learning Representations},
  year = {2021},
  url = {https://arxiv.org/abs/2009.12756},
}

@article{yan2024crag,
  author = {Shi-Qi Yan and Jia-Chen Gu and Yun Zhu and Zhen-Hua Ling},
  title = {Corrective Retrieval Augmented Generation},
  journal = {arXiv preprint arXiv:2401.15884},
  year = {2024},
  url = {https://arxiv.org/abs/2401.15884},
}

@inproceedings{yao2023react,
  author = {Shunyu Yao and Jeffrey Zhao and Dian Yu and Nan Du and Izhak Shafran and Karthik Narasimhan and Yuan Cao},
  title = {{ReAct}: Synergizing Reasoning and Acting in Language Models},
  booktitle = {The Eleventh International Conference on Learning Representations},
  year = {2023},
  url = {https://arxiv.org/abs/2210.03629},
}

@inproceedings{zhao2021beamdr,
    title = "Multi-Step Reasoning Over Unstructured Text with Beam Dense Retrieval",
    author = "Zhao, Chen  and
      Xiong, Chenyan  and
      Boyd-Graber, Jordan  and
      Daum{\'e} III, Hal",
    booktitle = "Proceedings of the 2021 Conference of the North American Chapter of the Association for Computational Linguistics: Human Language Technologies",
    month = jun,
    year = "2021",
    address = "Online",
    publisher = "Association for Computational Linguistics",
    url = "https://aclanthology.org/2021.naacl-main.368/",
    doi = "10.18653/v1/2021.naacl-main.368",
    pages = "4635--4641"
}

@inproceedings{krishna2024frames,
    title = "Fact, Fetch, and Reason: A Unified Evaluation of Retrieval-Augmented Generation",
    author = "Krishna, Satyapriya  and
      Krishna, Kalpesh  and
      Mohananey, Anhad  and
      Schwarcz, Steven  and
      Stambler, Adam  and
      Upadhyay, Shyam  and
      Faruqui, Manaal",
    booktitle = "Proceedings of the 2025 Conference of the Nations of the Americas Chapter of the Association for Computational Linguistics: Human Language Technologies (Volume 1: Long Papers)",
    month = apr,
    year = "2025",
    address = "Albuquerque, New Mexico",
    publisher = "Association for Computational Linguistics",
    url = "https://aclanthology.org/2025.naacl-long.243/",
    doi = "10.18653/v1/2025.naacl-long.243",
    pages = "4745--4759",
    ISBN = "979-8-89176-189-6"
}

@inproceedings{carbonell1998mmr,
  author = {Jaime G. Carbonell and Jade Goldstein},
  title = {The Use of {MMR}, Diversity-Based Reranking for Reordering Documents and Producing Summaries},
  booktitle = {Proceedings of the 21st Annual International ACM SIGIR Conference on Research and Development in Information Retrieval},
  series = {SIGIR '98},
  year = {1998},
  pages = {335--336},
  publisher = {Association for Computing Machinery},
  address = {New York, NY, USA},
  doi = {10.1145/290941.291025},
  url = {https://doi.org/10.1145/290941.291025},
}

@inproceedings{min2021jpr,
  author = {Sewon Min and Kenton Lee and Ming-Wei Chang and Kristina Toutanova and Hannaneh Hajishirzi},
  title = {Joint Passage Ranking for Diverse Multi-Answer Retrieval},
  booktitle = {Proceedings of the 2021 Conference on Empirical Methods in Natural Language Processing},
  year = {2021},
  pages = {6997--7008},
  publisher = {Association for Computational Linguistics},
  address = {Online and Punta Cana, Dominican Republic},
  doi = {10.18653/v1/2021.emnlp-main.560},
  url = {https://aclanthology.org/2021.emnlp-main.560/},
}

@article{chen2025amer,
  author = {Hung-Ting Chen and Xiang Liu and Shauli Ravfogel and Eunsol Choi},
  title = {Beyond Single Embeddings: Capturing Diverse Targets with Multi-Query Retrieval},
  journal = {arXiv preprint arXiv:2511.02770},
  year = {2025},
  eprint = {2511.02770},
  archivePrefix = {arXiv},
  primaryClass = {cs.CL},
  url = {https://arxiv.org/abs/2511.02770},
}

@inproceedings{ju2026cover,
  author = {Jia-Huei Ju and Eugene Yang and Trevor Adriaanse and Suzan Verberne and Andrew Yates},
  title = {Search for Coverage: Learning Coverage-Aware Retrieval with Augmented Sub-Question Answerability},
  booktitle = {Proceedings of the 49th International ACM SIGIR Conference on Research and Development in Information Retrieval},
  series = {SIGIR '26},
  year = {2026},
  pages = {723--733},
  publisher = {Association for Computing Machinery},
  address = {New York, NY, USA},
  doi = {10.1145/3805712.3809752},
  url = {https://doi.org/10.1145/3805712.3809752},
}

@inproceedings{lee2025setr,
  author = {Dahyun Lee and Yongrae Jo and Haeju Park and Moontae Lee},
  title = {Shifting from Ranking to Set Selection for Retrieval Augmented Generation},
  booktitle = {Proceedings of the 63rd Annual Meeting of the Association for Computational Linguistics (Volume 1: Long Papers)},
  year = {2025},
  pages = {17606--17619},
  publisher = {Association for Computational Linguistics},
  address = {Vienna, Austria},
  doi = {10.18653/v1/2025.acl-long.861},
  url = {https://aclanthology.org/2025.acl-long.861/},
}

@inproceedings{zhao2026brightpro,
    title = "Rethinking Reasoning-Intensive Retrieval: Evaluating and Advancing Retrievers in Agentic Search Systems",
    author = "Zhao, Yilun  and
      Wei, Jinbiao  and
      Song, Tingyu  and
      Zhang, Siyue  and
      Zhao, Chen  and
      Cohan, Arman",
    booktitle = "Proceedings of the 64th Annual Meeting of the {A}ssociation for {C}omputational {L}inguistics (Volume 1: Long Papers)",
    month = jul,
    year = "2026",
    address = "San Diego, California, United States",
    publisher = "Association for Computational Linguistics",
    url = "https://aclanthology.org/2026.acl-long.1705/",
    doi = "10.18653/v1/2026.acl-long.1705",
    pages = "36776--36806",
    ISBN = "979-8-89176-390-6"
}

@inproceedings{
assadi2026the,
title={The Embedder's Dilemma: {LLM}s Are Better, but at What Cost?},
author={Adnan {El Assadi} and Niklas Muennighoff and Jinhyuk Lee},
booktitle={Third Conference on Language Modeling},
year={2026},
url={https://openreview.net/forum?id=3vnhrqmgb5}
}

@article{adlakha2022topiocqa,
    title = "{T}opi{OCQA}: Open-domain Conversational Question Answering with Topic Switching",
    author = "Adlakha, Vaibhav  and
      Dhuliawala, Shehzaad  and
      Suleman, Kaheer  and
      de Vries, Harm  and
      Reddy, Siva",
    journal = "Transactions of the Association for Computational Linguistics",
    volume = "10",
    year = "2022",
    address = "Cambridge, MA",
    publisher = "MIT Press",
    url = "https://aclanthology.org/2022.tacl-1.27/",
    doi = "10.1162/tacl_a_00471",
    pages = "468--483"
}

@inproceedings{mao2024chatretriever,
    title = "{C}hat{R}etriever: Adapting Large Language Models for Generalized and Robust Conversational Dense Retrieval",
    author = "Mao, Kelong  and
      Deng, Chenlong  and
      Chen, Haonan  and
      Mo, Fengran  and
      Liu, Zheng  and
      Sakai, Tetsuya  and
      Dou, Zhicheng",
    booktitle = "Proceedings of the 2024 Conference on Empirical Methods in Natural Language Processing",
    month = nov,
    year = "2024",
    address = "Miami, Florida, USA",
    publisher = "Association for Computational Linguistics",
    url = "https://aclanthology.org/2024.emnlp-main.71/",
    doi = "10.18653/v1/2024.emnlp-main.71",
    pages = "1227--1240"
}

@inproceedings{zhang2024beamretrieval,
    title = "End-to-End Beam Retrieval for Multi-Hop Question Answering",
    author = "Zhang, Jiahao  and
      Zhang, Haiyang  and
      Zhang, Dongmei  and
      Yong, Liu  and
      Huang, Shen",
    booktitle = "Proceedings of the 2024 Conference of the North American Chapter of the Association for Computational Linguistics: Human Language Technologies (Volume 1: Long Papers)",
    month = jun,
    year = "2024",
    address = "Mexico City, Mexico",
    publisher = "Association for Computational Linguistics",
    url = "https://aclanthology.org/2024.naacl-long.96/",
    doi = "10.18653/v1/2024.naacl-long.96",
    pages = "1718--1731"
}

@inproceedings{fox1994combination,
  author = {Edward A. Fox and Joseph A. Shaw},
  title = {Combination of Multiple Searches},
  booktitle = {Proceedings of the Second Text REtrieval Conference (TREC-2)},
  year = {1994},
  pages = {243--252},
  publisher = {National Institute of Standards and Technology},
  url = {https://trec.nist.gov/pubs/trec2/t2_proceedings.html}
}

@inproceedings{cormack2009rrf,
  author = {Gordon V. Cormack and Charles L. A. Clarke and Stefan B{\"u}ttcher},
  title = {Reciprocal Rank Fusion Outperforms Condorcet and Individual Rank Learning Methods},
  booktitle = {Proceedings of the 32nd International ACM SIGIR Conference on Research and Development in Information Retrieval},
  year = {2009},
  pages = {758--759},
  publisher = {Association for Computing Machinery},
  doi = {10.1145/1571941.1572114},
  url = {https://doi.org/10.1145/1571941.1572114}
}

@article{park2025cor,
  author = {Sangwoo Park and Jinheon Baek and Soyeong Jeong and Sung Ju Hwang},
  title = {Chain of Retrieval: Multi-Aspect Iterative Search Expansion and Post-Order Search Aggregation for Full Paper Retrieval},
  journal = {arXiv preprint arXiv:2507.10057},
  year = {2025},
}

@inproceedings{yu2021anceprf,
  author = {HongChien Yu and Chenyan Xiong and Jamie Callan},
  title = {Improving Query Representations for Dense Retrieval with Pseudo Relevance Feedback},
  booktitle = {Proceedings of the 30th ACM International Conference on Information and Knowledge Management},
  year = {2021},
  doi = {10.1145/3459637.3482124},
  url = {https://doi.org/10.1145/3459637.3482124}
}

@article{wang2023colbertprf,
  author = {Xiao Wang and Craig Macdonald and Nicola Tonellotto and Iadh Ounis},
  title = {{ColBERT-PRF}: Semantic Pseudo-Relevance Feedback for Dense Passage and Document Retrieval},
  journal = {ACM Transactions on the Web},
  volume = {17},
  number = {1},
  year = {2023},
  doi = {10.1145/3572405},
  url = {https://doi.org/10.1145/3572405}
}

@article{li2023prf,
  author = {Hang Li and Ahmed Mourad and Shengyao Zhuang and Bevan Koopman and Guido Zuccon},
  title = {Pseudo Relevance Feedback with Deep Language Models and Dense Retrievers: Successes and Pitfalls},
  journal = {ACM Transactions on Information Systems},
  volume = {41},
  number = {3},
  year = {2023},
  doi = {10.1145/3570724},
  url = {https://doi.org/10.1145/3570724}
}

@inproceedings{shi2025toolret,
    title = "Retrieval Models Aren{'}t Tool-Savvy: Benchmarking Tool Retrieval for Large Language Models",
    author = "Shi, Zhengliang  and
      Wang, Yuhan  and
      Yan, Lingyong  and
      Ren, Pengjie  and
      Wang, Shuaiqiang  and
      Yin, Dawei  and
      Ren, Zhaochun",
    booktitle = "Findings of the Association for Computational Linguistics: ACL 2025",
    month = jul,
    year = "2025",
    address = "Vienna, Austria",
    publisher = "Association for Computational Linguistics",
    url = "https://aclanthology.org/2025.findings-acl.1258/",
    doi = "10.18653/v1/2025.findings-acl.1258",
    pages = "24497--24524",
    ISBN = "979-8-89176-256-5"
}

@inproceedings{zhu2024fanoutqa,
    title = "{F}an{O}ut{QA}: A Multi-Hop, Multi-Document Question Answering Benchmark for Large Language Models",
    author = "Zhu, Andrew  and
      Hwang, Alyssa  and
      Dugan, Liam  and
      Callison-Burch, Chris",
    booktitle = "Proceedings of the 62nd Annual Meeting of the Association for Computational Linguistics (Volume 2: Short Papers)",
    month = aug,
    year = "2024",
    address = "Bangkok, Thailand",
    publisher = "Association for Computational Linguistics",
    url = "https://aclanthology.org/2024.acl-short.2/",
    doi = "10.18653/v1/2024.acl-short.2",
    pages = "18--37"
}

@inproceedings{chen2026reasonembed,
    title = "{R}eason{E}mbed: Enhanced Text Embeddings for Reasoning-Intensive Document Retrieval",
    author = "Chen, Jianlyu  and
      Lan, Junwei  and
      Li, Chaofan  and
      Lian, Defu  and
      Liu, Zheng",
    booktitle = "Proceedings of the 64th Annual Meeting of the {A}ssociation for {C}omputational {L}inguistics (Volume 1: Long Papers)",
    month = jul,
    year = "2026",
    address = "San Diego, California, United States",
    publisher = "Association for Computational Linguistics",
    url = "https://aclanthology.org/2026.acl-long.54/",
    doi = "10.18653/v1/2026.acl-long.54",
    pages = "1203--1221",
    ISBN = "979-8-89176-390-6"
}

@inproceedings{
thakur2021beir,
title={{BEIR}: A Heterogeneous Benchmark for Zero-shot Evaluation of Information Retrieval Models},
author={Nandan Thakur and Nils Reimers and Andreas R{\"u}ckl{\'e} and Abhishek Srivastava and Iryna Gurevych},
booktitle={Thirty-fifth Conference on Neural Information Processing Systems Datasets and Benchmarks Track (Round 2)},
year={2021},
url={https://openreview.net/forum?id=wCu6T5xFjeJ}
}

@misc{zetaalpha2024nanobeir,
  author = {{Zeta Alpha}},
  title = {{NanoBEIR}},
  howpublished = {Hugging Face dataset collection},
  year = {2024},
  url = {https://huggingface.co/collections/zeta-alpha-ai/nanobeir-66e1a0af21dfd93e620cd9f6},
}

@misc{octen2025,
  author = {{Octen Team}},
  title = {Octen Series: Optimizing Embedding Models to \#1 on {RTEB} Leaderboard},
  year = {2026},
  url = {https://octen-team.github.io/octen_blog/posts/octen-rteb-first-place/},
}

@article{albishre2026dcprf,
  author  = {Albishre, Khaled},
  title   = {Anchored dense-chain pseudo-relevance feedback: sequential state refinement for neural retrieval},
  journal = {Journal of King Saud University -- Computer and Information Sciences},
  year    = {2026},
  doi     = {10.1007/s44443-026-00604-x}
}

@inproceedings{benham2017risk,
  author    = {Benham, Rodger and Culpepper, J. Shane},
  title     = {Risk-Reward Trade-offs in Rank Fusion},
  booktitle = {Proceedings of the 22nd Australasian Document Computing Symposium},
  year      = {2017},
  doi       = {10.1145/3166072.3166084}
}

@article{reddy2023refit,
  author  = {Reddy, Revanth Gangi and Dasigi, Pradeep and Sultan, Md Arafat and Cohan, Arman and Sil, Avirup and Ji, Heng and Hajishirzi, Hannaneh},
  title   = {{ReFIT}: Relevance Feedback from a Reranker during Inference},
  journal = {arXiv preprint arXiv:2305.11744},
  year    = {2023}
}

@inproceedings{macavaney2022gar,
  author    = {MacAvaney, Sean and Tonellotto, Nicola and Macdonald, Craig},
  title     = {Adaptive Re-Ranking with a Corpus Graph},
  booktitle = {Proceedings of the 31st ACM International Conference on Information and Knowledge Management},
  year      = {2022}
}

@inproceedings{das2019multistep,
  title     = {Multi-step Retriever-Reader Interaction for Scalable Open-domain Question Answering},
  author    = {Das, Rajarshi and Dhuliawala, Shehzaad and Zaheer, Manzil and McCallum, Andrew},
  booktitle = {International Conference on Learning Representations},
  year      = {2019}
}

@inproceedings{asai2020pathretriever,
  title     = {Learning to Retrieve Reasoning Paths over {W}ikipedia Graph for Question Answering},
  author    = {Asai, Akari and Hashimoto, Kazuma and Hajishirzi, Hannaneh and Socher, Richard and Xiong, Caiming},
  booktitle = {International Conference on Learning Representations},
  year      = {2020}
}

@inproceedings{khattab2021baleen,
  title     = {Baleen: Robust Multi-Hop Reasoning at Scale via Condensed Retrieval},
  author    = {Khattab, Omar and Potts, Christopher and Zaharia, Matei},
  booktitle = {Advances in Neural Information Processing Systems},
  year      = {2021}
}
\bibliographystyle{iclr2027_conference}

\clearpage
\appendix

\paragraph{Guide to the supplementary material.} The supplement details evaluation settings, training data, contextual response, search scaling, the global readout, and downstream reranking. Primary analyses use raw cosine scores and level-balanced aggregation.

\paragraph{Guide to the \sitename.} We encourage readers to also visit the \sitepage{}{\sitename}. It illustrates the methods of this paper with animations, documents the code, compares rankings side by side, and lets readers browse the training data:
\begin{itemize}[leftmargin=*,nosep]
\item \textbf{\sitepage{data-viewer/}{Data viewer}.} 50 samples for each of our splits, shown in full and parsed into instruction, query, appended observations, target, and hard negatives. Our splits include the company worlds (\sitelink{data-viewer/\#company-list}{Company-List}, \sitelink{data-viewer/\#company-simple}{Company-Simple}), the persona-seeded web worlds (\sitelink{data-viewer/\#seeded-multihop-clean}{Seeded-Multi-Hop}), the high-recall and knowledge-graph pipelines (\sitelink{data-viewer/\#mojo-highrecall}{high-recall QA}, \sitelink{data-viewer/\#kg-fc-clean}{KG fact-checking}, \sitelink{data-viewer/\#kg-multihop-clean}{KG multi-hop}), the evidence chains compiled from \sitelink{data-viewer/\#multihop-qa-classic}{multi-hop QA} and \sitelink{data-viewer/\#exfever-hover-unknown}{fact-checking}, and the context-lifted \sitelink{data-viewer/\#chat-reasonir}{Chat-ReasonIR}, \sitelink{data-viewer/\#doc-reasonir}{Doc-ReasonIR}, and \sitelink{data-viewer/\#doc-promptriever}{Doc-Promptriever}, each with its recovery variant (e.g., \sitelink{data-viewer/\#doc-promptriever-recovery}{Doc-Promptriever with recovery}). Besides the samples, the viewer contains the \sitelink{data-viewer/construction/}{construction} of our synthesized data: the prompts and the intermediate outputs of each synthesis stage.
\item \textbf{\sitepage{docs/}{Documentation}.} The \texttt{rdr} package from the \sitelink{docs/quickstart/}{quickstart} to the \sitelink{docs/api/}{API reference}, which is generated from the code: the \sitelink{docs/concepts/states/}{state rendering}, the \sitelink{docs/concepts/instructions/}{instructions}, every search strategy (\sitelink{docs/search/tree/}{tree}, \sitelink{docs/search/chain/}{chain}, \sitelink{docs/search/beam/}{beam}, \sitelink{docs/search/breadth/}{breadth}, \sitelink{docs/search/doc-as-query/}{document-as-query}, \sitelink{docs/search/joint-feedback/}{joint feedback}), and every readout (\sitelink{docs/readout/global/}{global}, \sitelink{docs/readout/realized/}{realized paths}, \sitelink{docs/readout/fusion/}{rank fusion}, \sitelink{docs/readout/model-based/}{interpolation and Assembly}, \sitelink{docs/readout/recovery-fusion/}{recovery fusion}), each with its parameters, its equation next to the code, and an animation on a toy tree.
\item \textbf{\sitecode{Code}.} The package, its tests, and \sitelink{docs/reproduce/}{one reproduction configuration per group of tables}.
\item \textbf{\sitepage{combinations/}{Combinations}.} The search and readout strategies of Figure~\ref{fig:new-families}, animated, with a configurator that returns the package call and the paper's numbers for each measured combination.
\item \textbf{\sitepage{retrieval-comparison/}{Retrieval comparison}.} For example queries of each suite, the rankings of Qwen3-Embedding-8B's single lookup and RDR's retrieval tree side by side, with the gold evidence marked.
\end{itemize}

\FloatBarrier
\section{Evaluation and inference specification}
\label{app:operator-contract}
RDR-8B uses raw cosine scores, sparse softmax at $\tau=0.05$ over the top 200 retained candidates per state, and equal total mass per nonempty level (Equation~\ref{eq:readout}). Exclusions are applied before per-state softmax. Single-hop corpora are document-level: we score their level mean directly, without a final support cap. Multi-hop views retain their top 200 aggregated chunks, then take the maximum score for each document, without renormalizing. Candidates outside this final sparse view have zero mass in that view. The per-state operator and level weights are shared; this output processing depends on the corpus representation. Optional recovery fusion and Assembly are identified separately; off-the-shelf baselines retain their model-native input formatting.

\subsection{Benchmarks, labels and aggregation}
\label{app:benchmarks}
Multi-hop evaluation uses the specified relevance labels and aggregates results by query count: MuSiQue has 1,000 queries (\emph{support}), BrowseComp+ 830 (\emph{evidence}), FanOutQA 310, and FRAMES 813 (\emph{source\_group}). MuSiQue's queries are a fixed random sample of its 2,417 answerable validation questions, with the union of their paragraphs as corpus; BrowseComp+ uses the official queries and corpus; FanOutQA uses the dev questions over 700-token chunks of their Wikipedia source pages; FRAMES uses 813 of its 824 questions over chunked source pages. BrowseComp+'s alternate \emph{gold} labels are not summed with evidence. CoIR's main tree score uses the complete official ten-dataset aggregate. BRIGHT covers twelve tasks, NanoBEIR thirteen, and BRIGHT-Pro seven. TopiOCQA uses 2,514 evaluated queries over the shared 1M-passage corpus; scores are aggregated in proportion to query counts. Each injected document is capped at 512 tokens, per the benchmark's protocol on BrowseComp+~\citep{chen2025browsecompplus}.

ToolRet averages its metric equally across the 35 task groups. CoIR uses the official ten-dataset aggregate. These definitions apply equally to the main RDR and baseline columns.

\begin{table}[h]\centering\small
\caption{Gold structure. Group metrics credit any passage from a relevant
source group, with recall computed over gold source groups.}
\label{tab:gold-structure}
\scalebox{0.85}{%
\begin{tabular}{@{}lrrrrr@{}}
\toprule
\textbf{\texttt{Suite}} & \textbf{\texttt{Queries}} & \textbf{\texttt{Corpus}} & \textbf{\texttt{Median passages}} & \textbf{\texttt{Median groups}} & \textbf{\texttt{Passages/group}} \\
\midrule
MuSiQue & \texttt{1000} & \texttt{11,656} & \texttt{2} & \texttt{2} & \texttt{1.00} \\
BrowseComp+ & \texttt{830} & \texttt{100,195} & \texttt{6} & \texttt{6} & \texttt{1.00} \\
FanOutQA & \texttt{310} & \texttt{40,209} & \texttt{160} & \texttt{6} & \texttt{28.16} \\
FRAMES & \texttt{813} & \texttt{30,894} & \texttt{34} & \texttt{3} & \texttt{12.98} \\
\bottomrule
\end{tabular}%
}
\end{table}

\subsection{Learning to benefit from retrieval context}
\label{app:paired-recursion}
Table~\ref{tab:paired-recursion} compares each model with its own root using the recovery instruction at every context-bearing tree level. Both models use the same benchmark scope, tree geometry, and level-balanced readout while reusing their respective document indices. RDR improves on all five suites; the initialization improves on two and declines on three.
\begin{table}[h]\centering\small\setlength{\tabcolsep}{3.5pt}
\caption{Matched root-to-tree comparison, \texttt{nDCG@10}. BRIGHT includes twelve
domains; CoIR uses ten-dataset macro averaging over twenty subsplits;
ToolRet uses 35-task macro averaging. Means weight the five suites equally.}
\label{tab:paired-recursion}
\scalebox{0.85}{%
\begin{tabular}{@{}lrrrrrr@{}}
\toprule
& \multicolumn{3}{c}{\textbf{\texttt{Stock Qwen}}} & \multicolumn{3}{c}{\textbf{\texttt{RDR-8B}}}\\
\cmidrule(lr){2-4}\cmidrule(lr){5-7}
\textbf{\texttt{Suite}} & \textbf{\texttt{Single-step}} & \textbf{\texttt{Tree}} & \textbf{$\Delta$} & \textbf{\texttt{Single-step}} & \textbf{\texttt{Tree}} & \textbf{$\Delta$}\\
\midrule
BRIGHT & \cBri{23.17} & \cBri{24.99} & \diffup{+1.82} & \cBri{29.02} & \cBri{30.84} & \diffup{+1.82}\\
NanoBEIR & \cNano{71.74} & \cNano{70.86} & \diffdo{-0.88} & \cNano{66.55} & \cNano{68.13} & \diffup{+1.58}\\
ToolRet & \cTool{44.72} & \cTool{44.97} & \diffup{+0.25} & \cTool{46.45} & \cTool{48.04} & \diffup{+1.59}\\
CoIR & \cCoir{79.93} & \cCoir{78.48} & \diffdo{-1.45} & \cCoir{78.77} & \cCoir{78.88} & \diffup{+0.11}\\
TopiOCQA & \cTopi{59.40} & \cTopi{52.89} & \diffdo{-6.51} & \cTopi{63.37} & \cTopi{70.79} & \diffup{+7.42}\\
\midrule
Mean & \cAvg{55.79} & \cAvg{54.44} & \diffdo{-1.35} & \cAvg{56.83} & \cAvg{59.34} & \diffup{+2.50}\\
\bottomrule
\end{tabular}%
}
\end{table}

On TopiOCQA, all evaluated depths are prefixes of a single traversal per model (Table~\ref{tab:chat-prefix}). RDR improves after the first contextual level and then remains near that level, while the initialization declines progressively. At $H=4$, the difference in root-to-tree gains is 13.93 points; the absolute difference between the two tree scores is 17.91.
\begin{table}[h]\centering\small
\caption{TopiOCQA prefix ladder on 2,514 queries over a 1M-passage corpus,
query-weighted \texttt{nDCG@10}. $H$ includes the root; every context-bearing level
uses recovery. All prefixes come from the same traversal per model.}
\label{tab:chat-prefix}
\scalebox{0.85}{%
\begin{tabular}{@{}lrr@{}}
\toprule
\textbf{\texttt{Prefix}} & \textbf{\texttt{Stock Qwen}} & \textbf{\texttt{RDR-8B}}\\
\midrule
Single-step & \cTopi{59.40} & \cTopi{63.37}\\
$H=2$ & \cTopi{56.72} & \cTopi{70.75}\\
$H=3$ & \cTopi{54.13} & \cTopi{70.81}\\
$H=4$ & \cTopi{52.89} & \cTopi{70.79}\\
\bottomrule
\end{tabular}%
}
\end{table}

\subsection{BrowseComp+ relevance labels}
\label{app:rerank-qrel}
BrowseComp+ ships two qrel sets, and we use \texttt{qrel\_evidence} throughout, matching its official evaluator. It has 5064 positives over 830 queries, a mean of 6.10 per query, so the per-query Recall@$k$ oracle is $\min(k,|G(q)|)/|G(q)|$. A benchmark-level oracle must average that quantity over queries, not divide $k$ by the mean gold count. \texttt{qrel\_golds} has 2407 positives, 2.90 per query, and is a strict subset of evidence. All BrowseComp+ results use evidence qrels.

\subsection{Rendering and context budgets}
\label{app:budgets}
The deep single-hop tree uses a 4096-token joint query budget; the shallow single-observation control uses 2048. Multi-hop uses a larger joint budget and the stated 512-token cap per injected document. Thus, equal encoder calls do not imply equal processed tokens.

\subsection{Instructions}
\label{app:new-instructions}
Root instructions follow each benchmark's convention; the multi-hop suites share one root instruction. Context-bearing levels use RDR's update instruction for the suite's role: recovery for relevance refinement, continuation for evidence completion (Section~\ref{sec:method}). Both update instructions and the multi-hop root instruction are the strings of the training mixture and are shared across suites. The optional recovery view of multi-hop trees (Appendix~\ref{app:auxiliary-current}) uses the wordings listed separately. Table~\ref{tab:new-instructions} lists all strings verbatim, including the benchmarks' own spelling.
\begin{table}[h]\centering\scriptsize
\caption{Instructions used at evaluation, verbatim. Updated instructions apply
at every context-bearing level; root instructions are the benchmarks' own.
\{domain\} is the name of one of the seven StackExchange domains (Biology, Earth Science, Economics, Psychology, Robotics, Stack Overflow, Sustainable Living).}
\label{tab:new-instructions}
\scalebox{0.85}{%
\begin{tabular}{@{}>{\raggedright\arraybackslash}p{0.30\linewidth}>{\raggedright\arraybackslash}p{0.66\linewidth}@{}}
\toprule
\textbf{\texttt{Suite}} & \textbf{\texttt{Instruction}}\\
\midrule
\multicolumn{2}{@{}l}{\emph{Update instructions (levels $h\geq2$)}}\\
Recovery Single-Hop: BRIGHT, NanoBEIR, ToolRet, CoIR, TopiOCQA & The previously retrieved document is a distractor or partial observation. Given the query and this document, retrieve the document that fully satisfies the information need.\\
Continuation: MuSiQue, BrowseComp+, FanOutQA, FRAMES, BRIGHT-Pro & Given the question and the documents already retrieved, retrieve the next document needed to continue answering it.\\
Recovery Multi-Hop, MuSiQue, BrowseComp+, FanOutQA and FRAMES (Table~\ref{tab:recovery-only}) & The previously retrieved document is a distractor. Given the question and this incorrect document, retrieve the correct document that continues the chain.\\
\midrule
\multicolumn{2}{@{}l}{\emph{Root instructions (level 1)}}\\
BRIGHT, StackExchange domains & Given a \{domain\} post, retrieve relevant passages that help answer the post\\
BRIGHT Pony & Given a Pony coding problem, retrieve relevant passages that help answer the problem\\
BRIGHT LeetCode & Given a coding problem, retrieve relevant examples that help answer the problem\\
BRIGHT AoPS, TheoremQA questions & Given a Math problem, retrieve relevant examples that help answer the problem\\
BRIGHT TheoremQA theorems & Given a Math problem, retrieve relevant theorems that help answer the problem\\
NanoArguAna & Given a claim, find documents that refute the claim\\
NanoClimateFEVER & Given a claim about climate change, retrieve documents that support or refute the claim\\
NanoDBPedia & Given a query, retrieve relevant entity descriptions from DBPedia\\
NanoFEVER & Given a claim, retrieve documents that support or refute the claim\\
NanoFiQA2018 & Given a financial question, retrieve user replies that best answer the question\\
NanoHotpotQA & Given a multi-hop question, retrieve documents that can help answer the question\\
NanoMSMARCO & Given a web search query, retrieve relevant passages that answer the query\\
NanoNFCorpus & Given a question, retrieve relevant documents that best answer the question\\
NanoNQ & Given a question, retrieve Wikipedia passages that answer the question\\
NanoQuoraRetrieval & Given a question, retrieve questions that are semantically equivalent to the given question\\
NanoSCIDOCS & Given a scientific paper title, retrieve paper abstracts that are cited by the given paper\\
NanoSciFact & Given a scientific claim, retrieve documents that support or refute the claim\\
NanoTouche2020 & Given a question, retrieve detailed and persuasive arguments that answer the question\\
CoIR codetrans-dl, codetrans-contest & Given a piece for code, retrieval semantically similar code\\
CoIR codeSearchNet-CCR & Given a code comment, retrieve the code snippet corresponding to that comment.\\
CoIR codeSearchNet (6 languages) & Given a code snippet, retrieve the comment corresponding to that code.\\
CoIR apps & Given a question about code problem, retrieval code that can solve user's problem\\
CoIR cosqa, stackoverflow-qa, codefeedback-st, codefeedback-mt & Given a question about coding, retrieval code or passage that can solve user's question\\
CoIR synthetic-text2sql & Given a user's question, retrieve SQL queries that are appropriate responses to the question\\
ToolRet & The instruction of each query, from the dataset (fallback: Retrieve the most relevant tool.)\\
TopiOCQA & Given a conversation, retrieve the next turn\\
BRIGHT-Pro & Instruct: Given a \{task\} post, retrieve relevant passages that help answer the post\\
MuSiQue, BrowseComp+, FanOutQA, FRAMES & Retrieve the first document needed to begin answering this multi-hop question.\\
\bottomrule
\end{tabular}%
}
\end{table}

\FloatBarrier
\section{Training data and contextual-response controls}
\label{app:training-data}
\subsection{Construction families and provenance}
\label{app:construction}
We group RRW samples by their construction procedure. Each family can contain standard query--target examples, context-conditioned examples, and recovery variants. Recovery samples retain their source family, so recovery counts overlap with the family totals.

Table~\ref{tab:synthetic-pipeline} defines six construction groups. Existing retrieval datasets contribute both original query--target samples and contextual derivatives.
\begin{table}[h]\centering\small
\caption{RRW construction groups, their principal evidence-retrieval
objectives, and their numbers of training samples. Recovery samples keep
their source group; Figure~\ref{fig:crosstask} shows the same groups.}
\label{tab:synthetic-pipeline}
\setlength{\tabcolsep}{3pt}
\scalebox{0.85}{%
\begin{tabular}{@{}>{\raggedright\arraybackslash}p{0.21\linewidth}>{\raggedright\arraybackslash}p{0.34\linewidth}>{\raggedright\arraybackslash}p{0.14\linewidth}rr@{}}
\toprule
\textbf{\texttt{Family}} & \textbf{\texttt{Construction}} & \textbf{\texttt{Emphasis}} & \textbf{\texttt{Samples}} & \textbf{\texttt{Recovery}}\\
\midrule
Existing retrieval supervision & Query--target pairs and their corrective derivatives & Relevance & \texttt{2,426,891} & \texttt{554,722}\\
Existing evidence chains & Multi-hop QA and fact verification, compiled into prefix--target transitions & Chains & \texttt{1,522,431} & \texttt{351,386}\\
Contextual reasoning and instructed retrieval & Document-, dialogue-, or constraint-conditioned versions of existing retrieval tasks & Contextual relevance & \texttt{293,856} & \texttt{65,852}\\
Company worlds & Company-List and Company-Simple: seeded facts, backstories and linked artifacts & Coverage & \texttt{21,504} & \texttt{4,899}\\
Web multi-hop & Seeded-Multi-Hop and Constraint-Web: seeds, questions, blueprints and document realization & Chains / constraints & \texttt{319,356} & \texttt{29,168}\\
Other constructed evidence & High-recall, deep-research and KG/fact-checking pipelines & Mixed & \texttt{165,686} & \texttt{37,447}\\
\midrule
Total & & & \texttt{4,749,724} & \texttt{1,043,474}\\
\bottomrule
\end{tabular}%
}
\end{table}

Existing evidence-chain sources include MuSiQue, HotpotQA, and 2WikiMultiHopQA \citep{trivedi2022musique,yang2018hotpotqa,ho2020twowiki}, and HoVer and EX-FEVER \citep{jiang2020hover,ma2023exfever}. Contextual transformations build on reasoning supervision \citep{shao2025reasonir} and instructed retrieval \citep{weller2025promptriever}. Table~\ref{tab:context-lifting} lists their named variants; ordinary Promptriever pairs belong to existing retrieval supervision, whereas Doc-Promptriever is a contextual transformation.
\begin{table}[h]
\centering
\small
\caption{Contextual transformations in RRW and their training sample counts.
Input examples of our splits are shown in the \sitepage{data-viewer/}{data viewer} of the \sitename; source documentation will accompany the release.}
\label{tab:context-lifting}
\scalebox{0.85}{%
\begin{tabular}{llrr}
\toprule
\textbf{\texttt{Family}} & \textbf{State $\rightarrow$ target} & \textbf{\texttt{Ordinary}} & \textbf{\texttt{Recovery}} \\
\midrule
Chat-ReasonIR & dialogue + need $\rightarrow$ document & \texttt{40,399} & \texttt{11,945} \\
Doc-ReasonIR & document + question $\rightarrow$ document & \texttt{52,939} & \texttt{15,814} \\
Doc-Promptriever & document + constraints $\rightarrow$ document & \texttt{134,666} & \texttt{38,093} \\
Promptriever & instruction $\rightarrow$ document & \texttt{100,999} & \texttt{30,126} \\
\bottomrule
\end{tabular}%
}
\end{table}

\paragraph{Composition and distinct generators.} RRW contains 4,749,724 training samples. Single-hop and multi-hop counts partition this total (Table~\ref{tab:rrw-composition}); the two recovery counts sum to 1,043,474 and overlap the partition rather than enlarging it. Company-List and Company-Simple remain distinct generators within Company worlds, as do Seeded-Multi-Hop and Constraint-Web within Web multi-hop. Each generator has its own construction procedure; the final group collects other constructed-evidence pipelines.
\begin{table}[h]
\centering
\small
\caption{Structural composition of RRW. Recovery overlaps the single-hop
and multi-hop partitions.}
\label{tab:rrw-composition}
\scalebox{0.85}{%
\begin{tabular}{lrr}
\toprule
\textbf{\texttt{Partition or property}} & \textbf{\texttt{Samples}} & \textbf{\texttt{Share}} \\
\midrule
Single-hop samples & \texttt{2,720,747} & \texttt{57.28\%} \\
Multi-hop samples & \texttt{2,028,977} & \texttt{42.72\%} \\
\quad of which recovery & \texttt{422,900} & \texttt{8.90\%} \\
Single-hop recovery & \texttt{620,574} & \texttt{13.07\%} \\
All recovery samples & \texttt{1,043,474} & \texttt{21.97\%} \\
\bottomrule
\end{tabular}%
}
\end{table}

\paragraph{Depth of constructed chains.} Constructed chains and evidence sets extend beyond the at most four documents of existing evidence chains. Of the 499,985 constructed samples with a step index, 392,092 target the first to fourth document of a chain or evidence set, 103,192 the fifth to eighth, and 4,701 the ninth to eighteenth; the remaining 6,561 recovery samples carry no step index.

\paragraph{Representative inputs and construction records.} Chat-ReasonIR supplies a dialogue and an information need; Doc-ReasonIR supplies a source document and a question; Doc-Promptriever supplies a document and instruction-specific relevance constraints. The target is a useful document. Recovery counterparts add a corrective \texttt{Retrieved Context} observation. The \sitepage{data-viewer/}{data viewer} shows 50 such inputs for each of our splits (e.g., \sitelink{data-viewer/\#chat-reasonir}{Chat-ReasonIR}, \sitelink{data-viewer/\#doc-reasonir}{Doc-ReasonIR}, \sitelink{data-viewer/\#doc-promptriever}{Doc-Promptriever}, and its \sitelink{data-viewer/\#doc-promptriever-recovery}{recovery variant}) and the \sitelink{data-viewer/construction/}{construction records} of our synthesized data, e.g., seed, persona, question, source blueprint, layout plan, positive and negative documents, and quality audit for the persona-seeded web worlds.

\paragraph{Corrective views and observed context.} A corrective observation can be combined with useful evidence-chain prefixes or context in the original query. One supervised recovery view therefore need not correspond to a single document in the complete input.

\subsection{Initialization control and training configuration}
\label{app:training-exposure}
\paragraph{Initialization control.} We compare RDR-8B with its Qwen3-Embedding-8B initialization under the same search and report retrieval quality and responses to contextual observations relative to each model's root-query performance.

Under the same \rdrconfig{4}{3} search, RRW training improves \texttt{Recall@5} over the initialization by $17.46$, $8.37$, $10.13$, and $9.16$ points on MuSiQue, BrowseComp+, FanOutQA, and FRAMES (Table~\ref{tab:main-multihop}), whereas the tree moves the initialization by at most $2.21$ points from its own root.

\paragraph{Contextual retrieval at matched inference cost.} We compare each model's gain over its root query when it spends the same inference budget on contextual observations. Table~\ref{tab:context-response} uses the \rdrconfig{2}{m} operator at the two matched budgets of Table~\ref{tab:singlehop-geometry}.
\begin{table}[h]\centering\small\setlength{\tabcolsep}{3.5pt}
\caption{Gain over each model's root query, \texttt{nDCG@10}, from spending the
budget on independent observations. $m{=}12$ is 13 encoder calls and
$m{=}39$ is 40, the two budgets of Table~\ref{tab:singlehop-geometry}.
Root-query scores are shown for each model; improvements are measured
against that model's root. ToolRet uses macro averaging over its 35 tool groups.}
\label{tab:context-response}
\scalebox{0.85}{%
\begin{tabular}{@{}lrrrrrr@{}}
\toprule
& \multicolumn{2}{c}{\textbf{Single-step}} & \multicolumn{2}{c}{\textbf{$\Delta$ at 13 calls}} & \multicolumn{2}{c}{\textbf{$\Delta$ at 40 calls}}\\
\cmidrule(lr){2-3}\cmidrule(lr){4-5}\cmidrule(lr){6-7}
\textbf{\texttt{Suite}} & \textbf{\texttt{RDR}} & \textbf{\texttt{init}} & \textbf{\texttt{RDR}} & \textbf{\texttt{init}} & \textbf{\texttt{RDR}} & \textbf{\texttt{init}}\\
\midrule
BRIGHT & \cBri{29.01} & \cBri{23.20} & \diffup{+1.32} & \diffdo{-0.14} & \diffup{+1.31} & \diffdo{-0.59}\\
NanoBEIR & \cNano{66.55} & \cNano{71.74} & \diffup{+1.39} & \diffdo{-1.05} & \diffup{+1.41} & \diffdo{-0.54}\\
ToolRet & \cTool{46.45} & \cTool{44.72} & \diffup{+1.53} & \diffdo{-1.26} & \diffup{+1.33} & \diffdo{-1.01}\\
TopiOCQA & \cTopi{63.47} & \cTopi{59.43} & \diffup{+3.42} & \diffdo{-7.31} & \diffup{+3.63} & \diffdo{-6.76}\\
\bottomrule
\end{tabular}%
}
\end{table}

Under the two shallow observation budgets, RDR-8B improves over its own root in all eight suite/budget cells and in none with initialization; the largest initialization loss is 7.31 \texttt{nDCG@10} on TopiOCQA. The model thus learns to respond to contextual observations from RRW, not from the added inference budget.

Table~\ref{tab:train-config} lists RDR-8B's optimization settings.
\begin{table}[h]\centering\small
\caption{Training configuration of RDR-8B.}
\label{tab:train-config}
\scalebox{0.85}{%
\begin{tabular}{@{}ll@{}}
\toprule
Initialization & Qwen3-Embedding-8B, full fine-tuning\\
Loss & InfoNCE, temperature 0.02, cosine similarity, last-token pooling\\
Negatives & one hard negative per sample, in-batch negatives across devices\\
Optimizer & learning rate $10^{-5}$, weight decay 0.01\\
Schedule & warmup--stable--decay: 10\% / 70\% / 20\% of steps, decay to 0\\
Batch & 2,048 (gradient-cache chunk 4 $\times$ 16 accumulation $\times$ 32 A100)\\
Steps & 2,319 (one epoch over 4,749,724 samples)\\
Lengths & queries 4,096, passages 2,048 tokens\\
Precision & bf16, FlashAttention-2, FSDP full sharding, seed 42\\
\bottomrule
\end{tabular}%
}
\end{table}

\subsection{GRITHopper with RDR's tree and readout}
\label{app:grithopper-tree}
Table~\ref{tab:main-multihop} evaluates GRITHopper-7B with its own recursive procedure. The tree and the global readout are part of RDR's contribution; for completeness, Table~\ref{tab:grithopper-tree} also applies them to GRITHopper-7B's encoder and document index. They improve GRITHopper on the two chained-evidence suites ($+1.51$ and $+1.29$ \texttt{Recall@5} on MuSiQue and BrowseComp+) but not on the coverage suites ($-3.33$ and $-2.74$ on FanOutQA and FRAMES). RDR stays ahead on all four suites: by $0.08$ [$-1.12$, $1.31$] on MuSiQue, GRITHopper's training domain, and by $ 6.1$-- $ 11.0$ points on the three suites with larger evidence sets (all 95\% intervals above zero).
\begin{table}[h]\centering\small\setlength{\tabcolsep}{3.2pt}
\caption{GRITHopper-7B with its own recursive procedure and with RDR's tree and
readout, \texttt{Recall@5/@10}.}
\label{tab:grithopper-tree}
\scalebox{0.85}{%
\begin{tabular}{@{}lrrrrrrrr@{}}
\toprule
& \multicolumn{2}{c}{\textbf{\texttt{MuSiQue}}} & \multicolumn{2}{c}{\textbf{\texttt{BrowseComp+}}}
& \multicolumn{2}{c}{\textbf{\texttt{FanOutQA}}} & \multicolumn{2}{c}{\textbf{\texttt{FRAMES}}}\\
\cmidrule(lr){2-3}\cmidrule(lr){4-5}\cmidrule(lr){6-7}\cmidrule(lr){8-9}
\textbf{\texttt{Model / configuration}} & \textbf{\texttt{R@5}} & \textbf{\texttt{R@10}} & \textbf{\texttt{R@5}} & \textbf{\texttt{R@10}} & \textbf{\texttt{R@5}} & \textbf{\texttt{R@10}} & \textbf{\texttt{R@5}} & \textbf{\texttt{R@10}}\\
\midrule
\texttt{GRITHopper-7B}, recursive  & \cMusa{78.55} & \cMusb{86.87} & \cBca{12.98} & \cBcb{18.04} & \cFana{31.96} & \cFanb{43.83} & \cFra{74.08} & \cFrb{83.51}\\
\texttt{GRITHopper-7B}, RDR tree and readout  & \cMusa{80.06} & \bMusb{88.31} & \cBca{14.27} & \cBcb{20.24} & \cFana{28.63} & \cFanb{40.23} & \cFra{71.34} & \cFrb{81.58}\\
\midrule
\rdrconfig{4}{3}  & \bMusa{80.14} & \cMusb{87.41} & \bBca{25.28} & \bBcb{33.38} & \bFana{37.78} & \bFanb{57.07} & \bFra{77.41} & \bFrb{86.28}\\
\bottomrule
\end{tabular}%
}
\end{table}

\FloatBarrier
\section{Depth, breadth and query-side efficiency}
\label{app:depth}
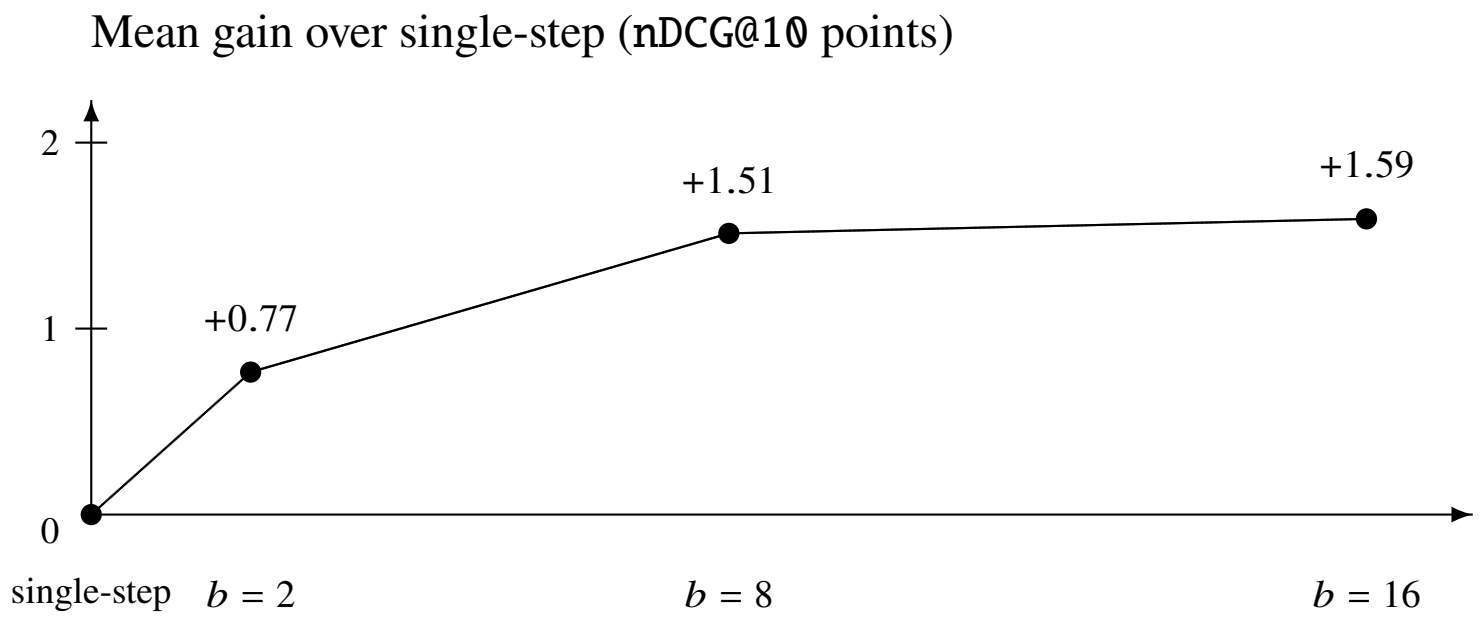
\begin{figure}[t]
\centering
\setlength{\unitlength}{1pt}
\begin{picture}(340,126)
\put(40,24){\vector(1,0){260}}
\put(40,24){\vector(0,1){78}}
\put(34,21){\makebox(0,0)[r]{\scriptsize 0}}
\put(34,59){\makebox(0,0)[r]{\scriptsize 1}}
\put(34,94){\makebox(0,0)[r]{\scriptsize 2}}
\put(37,59){\line(1,0){6}}
\put(37,94){\line(1,0){6}}
\put(40,114){\makebox(0,0)[l]{\small Mean gain over single-step (\texttt{nDCG@10} points)}}
\put(40,9){\makebox(0,0){\scriptsize single-step}}
\put(70,9){\makebox(0,0){\scriptsize $b=2$}}
\put(160,9){\makebox(0,0){\scriptsize $b=8$}}
\put(280,9){\makebox(0,0){\scriptsize $b=16$}}
\qbezier(40,24)(55,37.405)(70,50.81)
\qbezier(70,50.81)(115,63.865)(160,76.92)
\qbezier(160,76.92)(220,78.285)(280,79.65)
\put(40,24){\circle*{4}}
\put(70,50.81){\circle*{4}}
\put(160,76.92){\circle*{4}}
\put(280,79.65){\circle*{4}}
\put(70,61){\makebox(0,0){\scriptsize $+0.77$}}
\put(160,87){\makebox(0,0){\scriptsize $+1.51$}}
\put(280,90){\makebox(0,0){\scriptsize $+1.59$}}
\end{picture}
\caption{\textbf{Shallow breadth scaling without retraining.}
Equal-weight mean gain across BRIGHT, NanoBEIR, ToolRet, CoIR, and TopiOCQA
for the shallow series in Table~\ref{tab:main-singlehop}. Children are searched
separately with the shared raw-score aggregation at $H=2$; gains use the
series' paired root specified in Appendix~\ref{app:depth}.
BRIGHT-Pro uses a different metric and is reported separately.
Markers are measured configurations; connecting lines guide the eye.}
\label{fig:breadth-scaling}
\end{figure}

The shallow-breadth series retains its original single-observation configuration. Its paired root scores are 28.97, 66.55, 46.42, 78.54, and 63.49 on BRIGHT, NanoBEIR, ToolRet, CoIR, and TopiOCQA, respectively (mean 56.79). Gains in Figure~\ref{fig:breadth-scaling} use this root, not the separate recovery-tree root in Table~\ref{tab:main-singlehop}.
\paragraph{Two-level special case.} With root distribution $p_{q_0}$ and independently searched contextual children $p_{v_j}$, Equation~\ref{eq:readout} becomes
\begin{equation}
r(d)=\tfrac12p_{q_0}(d)+
\tfrac12\cdot\frac1m\sum_{j=1}^m p_{v_j}(d).
\label{eq:pool}
\end{equation}
There are $1+m$ encodings and full-index lookups. Parallelism reduces the number of dependent rounds, not total work.

Table~\ref{tab:depth-composition} reads cumulative level-balanced aggregation over prefixes of the same $b=3$ tree; the tree is forward-only, so the $H{=}2,3,4$ rows are one run read at increasing depth. $H$ counts encoded levels including the root.
\begin{table}[h]\centering\small\setlength{\tabcolsep}{4pt}
\caption{Single-hop geometry control with the continuation (next-document)
instruction: aggregation over prefixes of the same $b=3$ tree, \texttt{nDCG@10},
separate from the recovery tree of Table~\ref{tab:main-singlehop}.
The matched recovery-only chat ladder is in Table~\ref{tab:chat-prefix}.}
\label{tab:depth-composition}
\scalebox{0.85}{%
\begin{tabular}{@{}lcccc@{}}
\toprule
\textbf{$H$ (max. states)} & \textbf{\texttt{BRIGHT}} & \textbf{\texttt{NanoBEIR}} & \textbf{\texttt{ToolRet}} & \textbf{\texttt{TopiOCQA}}\\
\midrule
2 (4) & \cBri{30.90} & \cNano{67.65} & \cTool{47.73} & \cTopi{68.32}\\
3 (13) & \cBri{31.09} & \bNano{68.05} & \cTool{48.07} & \cTopi{69.89}\\
4 (40) & \bBri{31.12} & \cNano{67.96} & \bTool{48.15} & \bTopi{70.20}\\
\bottomrule
\end{tabular}%
}
\end{table}

\subsection{Matched maximum state budgets}
\label{app:state-budgets}
The multi-hop ladder compares deep and wide configurations with ceilings of 13 and 40 states under the same global readout. Within each pair, depth improves \texttt{Recall@5} on all four suites. Eligibility and deduplication can reduce realized frontiers; equal ceilings need not imply equal executed calls, latency, or token exposure.
\begin{table}[h]\centering\small\setlength{\tabcolsep}{3.5pt}
\caption{Multi-hop geometry ladder, global readout, \texttt{Recall@5} / \texttt{Recall@10},
All queries, raw cosine scores; maximum states in parentheses.
Deep and wide configurations are paired by their maximum state budgets.}
\label{tab:multihop-ladder}
\scalebox{0.85}{%
\begin{tabular}{@{}lrrrrr@{}}
\toprule
\textbf{\texttt{Suite}} & \textbf{\texttt{\rdrconfig{2}{3} (4)}} & \textbf{\texttt{\rdrconfig{3}{3} (13)}} & \textbf{\texttt{\rdrconfig{2}{12} (13)}} & \textbf{\texttt{\rdrconfig{4}{3} (40)}} & \textbf{\texttt{\rdrconfig{2}{39} (40)}} \\
\midrule
MuSiQue & \cMusa{75.90} / \cMusb{82.23} & \cMusa{79.91} / \cMusb{87.24} & \cMusa{71.23} / \cMusb{78.96} & \cMusa{80.14} / \cMusb{87.41} & \cMusa{66.92} / \cMusb{75.25}\\
BrowseComp+ & \cBca{21.78} / \cBcb{29.76} & \cBca{24.07} / \cBcb{32.27} & \cBca{20.38} / \cBcb{28.05} & \cBca{25.28} / \cBcb{33.38} & \cBca{19.41} / \cBcb{26.73}\\
FanOutQA & \cFana{33.19} / \cFanb{50.10} & \cFana{36.34} / \cFanb{54.49} & \cFana{32.77} / \cFanb{49.20} & \cFana{37.78} / \cFanb{57.07} & \cFana{31.29} / \cFanb{47.46}\\
FRAMES & \cFra{76.05} / \cFrb{84.49} & \cFra{78.15} / \cFrb{86.44} & \cFra{73.30} / \cFrb{83.39} & \cFra{77.41} / \cFrb{86.28} & \cFra{70.12} / \cFrb{81.44}\\
\bottomrule
\end{tabular}%
}
\end{table}

\paragraph{The same control on single-hop retrieval.} Single-hop breadth uses the shallow \rdrconfig{2}{m} operator of Table~\ref{tab:main-singlehop}: the root and $m$ independent observations, searched separately and combined by the same level-balanced rule, so $m$ observations cost $1+m$ encoder calls. Matching the two tree budgets gives $m=12$ against \rdrconfig{3}{3} at 13 states and $m=39$ against \rdrconfig{4}{3} at 40. Table~\ref{tab:singlehop-geometry} reports the three suites whose root scores are identical in both controls; ToolRet and CoIR use a different task aggregation in the breadth runs and are omitted rather than rescaled.
\begin{table}[h]\centering\small\setlength{\tabcolsep}{4pt}
\caption{Equal maximum state budgets on single-hop retrieval, \texttt{nDCG@10}. Depth columns
are prefixes of the continuation-instruction $b=3$ tree; breadth columns are the
\rdrconfig{2}{m} operator at the matched maximum budget. Depth uses a 4096-token
query budget because a level-four state carries three retrieved documents;
breadth carries one and uses 2048. These are separate geometry controls,
not replacements for the recovery-only main-table results.}
\label{tab:singlehop-geometry}
\scalebox{0.85}{%
\begin{tabular}{@{}lrrrrr@{}}
\toprule
 & & \multicolumn{2}{c}{\textbf{\texttt{Up to 13 states}}} & \multicolumn{2}{c}{\textbf{\texttt{Up to 40 states}}}\\
\cmidrule(lr){3-4}\cmidrule(lr){5-6}
\textbf{\texttt{Suite}} & \textbf{single-step} & \textbf{wide $m{=}12$} & \textbf{\texttt{deep \rdrconfig{3}{3}}} & \textbf{wide $m{=}39$} & \textbf{\texttt{deep \rdrconfig{4}{3}}}\\
\midrule
BRIGHT & \cBri{28.97} & \cBri{30.33} & \bBri{31.09} & \cBri{30.32} & \bBri{31.12}\\
NanoBEIR & \cNano{66.55} & \cNano{67.94} & \bNano{68.05} & \cNano{67.96} & \cNano{67.96}\\
TopiOCQA & \cTopi{63.49} & \cTopi{66.89} & \bTopi{69.89} & \cTopi{67.10} & \bTopi{70.20}\\
\bottomrule
\end{tabular}%
}
\end{table}

The ordering is the same as on multi-hop, but the margin is not. Depth leads by $0.00$ to $0.80$ on BRIGHT and NanoBEIR, against $5.9$ to $13.2$ \texttt{Recall@5} on the multi-hop suites, and breadth saturates early: moving from eight to thirty-nine observations changes BRIGHT by $+0.16$ and NanoBEIR by $0.00$. TopiOCQA is the exception, increasing from $3.0$ to $3.1$ \texttt{nDCG@10}, showing a stronger benefit from accumulated retrieval context on this conversational task without identifying dialogue turns with evidence hops. Two regimes therefore behave differently under the same operator: where evidence must be chained, accumulated context is worth its sequential cost; where one refinement suffices, a single wide step recovers nearly all of the gain at a fraction of the latency, because its $m$ observations are encoded in one batch and searched in one batched operation rather than in $H$ dependent rounds.

\subsection{Operation counts and wall-clock time}
\label{app:operation-counts}
\begin{table}[h]\centering\small
\caption{Query-side work, excluding the cached document index.
$N$ is the number of eligible recovery locations. Primary counts assume
a complete $b=3,H=4$ tree.}
\label{tab:query-cost}
\scalebox{0.85}{%
\begin{tabular}{@{}lrrl@{}}
\toprule
\textbf{\texttt{Mode}} & \textbf{\texttt{Encodings}} & \textbf{\texttt{Full-index lookups}} & \textbf{\texttt{Additional selection}} \\
\midrule
Single-step & \texttt{1} & \texttt{1} & None \\
Single-hop $m$ views & $1+m$ & $1+m$ & None \\
Primary tree & \texttt{40} & \texttt{40} & Global score reduction \\
Tree + recovery ($m=1$) & $40+N$ & $40+N$ & Optional fusion \\
Tree + Assembly & $40+10$ & $40$ & Ten pool-restricted steps \\
\bottomrule
\end{tabular}%
}
\end{table}

Table~\ref{tab:query-cost} counts query-side operations. $N$ denotes the actual eligible non-root recovery contexts, not an assumed constant. Assembly adds ten dependent encodings against the gathered pool; these are not ten additional full-index searches. A two-level shallow search has two dependent rounds, while \rdrconfig{4}{3} has four.
\paragraph{Wall-clock cost of the same prefixes.} Because the tree is forward-only, the prefixes of one \rdrconfig{4}{3} run are the shallower configurations, so their cost is the cumulative per-level cost of that run. Table~\ref{tab:wallclock} reports it as measured on MuSiQue (960 queries after excluding five warm-up queries per shard, one process per A100-80GB with no co-located job, the states of a level encoded as one batch, CUDA-synchronized timing with model and index loading excluded, every state a full forward pass without KV-caching, exact GPU search over the cached index).
\begin{table}[h]\centering\small\setlength{\tabcolsep}{4pt}
\caption{Query-side cost per question on MuSiQue and the \texttt{Recall@5} it buys
(raw cosine scores). State counts are theoretical maxima; times are measured.
GRITHopper is bidirectional and is timed and scored through the same tree
configuration; its native-protocol score is in Table~\ref{tab:main-multihop}.}
\label{tab:wallclock}
\scalebox{0.85}{%
\begin{tabular}{@{}lrrrr@{}}
\toprule
\textbf{\texttt{Configuration}} & \textbf{\texttt{Max. states}} & \textbf{\texttt{Encode (ms)}} & \textbf{\texttt{Search (ms)}} & \textbf{\texttt{R@5}}\\
\midrule
\rdrconfig{1}{0} (single-step) & \texttt{1} & \texttt{30} & \texttt{0.10} & \cMusa{58.51}\\
\rdrconfig{2}{3} & \texttt{4} & \texttt{99} & \texttt{0.25} & \cMusa{75.90}\\
\rdrconfig{3}{3} & \texttt{13} & \texttt{364} & \texttt{0.41} & \cMusa{79.91}\\
\rdrconfig{4}{3} & \texttt{40} & \texttt{1020} & \texttt{0.59} & \cMusa{80.14}\\
Chain ($H{=}4$, $b{=}1$), global readout & \texttt{4} & \texttt{151} & \texttt{0.39} & \cMusa{80.72}\\
GRITHopper-7B, same tree & \texttt{40} & \texttt{1079} & \texttt{0.61} & \cMusa{80.06}\\
\bottomrule
\end{tabular}%
}
\end{table}

Search is negligible throughout; the cost is encoding, and it grows with depth because each level appends a full document to the query (per-level encode means 30, 68, 265, and 656\,ms). This holds on larger indices as well: on TopiOCQA's 1M-passage index (fp16, 8.2\,GB, exact GPU search), \rdrconfig{4}{3} spends 30\,ms per query on search and 2.28\,s on encoding, and on BrowseComp+ (100k documents) 2.9\,ms and 2.95\,s, because deeper states carry up to three retrieved documents. \rdrconfig{3}{3} delivers 79.91 for 0.36\,s, within 0.23 of the 1.02\,s \rdrconfig{4}{3}, and the first level of context (\rdrconfig{2}{3}, 0.10\,s) already accounts for most of the gain over the root. Under the same tree, GRITHopper-7B requires 1.08\,s. A single chain with the global readout encodes four states in 0.15\,s and reaches 80.72 \texttt{Recall@5}.

\FloatBarrier
\section{Readout and recovery}
\label{app:raw-readout}
We compare five outputs of the same RDR(4,3) traversal. Let $E$ be the documents selected during traversal. A ranks $E$ by path-product scores; C is the primary global readout. B restricts C to $E\cap\operatorname{supp}(C)$ without changing the scores; selected documents outside C's final sparse support are omitted, not zero-filled. A+R and C+R add the same recovery view through z-agreement (Appendix~\ref{app:z-agreement}). A+R ranks $E\cup\operatorname{supp}(R)$, so it can add candidates rather than only rerank $E$. Table~\ref{tab:raw-interaction} reports all five outputs.

\begin{table}[h]\centering\small\setlength{\tabcolsep}{3pt}
\caption{Readout and recovery on a shared raw-score traversal, \texttt{Recall@5}.
$I=\Delta_A-\Delta_C$ compares recovery gains from the two baselines.
Intervals use 2,000 paired query-bootstrap samples; means weight suites equally.}
\label{tab:raw-interaction}
\scalebox{0.85}{%
\begin{tabular}{@{}lrrrrr@{}}
\toprule
\textbf{\texttt{Readout}} & \textbf{\texttt{MuSiQue}} & \textbf{\texttt{BC+}} & \textbf{\texttt{FanOutQA}} & \textbf{\texttt{FRAMES}} & \textbf{\texttt{Mean}}\\
\midrule
A: realized path ranking & \cMusa{75.97} & \cBca{21.63} & \cFana{36.44} & \cFra{76.71} & \cMh{52.69}\\
B: C restricted to selected documents & \cMusa{80.14} & \cBca{25.28} & \cFana{38.00} & \cFra{77.43} & \cMh{55.21}\\
C: global readout & \cMusa{80.14} & \cBca{25.28} & \cFana{37.78} & \cFra{77.41} & \cMh{55.15}\\
A+R & \cMusa{79.91} & \cBca{24.24} & \cFana{41.68} & \cFra{79.18} & \cMh{56.25}\\
C+R & \cMusa{81.45} & \cBca{25.28} & \cFana{40.66} & \cFra{77.89} & \cMh{56.32}\\
\midrule
$\Delta_A$ & \diffup{+3.94} & \diffup{+2.61} & \diffup{+5.24} & \diffup{+2.47} & \diffup{+3.57}\\
$\Delta_C$ & \diffup{+1.31} & \diffup{+0.00} & \diffup{+2.88} & \diffup{+0.49} & \diffup{+1.17}\\
$I$ & \diffup{+2.63} & \diffup{+2.61} & \diffup{+2.36} & \diffup{+1.98} & \diffup{+2.40}\\
95\% CI for $I$ & [1.44,3.83] & [1.67,3.60] & [0.65,4.09] & [0.83,3.12] & ---\\
\bottomrule
\end{tabular}%
}
\end{table}

Recovery shows a larger \texttt{Recall@5} benefit over the realized baseline across all four suites. At \texttt{Recall@10}, the mean interaction decreases to 1.48 points; the suite-level values are 2.54, 1.37, 2.04, and $-0.01$, respectively, with the FRAMES interval [$-0.87$,0.81] including zero. The same-score support comparison B versus C changes mean \texttt{Recall@5} by only $-0.06$ points but increases \texttt{Recall@100} by 2.96, 7.62, 9.55, and 3.39 points (mean 5.88). Thus, the top-rank benefit is largely retained when output is restricted to selected evidence, while additional candidates improve recall at larger cutoffs. A versus B changes both scoring and sparse support; B versus C holds scores fixed and varies output support.

\subsection{Recovery views on the primary traversal}
\label{app:auxiliary-current}
Recovery uses the same encoder with a different instruction, not a second learned operator (\sitepage{docs/readout/recovery-fusion/}{animation}). On multi-hop trees, the recovery view renders the last observation as ``Retrieved (incorrect)'' after its ancestors; it uses the chain-recovery wording described in Table~\ref{tab:new-instructions}. On single-hop, it drives the primary tree; on a continuation tree, it can provide additional rankings of the same observed contexts. A complete \rdrconfig{4}{3} tree has 39 non-root contexts, but actual recovery eligibility depends on the generating configuration.
\subsubsection{Z-agreement fusion}
\label{app:z-agreement}
Let $r_v(d)$ be the aggregated score of document $d$ in view $v\in\{\mathrm{primary},\mathrm{recovery}\}$, with scored support $S_v$ and $n_v=|S_v|$. For finite scores and $n_v\geq2$, we standardize each view on its own support:
\begin{align}
\mu_v &= \frac{1}{n_v}\sum_{d\in S_v}r_v(d),\\
\sigma_v &= \sqrt{\frac{1}{n_v-1}
  \sum_{d\in S_v}(r_v(d)-\mu_v)^2},\\
z_v(d) &= \frac{r_v(d)-\mu_v}{\widetilde\sigma_v},
\qquad
\widetilde\sigma_v =
\begin{cases}
1,&\sigma_v=0,\\
\sigma_v,&\text{otherwise}.
\end{cases}
\end{align}
On $S=\bigcup_v S_v$, a missing document receives that view's minimum standardized score:
\begin{equation}
\widehat z_v(d)=
\begin{cases}
z_v(d),&d\in S_v,\\
\min_{u\in S_v}z_v(u),&d\notin S_v.
\end{cases}
\end{equation}
The final score is the equal-weight sum
\begin{equation}
s_{\mathrm{agree}}(d)=
\widehat z_{\mathrm{primary}}(d)+\widehat z_{\mathrm{recovery}}(d).
\end{equation}
Fusion changes the final ranking while retaining the primary traversal.
\paragraph{The recovery views ranked alone.} The primary levels and the auxiliary recovery views are scored over one traversal so that the recovery contribution can be read out on its own. The traversal itself is unchanged in every row of Table~\ref{tab:recovery-only}: expansion is always driven by the continuation instruction, and only the final ranking differs.
\begin{table}[h]\centering\small\setlength{\tabcolsep}{4pt}
\caption{Readouts over one \rdrconfig{4}{3} traversal, \texttt{Recall@5}; primary $+$ recovery uses the main z-agreement fusion.
``Recovery alone'' ranks only the recovery views; the primary
levels still decide which states are expanded.}
\label{tab:recovery-only}
\scalebox{0.85}{%
\begin{tabular}{@{}lrrrr@{}}
\toprule
\textbf{\texttt{Readout}} & \textbf{\texttt{MuSiQue}} & \textbf{\texttt{BrowseComp+}} & \textbf{\texttt{FanOutQA}} & \textbf{\texttt{FRAMES}}\\
\midrule
realized $b{=}3$ & \cMusa{75.90} & \cBca{21.59} & \cFana{36.50} & \cFra{76.71}\\
primary levels & \cMusa{80.14} & \bBca{25.28} & \cFana{37.78} & \cFra{77.41}\\
recovery alone & \cMusa{80.47} & \cBca{24.73} & \cFana{40.31} & \cFra{76.22}\\
primary $+$ recovery & \bMusa{81.45} & \bBca{25.28} & \bFana{40.66} & \bFra{77.89}\\
\bottomrule
\end{tabular}%
}
\end{table}

For RDR-8B, the recovery views alone are competitive with the primary levels, exceeding them by $0.33$ on MuSiQue and $2.53$ on FanOutQA while losing $0.55$ and $1.19$ on the other two, so the auxiliary view is not a small correction on top of the tree but a comparable ranking of the same states.

\FloatBarrier
\section{Search and readout on a shared traversal}
\label{app:new-readout}
\begin{figure}[h]
\centering
\includegraphics[width=\linewidth]{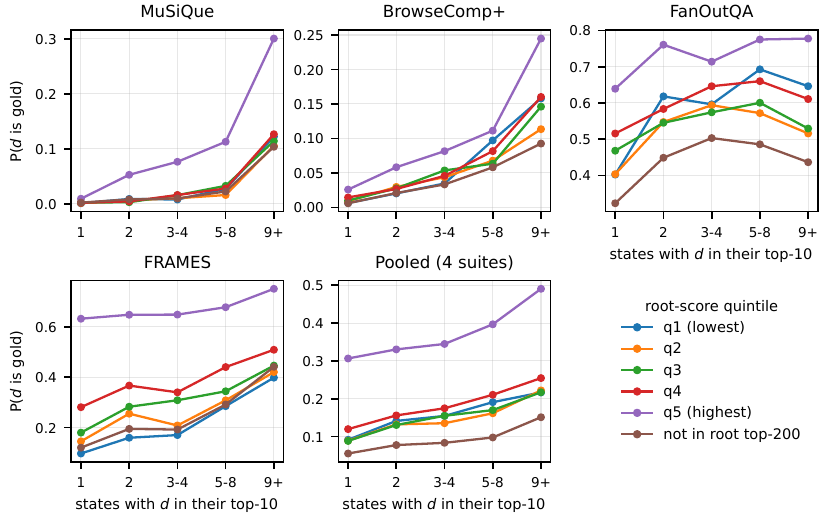}
\caption{Documents retrieved by more states are more often relevant.
P(gold) against the number of states whose top-10 contains the document,
per suite and pooled over the four multi-hop suites, one line per root-score
quintile plus documents absent from the root's top-200 (pooled: 5.5\%
$\rightarrow$ 15.1\%).}
\label{fig:new-visits}
\end{figure}

This appendix separates the readout from the search; the \sitename{} animates the compared readouts on a toy traversal (\sitepage{docs/readout/realized/}{realized paths}, \sitelink{docs/readout/global/}{global readout}). Each comparison reads out one saved traversal, so the states and the documents it retrieves and selects are identical across rows; only the scoring changes. The step from $A$ to $B$ isolates scoring the selected documents with all states instead of their own path, and the step from $B$ to $C$ isolates the candidates that the search never selected, so differences between rows cannot stem from the search. On one saved \rdrconfig{4}{3} traversal per suite (2,953 queries; the primary readout reproduces Table~\ref{tab:main-multihop} exactly), we rank the documents selected during traversal ($E$) by their path product ($A$) and by the level-balanced readout over all states ($B$), and compare both with the complete support ($C$; Table~\ref{tab:new-readout-ladder}), reporting paired bootstrap intervals (2,000 resamples). Scoring $E$ with all states instead of their paths raises mean \texttt{Recall@5} by 2.5 points, with intervals above zero on MuSiQue, BrowseComp+, and FanOutQA (Table~\ref{tab:new-readout-steps}) and the largest gains on three- and four-hop questions (Table~\ref{tab:new-readout-strata}); adding the unselected candidates ($C$) leaves \texttt{Recall@5} unchanged and raises mean \texttt{Recall@100} by 5.9 points (Appendix~\ref{app:raw-readout}). Removing the root from the readout costs 3.9 and 6.8 points on MuSiQue and FRAMES. MDR's sequence scoring is lower than the path product on three suites and higher on FanOutQA, where outputs of whole chains diversify the evidence set; Assembly (Appendix~\ref{app:new-assembly}) targets this case. Rank-based fusion of the same states (reciprocal rank fusion with $k=60$, and Borda) is 12--18 points below score-based readout. Pooled over the four suites, documents retrieved by more states are more often relevant at every root-score level (Figure~\ref{fig:new-visits}).
\begin{table}[h]\centering\small\setlength{\tabcolsep}{4pt}
\caption{Readouts of one \rdrconfig{4}{3} traversal, \texttt{Recall@5}. Rows
$A$--$B_{-\mathrm{root}}$ rank the selected set $E$; $C$ ranks the complete
support. RRF rows fuse the same states by rank, $k=60$ (means only).}
\label{tab:new-readout-ladder}
\scalebox{0.85}{%
\begin{tabular}{@{}lrrrrr@{}}
\toprule
\textbf{\texttt{Readout}} & \textbf{\texttt{MuSiQue}} & \textbf{\texttt{BC+}} & \textbf{\texttt{FanOutQA}} & \textbf{\texttt{FRAMES}} & \textbf{\texttt{Mean}}\\
\midrule
$A$ path product, on $E$ & \cMusa{75.97} & \cBca{21.63} & \cFana{36.44} & \cFra{76.71} & \cMh{52.69}\\
MDR sequence sum, on $E$ & \cMusa{57.55} & \cBca{16.32} & \cFana{45.64} & \cFra{72.14} & \cMh{47.91}\\
$B$ level-balanced mean, on $E$ & \cMusa{80.14} & \cBca{25.28} & \cFana{38.00} & \cFra{77.43} & \cMh{55.21}\\
$B_{-\mathrm{root}}$ (levels $\geq 2$), on $E$ & \cMusa{76.27} & \cBca{25.17} & \cFana{39.30} & \cFra{70.62} & \cMh{52.84}\\
$C$ global readout (primary) & \cMusa{80.14} & \cBca{25.28} & \cFana{37.78} & \cFra{77.41} & \cMh{55.15}\\
\midrule
Flat RRF &  &  &  &  & \cMh{40.05}\\
Level-balanced RRF &  &  &  &  & \cMh{42.60}\\
Post-order RRF (COR) &  &  &  &  & \cMh{41.86}\\
Borda &  &  &  &  & \cMh{37.20}\\
\bottomrule
\end{tabular}%
}
\end{table}

\begin{table}[h]\centering\scriptsize\setlength{\tabcolsep}{3pt}
\caption{Step differences in \texttt{Recall@5} with paired 95\% bootstrap intervals
(2,000 resamples, seed 20260921).}
\label{tab:new-readout-steps}
\scalebox{0.85}{%
\begin{tabular}{@{}lrrrr@{}}
\toprule
\textbf{\texttt{Step}} & \textbf{\texttt{MuSiQue}} & \textbf{\texttt{BC+}} & \textbf{\texttt{FanOutQA}} & \textbf{\texttt{FRAMES}}\\
\midrule
$A \rightarrow B$ & $+4.17$ [$3.02$, $5.31$] & $+3.65$ [$2.74$, $4.56$] & $+1.55$ [$0.01$, $3.09$] & $+0.71$ [$-0.56$, $1.90$]\\
$B \rightarrow C$ & $0.00$ [$0.00$, $0.00$] & $0.00$ [$0.00$, $0.00$] & $-0.22$ [$-0.43$, $-0.05$] & $-0.02$ [$-0.06$, $0.00$]\\
$B \rightarrow B_{-\mathrm{root}}$ & $-3.88$ [$-4.84$, $-2.91$] & $-0.10$ [$-0.68$, $0.48$] & $+1.31$ [$-0.02$, $2.66$] & $-6.81$ [$-8.00$, $-5.58$]\\
$A \rightarrow$ MDR & $-18.42$ [$-20.43$, $-16.47$] & $-5.31$ [$-6.92$, $-3.62$] & $+9.20$ [$7.13$, $11.14$] & $-4.57$ [$-6.33$, $-2.67$]\\
\bottomrule
\end{tabular}%
}
\end{table}

\begin{table}[h]\centering\small
\caption{MuSiQue by number of gold documents, \texttt{Recall@5} ($n = 518 / 316 / 166$).}
\label{tab:new-readout-strata}
\scalebox{0.85}{%
\begin{tabular}{@{}lrrr@{}}
\toprule
\textbf{\texttt{Readout}} & \textbf{\texttt{2 gold}} & \textbf{\texttt{3 gold}} & \textbf{\texttt{4 gold}}\\
\midrule
Path product & \cMusa{90.44} & \cMusa{67.62} & \cMusa{46.69}\\
MDR sequence sum & \cMusa{64.96} & \cMusa{54.11} & \cMusa{40.96}\\
$B = C$ & \cMusa{89.00} & \cMusa{79.01} & \cMusa{54.67}\\
\bottomrule
\end{tabular}%
}
\end{table}

\FloatBarrier
\section{Single-hop search and readout}
\label{app:new-singlehop}
On NanoBEIR and BRIGHT, single-hop readouts follow the multi-hop pattern in both instruction families (Tables~\ref{tab:new-singlehop} and~\ref{tab:new-singlehop-diff}). The terminal-state readout, the jointly encoded feedback vector, or MDR's sequence sum falls below the root. The path product improves over the root, and the global readout exceeds the path product by 1.05 and 0.92 points (intervals above zero). Because raw cosine scores are below one, a path product can only shrink along a path. Every document ranks below the documents on its own path, so the root picks lead the list; once the root ranking is complete, it is essentially the root order with a few tree documents inserted. Restricted to the selected documents and backfilled with the root ranking, the level-balanced readout is within 0.2 points of the global readout (intervals include zero). As in multi-hop suites (Appendix~\ref{app:new-readout}), the top-rank gain therefore comes from scoring the selected documents with all states, not from candidates the search never selected. The single-hop implementation does not deduplicate across branches, so the selected set $E$ contains about six distinct documents per query; readouts restricted to $E$ are therefore reported both on $E$ alone and backfilled with the root ranking.

On TopiOCQA, ToolRet, and a CoIR sample (Tables~\ref{tab:new-singlehop-suites} and~\ref{tab:new-singlehop-diff-suites}), the global readout exceeds the path product on every suite, with intervals above zero, most on conversational retrieval ($+4.48$), where the last hops matter most: because the product keeps parent documents in front, it captures 2.9 of the tree's 7.4 points there. Terminal-state and MDR readouts fall below the root on every suite. The level-balanced readout restricted to $E$ matches the global readout on TopiOCQA and ToolRet. On CoIR, the path product falls below the root ($-0.69$), the global readout does not ($+0.31$, interval includes zero), and the unselected candidates add $0.36$ points (interval above zero). The CoIR sample draws up to 1,000 queries per subsplit (17,901 queries, official ten-dataset macro); its root and tree scores, 78.56 and 78.87, are close to the full-set 78.77 and 78.88.

The beam and document-expansion configurations of prior work (Table~\ref{tab:search-readout}a) fall 19--23 \texttt{nDCG@10} points below the root on the five-suite mean and below it on every suite (Table~\ref{tab:new-singlehop-prior}). Beam retrievers output full chains one after another, so the first chain's later hops take ranks that the root's top hits held; a single information need gains nothing from them. Document-as-query expansion replaces the query with document neighbors, which hurts most on CoIR. The wider beam is lower still, because it selects chains more by their product than by their first hop. The global readout exceeds each configuration by 21.9--25.6 points, with 95\% intervals above zero on every suite. These are inference adaptations with RDR's encoder, not the original trained systems.
\begin{table}[h]\centering\small\setlength{\tabcolsep}{3.5pt}
\caption{Prior-work configurations on single-hop retrieval (Table~\ref{tab:search-readout}a),
\texttt{nDCG@10}, recovery instruction, same queries as
Table~\ref{tab:new-singlehop-suites}. Beam outputs are the realized chains in
hop order, completed with the root ranking when they hold fewer than ten
distinct documents (at most 4.6\% of queries, $W{=}5$ only). The root was
re-encoded for this run; on CoIR, 10 of 17,901 queries differ in bf16
batching (78.57 versus 78.56). Joint feedback uses the benchmark
instruction; DC-PRF's interpolation uses its root weight $\lambda=0.8$, and
$\lambda=0.5$ and $0.2$ are reported without selection.}
\label{tab:new-singlehop-prior}
\scalebox{0.85}{%
\begin{tabular}{@{}lrrrrrrr@{}}
\toprule
\textbf{\texttt{Configuration}} & \textbf{\texttt{NanoBEIR}} & \textbf{\texttt{BRIGHT}} & \textbf{\texttt{TopiOCQA}} & \textbf{\texttt{ToolRet}} & \textbf{\texttt{CoIR}} & \textbf{\texttt{Mean}} & \textbf{$\Delta$ root}\\
\midrule
Root & \cNano{66.55} & \cBri{28.99} & \cTopi{63.37} & \cTool{46.44} & \cCoir{78.57} & \cAvg{56.78} & \\
as in ANCE-PRF ($m{=}3$) & \cNano{64.60} & \cBri{28.92} & \cTopi{46.44} & \cTool{45.62} & \cCoir{77.96} & \cAvg{52.71} & $-4.08$\\
as in DC-PRF ($\lambda{=}0.8$) & \cNano{66.90} & \cBri{29.25} & \cTopi{66.25} & \cTool{46.66} & \cCoir{78.79} & \cAvg{57.57} & $+0.79$\\
\quad $\lambda{=}0.5$ & \cNano{66.95} & \cBri{29.62} & \cTopi{66.93} & \cTool{46.59} & \cCoir{78.68} & \cAvg{57.75} & $+0.97$\\
\quad $\lambda{=}0.2$ & \cNano{66.19} & \cBri{29.89} & \cTopi{62.50} & \cTool{45.51} & \cCoir{77.77} & \cAvg{56.37} & $-0.41$\\
as in BeamDR, $W{=}5$ & \cNano{43.41} & \cBri{19.42} & \cTopi{29.85} & \cTool{30.59} & \cCoir{63.90} & \cAvg{37.43} & $-19.35$\\
as in MDR, $W{=}5$ & \cNano{42.42} & \cBri{19.52} & \cTopi{26.88} & \cTool{29.97} & \cCoir{63.28} & \cAvg{36.41} & $-20.37$\\
as in BeamDR, $W{=}13$ & \cNano{39.91} & \cBri{16.49} & \cTopi{30.29} & \cTool{28.37} & \cCoir{62.55} & \cAvg{35.52} & $-21.26$\\
as in MDR, $W{=}13$ & \cNano{38.05} & \cBri{16.31} & \cTopi{25.86} & \cTool{27.38} & \cCoir{61.34} & \cAvg{33.79} & $-23.00$\\
as in COR & \cNano{46.96} & \cBri{17.48} & \cTopi{47.95} & \cTool{30.28} & \cCoir{42.18} & \cAvg{36.97} & $-19.81$\\
\midrule
\multicolumn{8}{@{}l}{\emph{Search variants with RDR's readouts (Table~\ref{tab:search-readout}b)}}\\
chain / global readout & \cNano{67.21} & \cBri{30.34} & \cTopi{66.86} & \cTool{46.91} & \cCoir{78.44} & \cAvg{57.95} & $+1.17$\\
beam ($W{=}13$) / path product & \cNano{66.67} & \cBri{28.98} & \cTopi{63.38} & \cTool{46.33} & \cCoir{78.05} & \cAvg{56.68} & $-0.10$\\
beam ($W{=}13$) / global readout & \bNano{68.93} & \bBri{31.01} & \bTopi{71.55} & \cTool{47.94} & \cCoir{78.56} & \bAvg{59.60} & $+2.81$\\
document-as-query / global readout & \cNano{64.73} & \cBri{29.27} & \cTopi{61.70} & \cTool{41.85} & \cCoir{77.60} & \cAvg{55.03} & $-1.75$\\
\midrule
RDR, global readout & \cNano{68.13} & \cBri{30.81} & \cTopi{70.79} & \bTool{48.11} & \bCoir{78.87} & \cAvg{59.34} & $+2.56$\\
\bottomrule
\end{tabular}%
}
\end{table}

Root interpolation at DC-PRF's weight is the only prior configuration above the root ($+0.79$ [$0.63$, $0.96$]), mainly on TopiOCQA, and stays $1.77$ [$1.50$, $2.06$] below RDR; joint feedback falls $4.08$ [$3.60$, $4.54$] below the root. With the global readout, a 13-wide beam reaches 59.60, $0.25$ [$0.05$, $0.45$] above the tree, so on single-hop retrieval, the readout, not the search, carries the gain.
\begin{table}[h]\centering\small
\caption{Single-hop readouts, task-macro \texttt{nDCG@10} over NanoBEIR and BRIGHT
(25 tasks), recovery and continuation (next-document) instruction.
Backfilled: $E$ ranked by the readout, then filled with the root's top-200
in root order, duplicates skipped.}
\label{tab:new-singlehop}
\scalebox{0.85}{%
\begin{tabular}{@{}lrr@{}}
\toprule
\textbf{\texttt{Readout}} & \textbf{\texttt{Recovery}} & \textbf{\texttt{Next-doc}}\\
\midrule
Root & \texttt{48.52} & \texttt{48.52}\\
Joint feedback ($m{=}3$) & -- & \texttt{47.52}\\
Chain, terminal state & \texttt{47.95} & \texttt{47.40}\\
Path product, on $E$ & \texttt{46.49} & \texttt{47.33}\\
Path product, backfilled & \texttt{49.16} & \texttt{49.35}\\
MDR sequence sum, on $E$ & \texttt{42.55} & \texttt{42.42}\\
MDR sequence sum, backfilled & \texttt{45.19} & \texttt{44.43}\\
$B$ level-balanced mean, on $E$ & \texttt{47.46} & \texttt{48.38}\\
$B$, backfilled & \texttt{50.11} & \texttt{50.40}\\
Global readout (primary) & \texttt{50.22} & \texttt{50.27}\\
\bottomrule
\end{tabular}%
}
\end{table}

\begin{table}[h]\centering\scriptsize
\caption{Paired differences in single-hop \texttt{nDCG@10} (25 tasks) with 95\%
bootstrap intervals (queries resampled within tasks, 2,000 resamples, seed
20260921). bf.: backfilled with the root ranking.}
\label{tab:new-singlehop-diff}
\scalebox{0.85}{%
\begin{tabular}{@{}lrr@{}}
\toprule
\textbf{\texttt{Comparison}} & \textbf{\texttt{Recovery}} & \textbf{\texttt{Next-doc}}\\
\midrule
Terminal chain $-$ root & $-0.57$ [$-1.38$, $0.22$] & $-1.12$ [$-1.93$, $-0.31$]\\
Path product (bf.) $-$ root & $+0.64$ [$0.39$, $0.90$] & $+0.83$ [$0.48$, $1.15$]\\
MDR (bf.) $-$ root & $-3.33$ [$-4.13$, $-2.48$] & $-4.08$ [$-4.94$, $-3.24$]\\
$B$ (bf.) $-$ root & $+1.60$ [$1.08$, $2.11$] & $+1.89$ [$1.33$, $2.44$]\\
Global $-$ root & $+1.70$ [$1.14$, $2.24$] & $+1.75$ [$1.17$, $2.33$]\\
Global $-$ path product (bf.) & $+1.05$ [$0.56$, $1.55$] & $+0.92$ [$0.42$, $1.41$]\\
Global $-$ $B$ (bf.) & $+0.10$ [$-0.11$, $0.31$] & $-0.14$ [$-0.32$, $0.05$]\\
\bottomrule
\end{tabular}%
}
\end{table}

\begin{table}[h]\centering\small\setlength{\tabcolsep}{4pt}
\caption{Single-hop readouts per suite, \texttt{nDCG@10}, recovery instruction. Path,
MDR, and $B$ readouts are completed with the root ranking. NanoBEIR and
BRIGHT: task macro; TopiOCQA: query mean (2,514 queries); ToolRet: 35-group
macro (7,961 queries, per-query run); CoIR: ten-dataset macro on the
17,901-query sample. Root and the global readout reproduce
Table~\ref{tab:main-singlehop} on NanoBEIR and TopiOCQA; BRIGHT differs by
0.03, and ToolRet's per-query run gives 48.11 versus 48.04.}
\label{tab:new-singlehop-suites}
\scalebox{0.85}{%
\begin{tabular}{@{}lrrrrrr@{}}
\toprule
\textbf{\texttt{Readout}} & \textbf{\texttt{NanoBEIR}} & \textbf{\texttt{BRIGHT}} & \textbf{\texttt{TopiOCQA}} & \textbf{\texttt{ToolRet}} & \textbf{\texttt{CoIR}} & \textbf{\texttt{Mean}}\\
\midrule
Root & \cNano{66.55} & \cBri{28.99} & \cTopi{63.37} & \cTool{46.44} & \cCoir{78.56} & \cAvg{56.78}\\
Chain, terminal state & \cNano{64.66} & \cBri{29.86} & \cTopi{56.47} & \cTool{43.94} & \cCoir{76.63} & \cAvg{54.31}\\
Path product & \cNano{67.20} & \cBri{29.63} & \cTopi{66.31} & \cTool{47.24} & \cCoir{77.87} & \cAvg{57.65}\\
MDR sequence sum & \cNano{60.93} & \cBri{28.14} & \cTopi{51.45} & \cTool{44.31} & \cCoir{72.56} & \cAvg{51.48}\\
$B$ level-balanced mean, on $E$ & \cNano{68.05} & \cBri{30.68} & \cTopi{70.68} & \cTool{48.01} & \cCoir{78.50} & \cAvg{59.19}\\
Global readout (primary) & \cNano{68.13} & \cBri{30.81} & \cTopi{70.79} & \cTool{48.11} & \cCoir{78.87} & \cAvg{59.34}\\
\bottomrule
\end{tabular}%
}
\end{table}

\begin{table}[h]\centering\scriptsize\setlength{\tabcolsep}{2.5pt}
\caption{Paired differences in single-hop \texttt{nDCG@10} with 95\% bootstrap
intervals (2,000 resamples, seed 20260921), recovery instruction. NanoBEIR
and BRIGHT are pooled as in Table~\ref{tab:new-singlehop-diff}; CoIR is the
17,901-query sample. CC: global (complete-child) readout; path: path product.}
\label{tab:new-singlehop-diff-suites}
\scalebox{0.85}{%
\begin{tabular}{@{}lrrrr@{}}
\toprule
\textbf{\texttt{Comparison}} & \textbf{\texttt{NanoBEIR + BRIGHT}} & \textbf{\texttt{TopiOCQA}} & \textbf{\texttt{ToolRet}} & \textbf{\texttt{CoIR}}\\
\midrule
CC $-$ root & $+1.70$ [$1.14$, $2.24$] & $+7.42$ [$6.45$, $8.32$] & $+1.67$ [$1.20$, $2.13$] & $+0.31$ [$-0.20$, $0.85$]\\
Path $-$ root & $+0.64$ [$0.39$, $0.90$] & $+2.94$ [$2.52$, $3.38$] & $+0.80$ [$0.48$, $1.17$] & $-0.69$ [$-0.99$, $-0.36$]\\
Terminal $-$ root & $-0.57$ [$-1.38$, $0.22$] & $-6.91$ [$-8.33$, $-5.59$] & $-2.50$ [$-3.30$, $-1.68$] & $-1.93$ [$-2.43$, $-1.44$]\\
MDR $-$ root & $-3.33$ [$-4.13$, $-2.48$] & $-11.92$ [$-13.12$, $-10.75$] & $-2.13$ [$-2.89$, $-1.36$] & $-6.00$ [$-6.52$, $-5.47$]\\
CC $-$ path & $+1.05$ [$0.56$, $1.55$] & $+4.48$ [$3.68$, $5.23$] & $+0.87$ [$0.40$, $1.31$] & $+0.99$ [$0.50$, $1.49$]\\
CC $-$ $B$ & $+0.10$ [$-0.11$, $0.31$] & $+0.11$ [$-0.05$, $0.26$] & $+0.10$ [$-0.10$, $0.30$] & $+0.36$ [$0.08$, $0.66$]\\
\bottomrule
\end{tabular}%
}
\end{table}

\subsection{BRIGHT domain groups}
\label{app:bright-domains}
The largest original-BRIGHT gains occur on its seven StackExchange domains. Under BRIGHT-Pro's weighted-aspect evaluation \citep{zhao2026brightpro}, RDR reaches 61.13, compared with BGE-Reasoner's 61.82 (Table~\ref{tab:main-singlehop}). These are separate benchmark summaries; the grouped original-BRIGHT comparison in Table~\ref{tab:bright-domains} uses its corresponding root scores.
\begin{table}[h]\centering\small
\caption{Original BRIGHT, macro \texttt{nDCG@10}. Deltas are computed before rounding.
BGE uses an 8192-token limit and RDR a 4096-token limit.}
\label{tab:bright-domains}
\scalebox{0.85}{%
\begin{tabular}{@{}lrrrrr@{}}
\toprule
\textbf{\texttt{Domain group}} & \textbf{\texttt{RDR root}} & \textbf{\texttt{RDR tree}} & \textbf{$\Delta$} & \textbf{\texttt{BGE root}} & \textbf{Tree $-$ BGE}\\
\midrule
StackExchange (7) & \cBri{31.94} & \cBri{34.99} & \diffup{+3.05} & \cBri{41.44} & \diffdo{-6.45}\\
Coding/theorem (5) & \cBri{24.94} & \cBri{25.02} & \diffup{+0.09} & \cBri{30.72} & \diffdo{-5.70}\\
All BRIGHT (12) & \cBri{29.02} & \cBri{30.84} & \diffup{+1.82} & \cBri{36.97} & \diffdo{-6.13}\\
\bottomrule
\end{tabular}%
}
\end{table}

\FloatBarrier
\section{Same-encoder inference controls}
\label{app:inference-factorization}
These controls use RDR-8B and the same cached document index; the \sitename{} documents and animates each inference form (\sitepage{docs/search/joint-feedback/}{joint feedback}, \sitelink{docs/search/chain/}{chain}, \sitelink{docs/search/beam/}{beam}, \sitelink{docs/search/doc-as-query/}{document-as-query}). Joint feedback follows ANCE-PRF's input form \citep{yu2021anceprf}: the query and first-pass passages are encoded together into one query vector. The greedy chain selects one successor per state; terminal-state and all-level readouts differ in whether earlier rankings contribute to the output. Root interpolation follows DC-PRF's readout \citep{albishre2026dcprf}: the last chain state is interpolated with the root query as the $\ell_2$-normalized $\lambda z_{\mathrm{root}}+(1-\lambda)z_{\mathrm{last}}$, at DC-PRF's root weight $\lambda=0.8$. Beam-style search follows the path-search lineage of MDR and BeamDR \citep{xiong2021mdr,zhao2021beamdr}. These are inference adaptations at a shared encoder, rather than comparisons of their original training procedures. Joint feedback uses the benchmark instruction; the contextual arms use their stated update instructions.

All multi-hop controls in this comparison use raw cosine scores, $\tau=0.05$, top-200 per-state support, and, where indicated, the level-balanced readout. Table~\ref{tab:inference-factorization} lists the multi-hop inference forms; its primary tree row reproduces Table~\ref{tab:main-multihop}. All differences are measured against the root evaluated in this experiment.

\begin{table}[h]\centering\small\setlength{\tabcolsep}{3.5pt}
\caption{Inference forms with the same RDR encoder, \texttt{Recall@5} (raw cosine scores).
Mean weights the four suites equally; tree and Beam13 share a maximum
budget of 40 primary states, not a verified equal number of executed calls.}
\label{tab:inference-factorization}
\scalebox{0.85}{%
\begin{tabular}{@{}lrrrrr@{}}
\toprule
\textbf{\texttt{Inference form}} & \textbf{\texttt{MuSiQue}} & \textbf{\texttt{BrowseComp+}} & \textbf{\texttt{FanOutQA}} & \textbf{\texttt{FRAMES}} & \textbf{\texttt{Mean}}\\
\midrule
Root & \cMusa{58.51} & \cBca{16.87} & \cFana{28.63} & \cFra{66.77} & \cMh{42.70}\\
Joint feedback, $m=3$ & \cMusa{49.35} & \cBca{21.14} & \cFana{32.17} & \cFra{49.93} & \cMh{38.15}\\
Chain, terminal state & \cMusa{36.27} & \cBca{17.46} & \cFana{28.98} & \cFra{46.06} & \cMh{32.19}\\
Chain, root-interpolated ($\lambda{=}0.8$, as in DC-PRF) & \cMusa{61.73} & \cBca{18.93} & \cFana{29.42} & \cFra{68.62} & \cMh{44.68}\\
\quad $\lambda{=}0.5$ & \cMusa{64.91} & \cBca{20.77} & \cFana{31.29} & \cFra{64.38} & \cMh{45.34}\\
\quad $\lambda{=}0.2$ & \cMusa{48.86} & \cBca{19.58} & \cFana{29.91} & \cFra{53.09} & \cMh{37.86}\\
Chain, global readout & \cMusa{80.72} & \cBca{23.13} & \cFana{37.70} & \cFra{74.09} & \cMh{53.91}\\
Beam 5, global readout & \cMusa{80.27} & \cBca{25.60} & \cFana{37.57} & \cFra{76.01} & \cMh{54.86}\\
Beam 10, global readout & \cMusa{79.03} & \cBca{25.00} & \cFana{37.00} & \cFra{76.09} & \cMh{54.28}\\
Beam 13, global readout & \cMusa{78.59} & \cBca{24.32} & \cFana{37.11} & \cFra{75.50} & \cMh{53.88}\\
Tree, global readout & \cMusa{80.14} & \cBca{25.28} & \cFana{37.78} & \cFra{77.41} & \bMh{55.15}\\
\bottomrule
\end{tabular}%
}
\end{table}

Interpolating the last state with the root at DC-PRF's weight raises the terminal chain by 12.5 points to 44.68 \texttt{Recall@5}, 1.98 above the root (95\% intervals above zero on MuSiQue, BrowseComp+, and FRAMES) and 10.5 below the tree; the other weights were run without selection ($\lambda=0.5$: 45.34; $\lambda=0.2$: 37.86). Retaining all levels raises the chain's mean by 21.72 points; branching adds 1.24 over that aggregated chain. The tree improves over the chain on BrowseComp+, FanOutQA, and FRAMES, while the chain leads by 0.58 points on MuSiQue. The tree has the highest primary-readout mean among the tested beam widths, but Beam5 is slightly higher on MuSiQue and BrowseComp+. For the recovery-only view, Beam5 reaches 56.42 versus the tree's 55.44; the primary-readout comparison does not imply dominance across all views.

\begin{table}[h]\centering\small
\caption{Single-hop inference-form control, task-macro \texttt{nDCG@10} on the
fixed 43-task intersection: BRIGHT (12), CoIR (18), NanoBEIR (13), using the
continuation (next-document) instruction; Table~\ref{tab:main-singlehop}
uses recovery. Appendix~\ref{app:new-singlehop} reports both instruction
families on NanoBEIR and BRIGHT. Both planned feedback budgets are shown. This subset is separate from
CoIR's official ten-dataset main-table aggregation.}
\label{tab:singlehop-inference-forms}
\scalebox{0.85}{%
\begin{tabular}{@{}lrrrr@{}}
\toprule
\textbf{\texttt{Inference form}} & \textbf{\texttt{BRIGHT}} & \textbf{\texttt{CoIR subset}} & \textbf{\texttt{NanoBEIR}} & \textbf{\texttt{Task mean}}\\
\midrule
Root & \texttt{29.00} & \texttt{84.35} & \texttt{66.55} & \texttt{63.52}\\
Joint feedback, $m=1$ & \texttt{29.43} & \texttt{81.31} & \texttt{64.14} & \texttt{61.64}\\
Joint feedback, $m=3$ & \texttt{29.02} & \texttt{83.20} & \texttt{64.60} & \texttt{62.46}\\
Chain, terminal state & \texttt{29.38} & \texttt{81.97} & \texttt{63.87} & \texttt{61.82}\\
Tree, global readout & \texttt{31.12} & \texttt{84.35} & \texttt{67.96} & \textbf{\texttt{64.54}}\\
\bottomrule
\end{tabular}%
}
\end{table}

On the single-hop task intersection (Table~\ref{tab:singlehop-inference-forms}), the tree improves the task mean by 1.02 points, with gains on BRIGHT and NanoBEIR and a neutral result on this CoIR subset. The terminal chain and joint-feedback variants are below the root in aggregate, with effects varying by suite.

\paragraph{Paired uncertainty.} Query-paired bootstrap uses 2000 resamples, seed 20260921, within each suite. For tree minus aggregated chain, the \texttt{Recall@5} differences and 95\% intervals are $-0.58$ [$-1.59$, $0.48$] on MuSiQue, $2.14$ [$1.09$, $3.24$] on BrowseComp+, $0.09$ [$-1.30$, $1.51$] on FanOutQA, and $3.32$ [$2.08$, $4.50$] on FRAMES. MuSiQue's \texttt{Recall@10} interval is negative [$-2.09$, $-0.47$]. Tree minus Beam13 has positive \texttt{Recall@5} intervals on MuSiQue, BrowseComp+, and FRAMES, but not FanOutQA. Deltas use unrounded query-level scores; significance statements are restricted to the comparisons with reported intervals.

\paragraph{Document-as-query expansion.}\label{app:new-docquery} To separate learned state updates from tree expansion as such, we keep RDR's geometry, eligibility, and deduplication but let each child search with the selected document's own index embedding, as when retrieved papers are promoted to queries \citep{park2025cor}; this is a COR-style expansion and aggregation without COR's LLM-generated aspect queries, not a full reproduction. Learned, query-anchored states outperform document-neighborhood expansion on all four suites (Table~\ref{tab:new-docquery}).
\begin{table}[h]\centering\scriptsize\setlength{\tabcolsep}{3pt}
\caption{Learned states versus document-as-query expansion on the same
geometry, \texttt{Recall@5}. Differences to RDR with paired 95\% bootstrap intervals.}
\label{tab:new-docquery}
\scalebox{0.85}{%
\begin{tabular}{@{}lrrrrr@{}}
\toprule
\textbf{\texttt{Search / readout}} & \textbf{\texttt{MuSiQue}} & \textbf{\texttt{BC+}} & \textbf{\texttt{FanOutQA}} & \textbf{\texttt{FRAMES}} & \textbf{\texttt{Mean}}\\
\midrule
\rdrconfig{4}{3}, global readout & \cMusa{80.14} & \cBca{25.28} & \cFana{37.78} & \cFra{77.41} & \cMh{55.15}\\
Doc-as-query, level-balanced mean & \cMusa{57.14} & \cBca{18.01} & \cFana{26.19} & \cFra{60.30} & \cMh{40.41}\\
Doc-as-query, post-order RRF (COR) & \cMusa{40.93} & \cBca{10.27} & \cFana{25.02} & \cFra{44.07} & \cMh{30.08}\\
\midrule
$\Delta$ level mean vs.\ RDR & $-23.00$ & $-7.27$ & $-11.60$ & $-17.11$ & \\
 & [$-24.50$, $-21.43$] & [$-8.47$, $-5.99$] & [$-13.46$, $-9.95$] & [$-18.62$, $-15.44$] & \\
\bottomrule
\end{tabular}%
}
\end{table}

\subsection{Beam-style search at matched maximum state budget}
\label{app:beam}
This control uses the RDR encoder with search inspired by MDR and BeamDR \citep{xiong2021mdr,zhao2021beamdr}, rather than their original trained models. We test beam widths $W=5$ and $13$; $W=13$ permits $1+3W=40$ primary states, matching the ceiling of \rdrconfig{4}{3}. Table~\ref{tab:beam} compares raw-cosine readouts of the same beam traversal; recovery costs are additional.
\begin{table}[h]\centering\small
\caption{Beam search with RDR-8B (raw cosine), $W=5$ and $13$. Realized
outputs of the same beam traversal---the path product, the probability chain
as in BeamDR, and the sequence sum as in MDR---versus the global readout,
\texttt{Recall@5}. The path product ranks all hop-1 picks first and therefore matches
the root in its top positions.}
\label{tab:beam}
\scalebox{0.85}{%
\begin{tabular}{@{}lrrrr@{}}
\toprule
\textbf{\texttt{Readout}} & \textbf{\texttt{MuSiQue}} & \textbf{\texttt{BrowseComp+}} & \textbf{\texttt{FanOutQA}} & \textbf{\texttt{FRAMES}}\\
\midrule
Root & \cMusa{58.51} & \cBca{16.87} & \cFana{28.63} & \cFra{66.77}\\
\midrule
\multicolumn{5}{@{}l}{\textit{$W = 5$}} \\
Path product & \cMusa{58.89} & \cBca{16.87} & \cFana{28.63} & \cFra{66.83}\\
Probability chain (as in BeamDR) & \cMusa{55.51} & \cBca{15.35} & \cFana{45.09} & \cFra{69.24}\\
Sequence sum (as in MDR) & \cMusa{53.94} & \cBca{13.17} & \cFana{44.41} & \cFra{67.37}\\
Global readout & \bMusa{80.27} & \bBca{25.60} & \cFana{37.57} & \bFra{76.01}\\
\midrule
\multicolumn{5}{@{}l}{\textit{$W = 13$}} \\
Path product & \cMusa{58.74} & \cBca{16.87} & \cFana{28.63} & \cFra{66.83}\\
Probability chain (as in BeamDR) & \cMusa{48.17} & \cBca{12.23} & \cFana{41.30} & \cFra{60.81}\\
Sequence sum (as in MDR) & \cMusa{47.12} & \cBca{9.54} & \cFana{40.86} & \cFra{58.41}\\
Global readout & \bMusa{78.59} & \bBca{24.32} & \cFana{37.11} & \bFra{75.50}\\
\bottomrule
\end{tabular}%
}
\end{table}

The global readout exceeds both realized chain outputs on MuSiQue, BrowseComp+, and FRAMES at both widths by at least 24.8, 10.3, and 6.8 \texttt{Recall@5} points (all 95\% intervals above zero); on FanOutQA, chain-ordered output is 3.8--7.5 points higher, since whole chains cover more distinct evidence groups.

\FloatBarrier
\section{Coverage selection from a shared candidate pool}
\label{app:assembly}
\subsection{Assembly: set-conditioned selection}
\label{app:new-assembly}
Tree states see their ancestor path, not sibling branches, so that different paths can retrieve redundant evidence. Optional \emph{Assembly} supplies a horizontal, set-conditioned update using the same encoder to favor complementary evidence across paths (\sitepage{docs/readout/model-based/}{animation}). The tree already supports coverage retrieval; Assembly adds a set-selection step. From the top-$50$ tree pool $\mathcal C$, it selects ten documents, conditioning on the already chosen set $S_j$ rather than a single path:
\begin{equation}
d_{j+1}=\arg\max_{d\in\mathcal C\setminus S_j}
\cos\!\left(f_\theta([\iota_{\rm set};q;\operatorname{ctx}(S_j)]),e_d\right),
\qquad S_{j+1}=S_j\cup\{d_{j+1}\}.
\label{eq:width}
\end{equation}
Starting from $S_0=\varnothing$, this adds ten pool-restricted encoder calls, not full-index searches. Matched-pool controls follow below.

\subsection{Matched candidate pools}
\label{app:matched-pools}
\paragraph{Root-pool versus tree-pool.} Table~\ref{tab:assembly} uses the same model, corpus, metric, traversal mask, top-50 pool, and ten selections. A = single-step top-50 by rank; B = A $+$ Assembly; C = tree top-50 by level-balanced rank; D = C $+$ Assembly (\texttt{Recall@5} / @10). D is the Assembly row of Table~\ref{tab:main-multihop}; C reproduces its \rdrconfig{4}{3} row within 0.3 \texttt{Recall@5}.
\begin{table}[h]\centering\small
\caption{Matched root/tree candidate pools with and without Assembly,
\texttt{Recall@5} / \texttt{Recall@10}.}
\label{tab:assembly}
\scalebox{0.85}{%
\begin{tabular}{@{}lrrrr@{}}
\toprule
 & \textbf{\texttt{A}} & \textbf{\texttt{B}} & \textbf{\texttt{C}} & \textbf{\texttt{D}} \\
\midrule
MuSiQue & \cMusa{58.51} / \cMusb{65.99} & \cMusa{70.32} / \cMusb{73.15} & \cMusa{80.06} / \cMusb{87.49} & \cMusa{79.62} / \cMusb{82.86}\\
BrowseComp+ & \cBca{16.87} / \cBcb{23.10} & \cBca{21.40} / \cBcb{27.09} & \cBca{24.98} / \cBcb{33.29} & \cBca{23.63} / \cBcb{30.23}\\
FanOutQA & \cFana{28.63} / \cFanb{42.72} & \cFana{44.33} / \cFanb{56.81} & \cFana{37.92} / \cFanb{56.99} & \cFana{49.29} / \cFanb{63.52}\\
FRAMES & \cFra{66.77} / \cFrb{76.83} & \cFra{77.33} / \cFrb{81.64} & \cFra{77.59} / \cFrb{86.54} & \cFra{79.20} / \cFrb{83.43}\\
\bottomrule
\end{tabular}%
}
\end{table}

Assembly works with no tree at all (B$-$A $=+11.81$ / $+4.53$ / $+15.70$ / $+10.56$ \texttt{Recall@5} on MuSiQue / BrowseComp+ / FanOutQA / FRAMES) and the two are largely substitutes; the tree still contributes candidates that the root pool lacks (D$-$B $=+9.30$ / $+2.23$ / $+4.96$ / $+1.87$). The orderings follow task geometry: on the chained suites, the tree alone wins, and Assembly costs \texttt{Recall@5} (MuSiQue and BrowseComp+: C $>$ D $>$ B $>$ A); on the coverage suites, Assembly on the tree pool is best (FanOutQA D $>$ B $>$ C $>$ A, FRAMES D $>$ C $>$ B $>$ A). At \texttt{Recall@10}, Assembly on the tree pool, which returns exactly ten documents, gains only on FanOutQA.

\FloatBarrier
\section{LLM reranking}
\label{app:rq5}
Listwise LLM rerankers cannot recover evidence absent from their shortlist. Following \citet{assadi2026the}, we compare the same 27B judge over the stock and RDR candidate pools to test whether contextual retrieval improves the available evidence. The stock pool contains Qwen3-Embedding-8B's top-50 for the original query. The RDR pool contains the primary RDR(4,3) tree's top-50 results under raw-cosine scoring and the level-balanced global readout, without auxiliary recovery fusion or Assembly. Both pools use the same width-oriented instruction (Appendix~\ref{app:rerank-prompts}), chosen because all four suites reward recovering several evidence documents, and the same document rendering. 

\begin{table}[h]\centering\small
\caption{27B listwise reranking of each first stage's top-50, \texttt{Recall@5}, with
the same width-oriented prompt. The RDR pool is the primary \rdrconfig{4}{3}
tree of Table~\ref{tab:main-multihop}, without recovery fusion or Assembly.
Pool recall and paired intervals are in Table~\ref{tab:llm-rerank}.}
\label{tab:llm-main}
\scalebox{0.85}{%
\begin{tabular}{@{}lrrrr@{}}
\toprule
\textbf{\texttt{Top-50 source}} & \textbf{\texttt{MuSiQue}} & \textbf{\texttt{BrowseComp+}} & \textbf{\texttt{FanOutQA}} & \textbf{\texttt{FRAMES}}\\
\midrule
Stock Qwen3, first stage & \cMusa{63.16} & \cBca{14.70} & \cFana{26.79} & \cFra{67.80}\\
\quad $+$ 27B reranker & \cMusa{78.02} & \cBca{31.72} & \cFana{48.04} & \cFra{80.86}\\
RDR, first stage & \cMusa{80.14} & \cBca{25.28} & \cFana{37.78} & \cFra{77.41}\\
\quad $+$ 27B reranker & \bMusa{86.66} & \bBca{41.93} & \bFana{54.18} & \bFra{83.15}\\
\bottomrule
\end{tabular}%
}
\end{table}

\begin{table}[h]\centering\small
\setlength{\tabcolsep}{3pt}
\caption{27B listwise reranking of each first stage's top-50, \texttt{Recall@5}.
Pool: \texttt{Recall@50} of the top-50, an upper bound for any reranker.
Last rows: difference after reranking with paired 95\% bootstrap intervals.}
\label{tab:llm-rerank}
\scalebox{0.85}{%
\begin{tabular}{@{}llrrrr@{}}
\toprule
\textbf{\texttt{Top-50 source}} & & \textbf{\texttt{MuSiQue}} & \textbf{\texttt{BrowseComp+}} & \textbf{\texttt{FanOutQA}} & \textbf{\texttt{FRAMES}}\\
\midrule
Stock Qwen3 & pool \texttt{R@50} & \texttt{86.45} & \texttt{38.81} & \texttt{78.60} & \texttt{92.65}\\
 & first stage & \texttt{63.16} & \texttt{14.70} & \texttt{26.79} & \texttt{67.80}\\
 & 27B & \texttt{78.02} & \texttt{31.72} & \texttt{48.04} & \texttt{80.86}\\
\midrule
RDR (primary) & pool \texttt{R@50} & \texttt{95.87} & \texttt{53.22} & \texttt{87.91} & \texttt{95.85}\\
 & first stage & \texttt{80.14} & \texttt{25.28} & \texttt{37.78} & \texttt{77.41}\\
 & 27B & \texttt{86.66} & \texttt{41.93} & \texttt{54.18} & \texttt{83.15}\\
\midrule
\multicolumn{2}{@{}l}{RDR $-$ Stock, 27B} & $+8.64$ & $+10.21$ & $+6.14$ & $+2.29$\\
 & & [7.36, 9.90] & [8.59, 11.80] & [4.14, 8.06] & [1.05, 3.52]\\
\bottomrule
\end{tabular}%
}
\end{table}

Rerankers complement RDR rather than replace it: RDR's top-50 contains more gold evidence than stock Qwen3's (\texttt{Recall@50} is higher by 3.2--14.4 points), and reranking it yields higher \texttt{Recall@5} on all four suites, by 2.3--10.2 points (95\% intervals above zero; Tables~\ref{tab:llm-main} and~\ref{tab:llm-rerank}). On MuSiQue, RDR's first stage alone (80.14) already exceeds the reranked single-query pool (78.02). The reranked margin tracks the pool recall gap (\texttt{Recall@50} gap: 9.4, 14.4, 9.3, and 3.2 points; margin after reranking: 8.6, 10.2, 6.1, and 2.3).

We follow the listwise protocol of \citet{assadi2026the}: one prompt per query, holding all 50 candidates, documents truncated to 800 characters, candidates ordered by first-stage score, and a score of $k-\text{rank}$ read off a JSON id list. Candidates are the first stage's own top-50, with no gold injection, so \texttt{Recall@50} of the shortlist upper bounds every reranked score. On a parse failure, we append the omitted IDs in first-stage order, which biases an affected cell \emph{toward} the retriever rather than toward noise. Reasoning is disabled for the Qwen judge (\texttt{enable\_thinking=false}).

\subsection{Prompts}
\label{app:rerank-prompts}
Table~\ref{tab:rerank-instructions} compares the instruction of \citet{assadi2026the} with our width- and depth-oriented instructions on the two root pools. Width is best on BrowseComp+, FanOutQA, and FRAMES and within 0.9 points of the best instruction on MuSiQue, so we use it for all reported reranking results.
\begin{table}[h]\centering\small
\caption{Judge instruction for 27B listwise reranking of the top-50 of each
root query, \texttt{Recall@5}; bold: best instruction per row. The comparison used root
pools from an earlier run; on MuSiQue and FanOutQA its Qwen3 pool differs from
the one in Tables~\ref{tab:llm-main} and~\ref{tab:llm-rerank} (first stage
61.25 and 25.76 versus 63.16 and 26.79).}
\label{tab:rerank-instructions}
\scalebox{0.85}{%
\begin{tabular}{@{}llrrrr@{}}
\toprule
\textbf{\texttt{Pool}} & \textbf{\texttt{Suite}} & \textbf{\texttt{First stage}} & \textbf{\texttt{El Assadi et al.}} & \textbf{\texttt{Width}} & \textbf{\texttt{Depth}}\\
\midrule
Qwen3 root & MuSiQue & \texttt{61.25} & \textbf{\texttt{75.00}} & \texttt{74.17} & \texttt{70.83}\\
 & BrowseComp+ & \texttt{14.70} & \texttt{31.56} & \textbf{\texttt{31.72}} & \texttt{30.88}\\
 & FanOutQA & \texttt{25.76} & \texttt{50.19} & \textbf{\texttt{54.04}} & \texttt{47.51}\\
 & FRAMES & \texttt{67.80} & \texttt{74.60} & \textbf{\texttt{80.86}} & \texttt{79.73}\\
\midrule
RDR root & MuSiQue & \texttt{58.38} & \texttt{72.11} & \texttt{74.54} & \textbf{\texttt{75.02}}\\
 & BrowseComp+ & \texttt{16.92} & \texttt{35.13} & \textbf{\texttt{35.58}} & \texttt{34.83}\\
 & FanOutQA & \texttt{28.43} & \texttt{44.81} & \textbf{\texttt{50.36}} & \texttt{46.03}\\
 & FRAMES & \texttt{66.93} & \texttt{75.25} & \textbf{\texttt{81.67}} & \texttt{79.65}\\
\bottomrule
\end{tabular}%
}
\end{table}

\paragraph{El Assadi et al.} Verbatim \texttt{LISTWISE\_INSTRUCTIONS} from the released implementation of \citet{assadi2026the}.
\begin{promptbox}[title={El Assadi et al.\ listwise instruction}]
\small\ttfamily
You are an expert at evaluating document relevance. Given a query and a list of candidate
documents, rank them by relevance to the query. Output ONLY a JSON list of integer
document IDs in order of decreasing relevance. Example output format: [12, 3, 47, 1, ...].
Include ALL document IDs from the input.
\end{promptbox}

\paragraph{width} Ours. The objective is joint coverage of distinct sub-questions rather than per-document similarity.
\begin{promptbox}[title={Width instruction (ours)}]
\small\ttfamily
You are an expert at assembling evidence for multi-part questions. The query needs several
DIFFERENT facts, each usually found in a different document. Rank the candidates so that
the highest-ranked documents TOGETHER cover as many distinct parts of the query as
possible. Prefer a document that adds a part not yet covered over another document about a
part already covered, and push near-duplicates of already-ranked documents down. Output
ONLY a JSON list of integer document IDs in order of decreasing usefulness for covering
the query. Example output format: [12, 3, 47, 1, ...]. Include ALL document IDs from the
input.
\end{promptbox}

\paragraph{depth} Ours. The objective is advancing a reasoning chain rather than surface similarity.
\begin{promptbox}[title={Depth instruction (ours)}]
\small\ttfamily
You are an expert at multi-hop reasoning over documents. Answering the query requires
following a chain: an early document supplies an entity or fact needed to locate the next
one. Rank the candidates by how much each ADVANCES that chain toward the final answer, not
by how similar it looks to the query wording. A document that names the bridging entity
ranks above a document that merely shares vocabulary with the query. Output ONLY a JSON
list of integer document IDs in order of decreasing usefulness for completing the chain.
Example output format: [12, 3, 47, 1, ...]. Include ALL document IDs from the input.
\end{promptbox}

\paragraph{Output validation.} Judge outputs are checked for missing, duplicate, and invalid IDs; missing IDs are backfilled in first-stage order.

\FloatBarrier
\section{Detailed Related Work}
\label{app:related}
Among decomposition-free recursive retrievers, MDR and Beam Retrieval train sub-1B encoders on in-domain hop supervision for the benchmark they are evaluated on; GRITHopper-7B is the scale-matched instance trained across benchmarks and is therefore the recursive baseline in Table~\ref{tab:main-multihop}.

\paragraph{Task scope of prior configurations.} MDR fixes the chain length to two hops on HotpotQA and multi-evidence FEVER \citep{xiong2021mdr}, and BeamDR evaluates two-passage chains on HotpotQA \citep{zhao2021beamdr}. Beam Retrieval notes that earlier retrievers were customized for two-hop questions and extends beam scoring to MuSiQue's two- to four-hop setting, scoring passages from a given candidate pool \citep{zhang2024beamretrieval}. GRITHopper retrieves over a full index and is evaluated on two to four hops, in and out of distribution \citep{erker2026grithopper}. Pseudo-relevance feedback, including DC-PRF, targets single-hop retrieval \citep{yu2021anceprf,albishre2026dcprf}. Each configuration in Table~\ref{tab:search-readout}a was thus designed for one task family; RDR evaluates one operator on single-hop retrieval, on chains of two to four hops, and on evidence sets with a median of up to six source groups (Table~\ref{tab:gold-structure}).

\paragraph{Decomposition-free recursive retrieval.} MDR \citep{xiong2021mdr}, BeamDR \citep{zhao2021beamdr}, and GRITHopper \citep{erker2026grithopper} re-encode a question with retrieved passages and search over evidence paths without generating subquestions. They establish the recursive mechanism and strong depth retrieval. Their training target remains the next item on a successful document chain, and their readout is the beam: they discard documents a state scored but did not select, restricting returned evidence to selected paths. RDR retains the mechanism, broadens the state distribution to breadth and to failed observations, and aggregates retained scores beyond selected successors. Beam Retrieval \citep{zhang2024beamretrieval} learns the beam scoring end-to-end but likewise ranks paths, not the scored population. TreeHop \citep{li2025treehop} updates query embeddings with a gated cross-attention over frozen document embeddings, prunes branches that revisit retrieved chunks, and returns the union of the layer-wise top-$K$ chunks; like the beam retrievers, it selects documents without aggregating scores across states. Earlier multi-step retrievers update the query vector from a reader's state with a learned recurrent step \citep{das2019multistep}, retrieve reasoning paths over Wikipedia's hyperlink graph with a recurrent retriever and beam search \citep{asai2020pathretriever}, or condense the facts retrieved at each hop into the next hop's query \citep{khattab2021baleen}; each is trained for multi-hop question answering and returns the passages of its selected paths or hops.

\paragraph{Coverage-aware and set retrieval.} MMR trades relevance against redundancy \citep{carbonell1998mmr}; JPR decodes passage sets from a bounded pool \citep{min2021jpr}, SetR selects a sufficient set with an LLM \citep{lee2025setr}, AMER emits several query embeddings \citep{chen2025amer}, and CoveR trains a bi-encoder for nugget coverage \citep{ju2026cover}. RDR differs in candidate generation---repeated full-index lookups build a recursively conditioned pool before state-conditioned set selection. Our contribution is the recursively conditioned candidate pool, not diversity reranking or multi-vector retrieval. We compare against the released CoveR checkpoint.

\paragraph{Contextualized queries and instructed embeddings.} Instruction-tuned retrievers \citep{su2023instructor,asai2022tart, weller2025promptriever} condition the query embedding on a task description; Contextual Document Embeddings \citep{morris2025contextual} condition on neighboring corpus examples. Dense pseudo-relevance feedback instead updates the query from retrieved documents: ANCE-PRF jointly encodes the query and several first-pass passages into one learned query vector for a second search over an unchanged index \citep{yu2021anceprf}. ColBERT-PRF adds clustered feedback-token vectors to a multi-vector query \citep{wang2023colbertprf}; \citet{li2023prf} study vector-based feedback and fusion of separately contextualized cross-encoder rerankings. DC-PRF \citep{albishre2026dcprf} sequentially refines a frozen encoder's query vector over the ranked feedback documents with a trained gated recurrent update, then ranks with the final state interpolated with the original query. Table~\ref{tab:search-readout}a runs this inference form with RDR's encoder: a sequence of refined query states, read out by the last state interpolated with the root at DC-PRF's weight $\lambda=0.8$. The states are re-encoded with RDR's encoder instead of a learned gate, so this is an inference analog, not a reproduction. RDR combines an instruction, query, and observed artifacts in one encoder, recursively composing its updates across refinement, continuation, and coverage. Its distinction is this shared contextual operator and search framework, rather than feedback or multiple query views alone. \citet{erker2024triple} explored composing independently encoded context artifacts instead of re-encoding them for dialog representations.

\paragraph{Score fusion.} Fusing several ranked lists over one index is classical: CombSUM adds normalized scores and CombMNZ additionally multiplies by the number of lists that retrieve the document \citep{fox1994combination}; reciprocal rank fusion discards scores \citep{cormack2009rrf}. Our main readout averages states within each level and then averages the nonempty levels. Aggregation \emph{across levels of a retrieval tree} has been proposed for scientific paper retrieval, where retrieved papers become new queries, and sibling ranked lists are merged by reciprocal rank fusion and folded recursively into their parents \citep{park2025cor}. There, the aggregated lists are parallel views with no learned update; RDR aggregates scores from sequentially composed, learned states. On RDR's traversal, this post-order rank fusion is 13 points below the score-based readout, and document-as-query expansion is 7--23 points below learned states (Appendix~\ref{app:new-docquery}). Graph-based retrievers score passages globally by personalized PageRank over an entity or proposition graph extracted offline by an LLM \citep{gutierrez2025hipporag2,wang2025proprag}; the aggregated units are graph nodes, not query states produced by a learned update at test time. Reranker and corpus feedback refine queries or candidate pools from retrieved evidence \citep{reddy2023refit,macavaney2022gar}.

\paragraph{Corrective and agentic retrieval.} ReAct, IRCoT, Self-RAG, CRAG, and search-RL systems reformulate, critique, or stop with a language model \citep{yao2023react,trivedi2023ircot,asai2024selfrag, yan2024crag,jin2025searchr1}. RDR performs instruction-conditioned search updates directly in embedding space.

\paragraph{Symbolic reasoning and global evidence fusion.} SR-RAG generates subquestions, constructs a query-specific symbolic graph, and verifies reasoning with a symbolic engine \citep{wang2026srrag}. It complements the retrieval-stage lineage above: explicit decomposition and verification differ from training RDR's contextual dense operator. RDR combines a learned contextual encoder with recursive search and global readout across heterogeneous retrieval objectives.

\end{document}